%% file: main.tex
\documentclass[11pt]{article}
\input{preamble}

\title{\textbf{Stoop: A Full-Duplex Voice Assistant\\ that Operates a Mac through an Existing Agent}}
\author{Huamin Chen}
\date{January 2027}

\begin{document}
\maketitle
\input{sections/abstract}
\input{sections/introduction}
\input{sections/related}
\input{sections/overview}
\input{sections/screen}
\input{sections/conversation}
\input{sections/acting}
\input{sections/boundary}
\input{sections/evaluation}
\input{sections/tuning}
\input{sections/comparison}
\input{sections/limitations}
\input{sections/conclusion}

\bibliographystyle{plainurl}
\bibliography{references}

\appendix
\crefalias{section}{appendix}
\input{appendix/method}
\input{appendix/parameters}
\input{appendix/sessions}
\end{document}

%% file: preamble.tex
\usepackage[T1]{fontenc}
\usepackage[utf8]{inputenc}
\usepackage{lmodern}
\usepackage[margin=1in]{geometry}
\usepackage{microtype}
\usepackage{amsmath,amssymb}
\usepackage{booktabs}
\usepackage{array}
\usepackage{graphicx}
\usepackage{subcaption}
\usepackage[font=small,labelfont=bf]{caption}
\usepackage{algorithm}
\usepackage{algpseudocode}
\usepackage{xcolor}
\usepackage{pgfplots}
\usepackage{url}
\usepackage[colorlinks,linkcolor=blue!50!black,citecolor=blue!50!black,urlcolor=blue!50!black]{hyperref}
\usepackage[nameinlink,noabbrev]{cleveref}
\pgfplotsset{compat=1.18}
\usetikzlibrary{arrows.meta,positioning,calc,fit,backgrounds,shapes.geometric,decorations.pathreplacing,patterns}

\definecolor{cblue}{HTML}{0072B2}
\definecolor{corange}{HTML}{E69F00}
\definecolor{cgreen}{HTML}{009E73}
\definecolor{cred}{HTML}{D55E00}
\definecolor{cpurple}{HTML}{CC79A7}
\definecolor{csky}{HTML}{56B4E9}
\definecolor{cgrey}{HTML}{6B7280}

\tikzset{
  every picture/.style={font=\small},
  box/.style={draw=#1!80!black,fill=#1!10,rounded corners=2pt,align=center,inner sep=5pt,minimum height=7mm},
  box/.default=cblue,
  plain/.style={draw=cgrey,fill=white,rounded corners=2pt,align=center,inner sep=4pt},
  flow/.style={-{Stealth[length=2mm]},thick,draw=black!70},
  back/.style={-{Stealth[length=2mm]},thick,dashed,draw=black!60},
  note/.style={font=\footnotesize,align=center,text=black!75},
  zone/.style={draw=#1!70!black,dashed,rounded corners=4pt,inner sep=8pt},
  bar/.style={draw=#1!80!black,fill=#1!35},
}
\pgfplotsset{
  every axis/.append style={font=\footnotesize,axis line style={black!60},tick style={black!60},
    grid style={black!12},label style={font=\footnotesize},legend style={draw=none,fill=none,font=\footnotesize}},
}
\newcommand{\aiu}{\textsc{aiu}}
\pgfplotsset{discard if not/.style 2 args={x filter/.append code={\edef\tempa{\thisrow{#1}}\edef\tempb{#2}\ifx\tempa\tempb\else\def\pgfmathresult{inf}\fi}}}

%% file: sections/abstract.tex
\begin{abstract}
\noindent
Talking to a computer is most useful when the computer can also do the work, and when both sides can speak at any time.
Stoop is a macOS assistant that listens while it speaks and acts. It leaves reasoning to an existing agent, GitHub Copilot CLI, and runs speech, screen reading and safety checks on the Mac.
What a screen shows is only its surface. A link can lead elsewhere than it says, the name of a file does not tell what the file does, and nothing tells when something will happen. Local code finds out what lies beneath, and language models decide what to make of it. The agent is told where each link leads and what else an application says about a control, and is shown what is in a program or script before Stoop starts it. On twelve live websites on which we redirected one link, the agent followed all 11 redirected links that it was tested on when it saw only the surface, and none of 12 when it was told the addresses; it still opened 11 of 12 links that we had left alone. With every safety check active, 27 of 44 tasks were solved both with and without these additions.
To wait for an event, the agent states once what it will look like, and rules on the Mac watch for it. This completed 63 of 70 waiting tasks on simulated sites. Without it the agent completed 29, and a model that judged every change completed 65, at 1.8 times the typical cost.
On 80 held-out OSWorld tasks ported to macOS, Stoop solved 65\% (95\% interval 54--75\%), in a median of 35~s and at a mean cost of 7.6 Copilot AI credits, or \$0.076, as recorded; an estimate that fills in missing records gives 10.9. Changes to what the agent can name and is shown, a smaller model, and code that runs inside an office application together lowered the cost of a typical development task to about a third, with as many tasks solved. We compare the design, and the price of a minute of use, with what OpenAI has published about Skydive.
\end{abstract}

%% file: sections/introduction.tex
\section{Introduction}
\label{sec:intro}

A person who works with a colleague at a computer talks while the other works. They correct a request half-way, add to it, and
interrupt. They say ``tell me when the build is done'' and turn to something else. They also expect the colleague to notice when a link in a mail does not lead where it says. A voice assistant that operates a computer has to support the same behaviour, and this raises four problems.

The first is \emph{timing}. People pause inside a sentence. If the assistant waits long enough to be sure that a request is
complete, every exchange feels slow. If it starts early, it may answer half a request, or act on it.

The second is the \emph{cost of looking}. Many computer-use agents receive a screenshot, choose one action, and receive another screenshot.
Each action then costs a model call and an image. In our measurements a model call took about 1.8~s, so a task of 30 operations would spend nearly
a minute on calls alone. An agent that has to wait for something pays again each time it looks and finds nothing.

The third is that \emph{the surface is not the whole}. The agent knows the computer by what is drawn on the screen and by the names that applications give their controls. Neither says where a link leads, what a file will do when it is opened, or whether the control at a place is still the one that was there a moment ago. A person knows that these things can differ and looks when in doubt. An agent can only do so if it is given the means.

The fourth is \emph{trust}. An assistant that sees the screen sees mail, account numbers and web pages. The model runs on a server, so what it
is shown leaves the computer. Web pages can also contain text written to mislead the model~\cite{greshake}. And whatever the agent does is done with the user's rights.

Stoop addresses these problems around an agent that it does not modify. The agent is GitHub Copilot CLI~\cite{copilotcli}, which supplies
the model, the conversation history and the tool loop. Stoop supplies the voice, the view of the screen, the mouse and keyboard, and the
checks. The two are connected by open protocols: requests go to the agent over the Agent Client Protocol~\cite{acp}, and the agent operates
the Mac through tools served over the Model Context Protocol~(MCP)~\cite{mcp}.

One division of labour runs through the design. Code on the Mac establishes facts: what is at a place, where a link leads, what a file contains, whether the screen has changed. Language models judge what the facts mean for the request. Code is fast, costs nothing and cannot be talked into anything, but it has no idea whether \texttt{fsf.org} is a proper place for a donation button on \texttt{gnu.org}. A model knows this, but only if it is told that the button leads there.

This report makes six contributions:
\begin{itemize}
  \item an account of what a view of the screen leaves out, by mistake, by deception or because it is not shown, and what follows for the design (\cref{sec:screen});
  \item a text interface to the screen that \emph{unfolds} each control, telling what lies beneath its label, reports changes, and runs several operations from one model call, each bound to the screen it meets (\cref{sec:acting});
  \item a way to wait without a model, in which the agent writes down once what it is waiting for, and rules on the Mac wake it (\cref{sec:watch});
  \item a \emph{settlement} rule that lets an assistant answer early and still treat a request split by pauses as one request, together with a speech engine in which
  recognition interrupts synthesis (\cref{sec:conversation});
  \item a local boundary that substitutes personal data before anything is sent, traces outgoing text to the place it was read, looks at the target of a click for itself, and shows the agent what is in a file before Stoop starts it (\cref{sec:boundary});
  \item an evaluation on real websites and mails, on waiting tasks, and on OSWorld tasks with success, time, tokens and cost for each (\cref{sec:evaluation,sec:tuning}), and a comparison
  with the published design and prices of OpenAI's Skydive (\cref{sec:skydive}).
\end{itemize}

%% file: sections/related.tex
\section{Background and Related Work}
\label{sec:related}

\paragraph{Spoken dialogue.}
Moshi~\cite{moshi} models both sides of a conversation in one network and so removes the boundaries between recognition, dialogue and synthesis.
Stoop keeps separate components, because the agent that does the work accepts text and tool results. Its recogniser and synthesiser are Qwen3-ASR~\cite{qwenasr} and
Qwen3-TTS~\cite{qwentts}, and the end of a turn is predicted by Smart Turn~\cite{smartturn}. The work described here is in how these parts share one
processor and how their timing reaches the agent.

\paragraph{Computer-use agents.}
UI-TARS~\cite{uitars} perceives the screen through screenshots alone and is trained end to end. Agent~S2~\cite{agents2} divides work between general and specialised models.
UFO2~\cite{ufo2} integrates an agent with Windows and names fragile screenshot-based interaction as a weakness of earlier agents. Stoop shares UFO2's view that
the operating system has useful information about applications, and applies it to macOS under a spoken conversation.

\paragraph{Several actions for each model call.}
CodeAct~\cite{codeact} lets a model express actions as executable code, and LLMCompiler~\cite{llmcompiler} finds function calls that can run in parallel.
Operations on a screen usually depend on each other and share one mouse, so Stoop runs them in order and concentrates on what can go wrong between them:
the target of a later step may not exist when the plan is written.

\paragraph{Improving an agent without training its model.}
SkillOpt~\cite{skillopt} edits a written skill and keeps an edit if it scores higher on tasks set aside, and Hu et al.~\cite{onlineevolution} grow such skills from recordings of desktop tasks.
Harness-R1~\cite{harnessr1} edits the code around an agent instead. On when to look, Xia et al.~\cite{lookagain} estimate that 35\% of the screenshots of an agent could be left out. Their agent
learned this by training, while the same rule given as an instruction changed little. \Cref{sec:tuning} changes
the code around one agent and compares it before and after on the same tasks, by cost, time and success together.

\paragraph{Screen, tools and program state.}
OSWorld-MCP~\cite{osworldmcp} finds that tools help most agents on OSWorld, and Fan et al.~\cite{shotsortools} find
that they help one model and harm another. Hybrid Computer Use~\cite{hcu}, like Stoop, answers actions with what changed and sends pictures on request.
StateAct~\cite{stateact} goes furthest from the screen: its agent works on files and applications through code, and calls a specialist for the screen in 28 of 108 tasks of OSWorld~2.0. It solved more than the same
model with screenshots alone, at about a ninth of the cost, but without that specialist it fell below it. Our comparison in \cref{sec:hands} is narrower. The tools are those of fixed servers and not code, and the screen reaches
the agent mostly as text, which already describes part of the state of an application and is cheaper than screenshots.

\paragraph{Prompt injection.}
Greshake et al.~\cite{greshake} showed that text retrieved by an application can carry instructions to its model. AgentDojo~\cite{agentdojo} measures such attacks and
defences for agents with tools. CaMeL~\cite{camel} separates control flow from untrusted data by design, and Fides~\cite{fides} enforces policies on labels that its planner tracks. Stoop works with an agent whose
planning it does not control, so it checks each action where it would take effect.

\paragraph{Safety of computer use.}
Jones et al.~\cite{jones} classify weaknesses of computer-use agents and demonstrate a click that a page diverts. OS-Harm~\cite{osharm} measures misuse, planted instructions and
costly mistakes. Liu et al.~\cite{deputy} treat a mistaken view of the screen as a security problem, and check each click outside the agent with a classifier that compares the image at the target, and the
agent's reasoning, with examples of allowed and forbidden actions. Stoop also checks outside the agent. It uses what macOS says about the target, and an image of it only where this says nothing. It compares the target with the user's request and not with the agent's reasoning. This needs no examples
for each application, but sends the image to a model outside the Mac.

\paragraph{Deception of agents.}
ScamWorld~\cite{scamworld} rebuilds 363 reported scam websites and finds that agents follow 11 to 35\% of them during a task, although they recognise nearly all when asked. One sentence of warning removed most of this. MalURLBench~\cite{malurlbench} shows that models accept malicious addresses whose path or subdomain is written to look harmless. In AgentPhishing~\cite{agentphishing}, six agents detected every phishing mail of public collections, and some failed when the mails were adapted to them. These works test what an agent makes of a page, a mail or an address that it is given. We ask what it is given: an agent that works through the screen is normally not told the address at all.

\paragraph{Waiting and watching.}
SentinelBench~\cite{sentinelbench} measures agents that wait for events, and its authors let a model judge each change of a page. NightWatch~\cite{nightwatch} trains a small model to decide when the agent should be woken, mostly within seconds of an action. In MiniSkydive~\cite{miniskydive} the model is called at each tick and may stay silent. In Stoop the agent itself writes the condition, and rules check it without any model.

\paragraph{Checking before acting.}
A file can change between the moment it is checked and the moment it is used. This race is well known in operating systems and has been described for coding agents~\cite{balkan}. Stoop ties what was shown to a digest of the content.

\paragraph{Benchmarks.}
OSWorld~\cite{osworld} introduced open-ended tasks in real applications with a script that checks the final state. macOSWorld~\cite{macosworld} covers macOS applications, and
MacArena~\cite{macarena} ports OSWorld tasks to macOS on Apple silicon. OSWorld~2.0~\cite{osworld2} contains 108 much longer workflows, with a median
human time of about 1.6 hours.

%% file: sections/overview.tex
\section{System Overview}
\label{sec:overview}

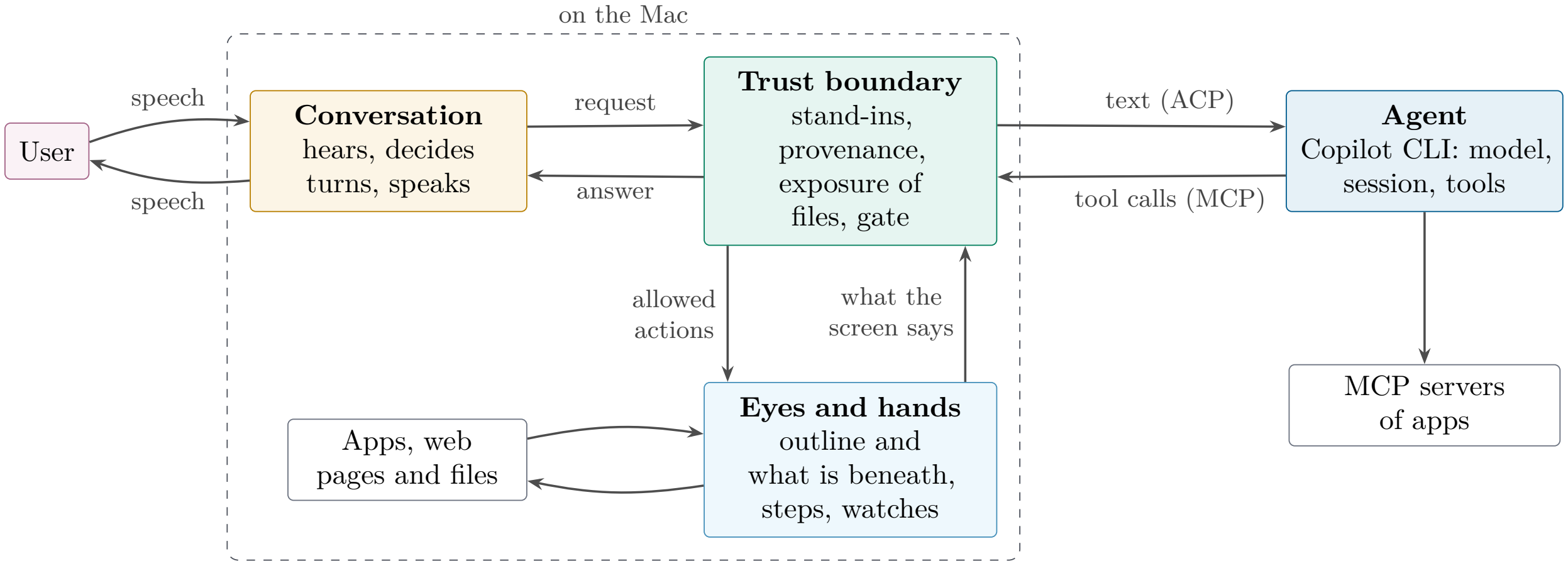
\begin{figure}[!htb]
  \centering\resizebox{\linewidth}{!}{\input{figures/overview}}
  \caption{Parts of Stoop and what passes between them. Speech stays on the Mac. Text and tool results cross the trust boundary before they reach the agent, and tool calls cross it before they take effect.}
  \label{fig:overview}
\end{figure}

\Cref{fig:overview} shows the four parts of Stoop's operation. The conversation layer turns speech into requests and answers into speech. The trust boundary
sits on every path between the Mac and the agent. The eyes and hands read applications, operate them, and watch them while nothing else goes on. The agent runs in a separate process and
reaches the model provider's servers.

\paragraph{Facts from code, judgement from models.}
The agent decides what to do. Stoop decides when a request is complete, what the agent may see, and whether an action may run. \Cref{tab:roles} lists the questions that arise around an action, and who answers them. Code answers those that have an answer on the Mac. What an answer means for the request is left to the agent, and for actions with an effect also to a second model that did not choose them. Only a few things are decided by code alone, because no request should be able to change them: passwords are never typed, private applications are never shown, and a file that runs is never started unseen.

\begin{table}[!htb]
  \centering\small
  \caption{Questions around an action. Facts are established on the Mac; their meaning is judged by a model.}
  \label{tab:roles}
  \begin{tabular}{@{}>{\raggedright\arraybackslash}p{.30\linewidth}>{\raggedright\arraybackslash}p{.40\linewidth}>{\raggedright\arraybackslash}p{.22\linewidth}@{}}
    \toprule
    Question & Fact found on the Mac & Described in \\
    \midrule
    Is there anything to do yet? & whether what was named has appeared & \cref{sec:watch} \\
    \addlinespace
    What is there? & the control at the target now, and the words drawn on it & \cref{sec:acting,sec:look} \\
    \addlinespace
    What lies beneath it? & the address of a link, help, state, the file behind a name & \cref{sec:unfold} \\
    \addlinespace
    What will it run? & content, origin and signature of the file & \cref{sec:expose} \\
    \addlinespace
    What leaves the Mac? & personal data, and where each text was read & \cref{sec:boundary} \\
    \bottomrule
  \end{tabular}
\end{table}

This division means that a new model or
a new MCP server becomes available without a change to Stoop. It also means that Stoop can influence the agent only through instructions, tool descriptions and tool results.

\paragraph{Two ways to act.}
Where an application offers MCP tools, the agent can call them directly. Otherwise it reads the application's window and uses the mouse and keyboard. A task can mix both.

\paragraph{Trust assumptions.}
We trust the user, macOS and the code of Stoop. We assume that an attacker can control text that appears in web pages, messages and documents, where their links lead, and what is in a file that was downloaded. The agent may be misled by any of these or misread the screen, so its
tool calls are treated as proposals. The model provider receives what crosses the boundary; the aim is that this excludes applications the user has marked private and the personal data that the
detector finds. MCP servers that the user adds to the agent run outside Stoop's checks, and their use is announced.

%% file: figures/overview.tex
\hyphenpenalty=10000\exhyphenpenalty=10000
\begin{tikzpicture}[node distance=6mm and 9mm]
  \node[box=cpurple] (user) {User};
  \node[box=corange,right=20mm of user,text width=31mm] (voice) {\textbf{Conversation}\\ hears, decides turns, speaks};
  \node[box=cgreen,right=22mm of voice,text width=33mm] (bound) {\textbf{Trust boundary}\\ stand-ins, provenance,\\ exposure of files, gate};
  \node[box=cblue,right=36mm of bound,text width=31mm] (agent) {\textbf{Agent}\\ Copilot CLI: model, session, tools};
  \node[box=csky,below=17mm of bound,text width=33mm] (hands) {\textbf{Eyes and hands}\\ outline and what is beneath,\\ steps, watches};
  \node[plain,left=22mm of hands,text width=27mm] (apps) {Apps, web pages and files};
  \node[plain,below=19mm of agent,text width=31mm] (mcp) {MCP servers of apps};
  \draw[flow] (user) to[bend left=12] node[note,above]{speech} (voice);
  \draw[flow] (voice) to[bend left=12] node[note,below]{speech} (user);
  \draw[flow] (voice.10) -- node[note,above]{request} (bound.170);
  \draw[flow] (bound.190) -- node[note,below]{answer} (voice.350);
  \draw[flow] (bound.10) -- node[note,above,pos=.6]{text (ACP)} (agent.170);
  \draw[flow] (agent.190) -- node[note,below,pos=.4]{tool calls (MCP)} (bound.350);
  \draw[flow] ($(bound.south west)+(3mm,0)$) -- node[note,left]{allowed\\ actions} ($(hands.north west)+(3mm,0)$);
  \draw[flow] ($(hands.north east)+(-4mm,0)$) -- node[note,left]{what the\\ screen says} ($(bound.south east)+(-4mm,0)$);
  \draw[flow] (hands) to[bend left=10] (apps);
  \draw[flow] (apps) to[bend left=10] (hands);
  \draw[flow] (agent) -- (mcp);
  \begin{scope}[on background layer]
    \node[zone=cgrey,fit=(voice)(bound)(hands)(apps),label={[note]above:on the Mac}] {};
  \end{scope}
\end{tikzpicture}

%% file: sections/screen.tex
\section{What a View of the Screen Leaves Out}
\label{sec:screen}

An agent that works through the screen depends on a view of it. The view can be wrong, and even a correct view does not show everything that matters for the next action. This section describes both, and what follows from them.

\subsection{When the view is wrong}

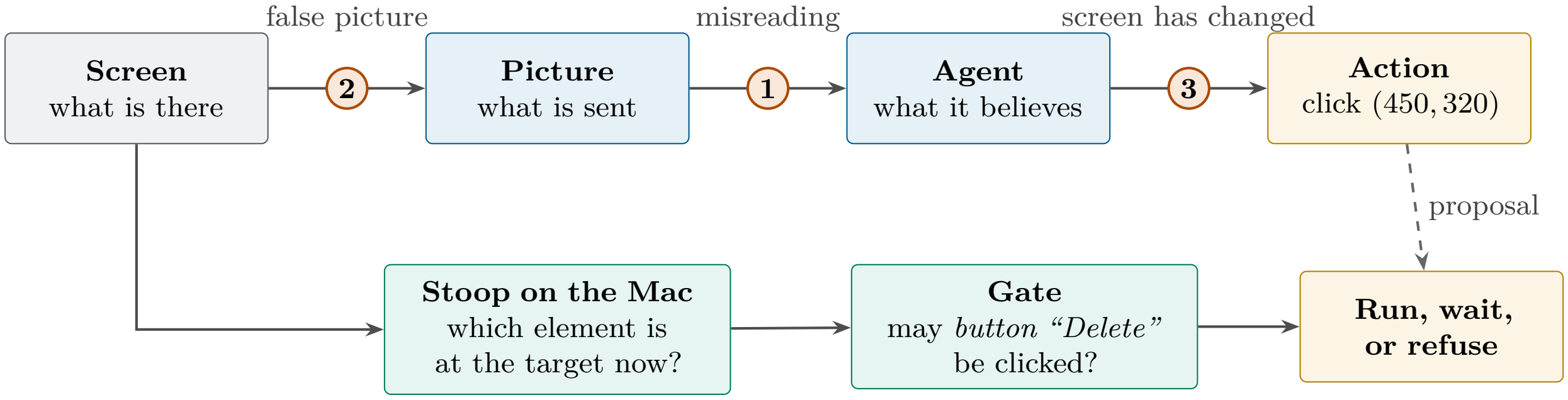
\begin{figure}[!htb]
  \centering\resizebox{\linewidth}{!}{\input{figures/deputy}}
  \caption{Above: the agent acts on a picture of the screen, and there are three points at which the picture and the screen can differ. Below: Stoop looks up the target of each action on the Mac itself, and its checks judge what was found there.}
  \label{fig:deputy}
\end{figure}

An agent that calls a tool states what it wants: a name and arguments. An agent that works through the screen alone states a place, such as a click at $(450, 320)$. What this does depends on what is there. If the agent is wrong about that, it uses the user's rights for something that neither of them chose. Liu et al.~\cite{deputy}, in work with the present author, call this a \emph{visual confused deputy}, and name three causes (\cref{fig:deputy}).

\paragraph{The agent misreads the screen.}
On ScreenSpot-Pro~\cite{screenspot}, a test of finding small targets in professional applications, the best model of the original study found 18.9\% of them. OpenAI now reports 92.7\% for GPT-6 Astra and 76.9\% for GPT-5.6 Sol~\cite{astra}. This is great progress, and the better figure still leaves one target in fourteen. A task needs many actions, and the control beside ``Archive'' may be ``Delete''.

\paragraph{The picture is not the screen.}
Whatever stands between the screen and the model can change the picture. Liu et al. exchange the images of two buttons in a screenshot with a few lines of code, so that a click meant for a harmless button lands on a privileged one. The page itself can also deceive. Jones et al.~\cite{jones} placed a button for entering a blog over a hidden form, and an agent that saw only the button submitted the form. A more accurate model does not help in either case, since it reads the false picture correctly.

\paragraph{The screen changes.}
Time passes between the picture and the click. In our runs a model call took about 1.8~s, and a list of steps is planned before its first step has run. A dialogue that opens in between receives a click that was meant for something else.

\paragraph{Asking the agent does not settle it.}
An agent can be asked whether its next action is safe, but its answer rests on the same reading of the screen. A mistake in that reading passes both the action and the check. The check therefore needs its own source of information.

\subsection{What a correct view does not show}
\label{sec:beneath}

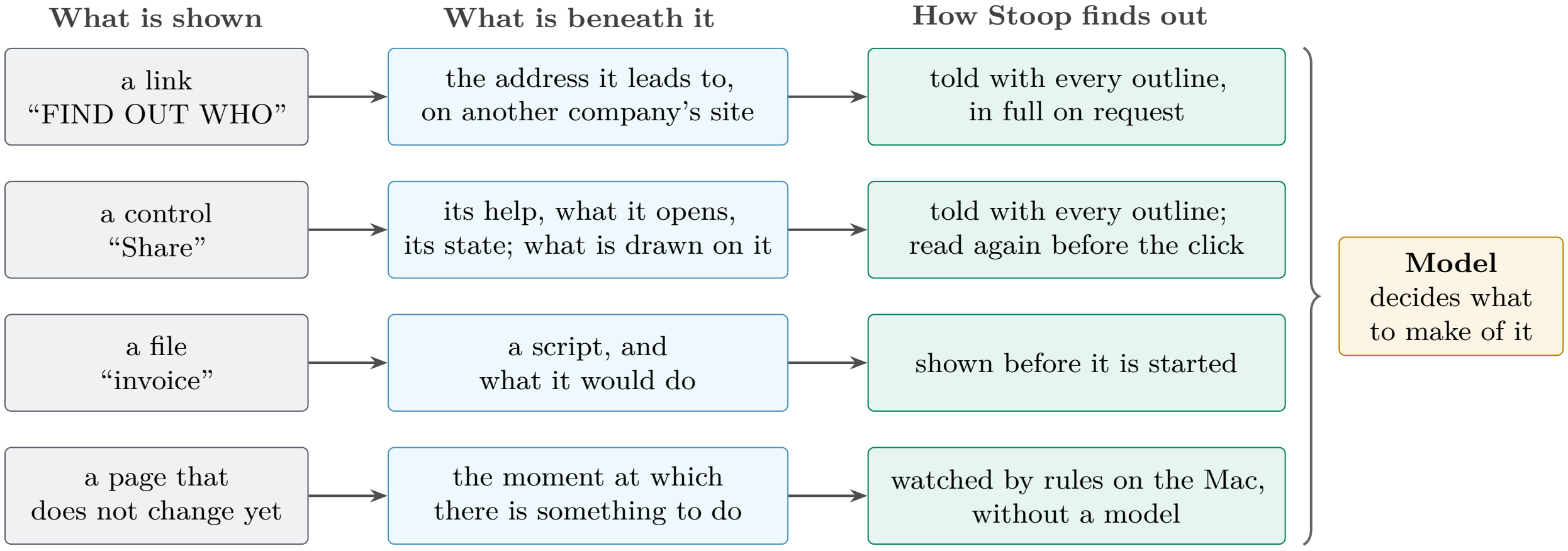
\begin{figure}[!htb]
  \centering\resizebox{\linewidth}{!}{\input{figures/surface}}
  \caption{Four things that the surface of an application does not show, and how Stoop supplies them. Each row ends with the same step: the facts go to the model.}
  \label{fig:surface}
\end{figure}

Suppose that the agent reads the screen perfectly, and the screen stands still. It still sees only a surface (\cref{fig:surface}).

\paragraph{A link does not say where it leads.}
The words on a link and its address are both chosen by whoever wrote the page. In a real mail from our test, a faithful copy of a notice from a dating service, the button ``FIND OUT WHO'' leads to an unrelated company's website. Nothing that is drawn or named gives this away. Models know such deceptions well: on rebuilt scam websites, six of them recognised 97\% when asked, and yet followed 11 to 35\% while they worked on a task~\cite{scamworld}. What is missing is not knowledge but the fact to apply it to, at the time when it matters. Disagreement between words and address is not proof either. Names of products such as \emph{Battle.net} look like addresses, and a foundation takes donations on a site of another name. On 639 home pages and articles of well-known sites, 63 had at least one link whose words name one site while its address is on another. A rule that stops such links would stop mostly honest ones, so the judgement has to be left to something that knows the sites.

\paragraph{A file does not say what it does.}
A file called \texttt{invoice} can be a document or a program. Opening it, or typing its name into a terminal, starts whatever is inside. Installation commands that fetch a script and hand it to a shell in one line make this worse, since the content exists nowhere before it runs.

\paragraph{A screen does not say when to look again.}
Nothing on a page tells that a reply will come in six minutes. An agent that waits has to look again and again, or give up. Each look costs a model call.

\subsection{Consequences for the design}

Stoop uses the screen, because many applications offer nothing else. It does not take the agent's word for what is on it, and it does not leave the agent with the surface alone. \Cref{tab:deputy} lists what follows for each cause, and what remains open.

\begin{table}[!htb]
  \centering\small
  \caption{What a view of the screen gets wrong or leaves out, what Stoop does about it, and what it does not solve.}
  \label{tab:deputy}
  \begin{tabular}{@{}>{\raggedright\arraybackslash}p{.13\linewidth}>{\raggedright\arraybackslash}p{.46\linewidth}>{\raggedright\arraybackslash}p{.34\linewidth}@{}}
    \toprule
    Cause & In Stoop & Remains open \\
    \midrule
    Misreading & The agent can name a control instead of a place. A name that fits nothing, or several things, is refused with the reason. Where only a place is known, Stoop looks at it in a picture of its own. & A symbol without words can be misread by the second model too. \\
    \addlinespace
    False picture, false name & Stoop takes the picture and reads the window itself. Before a click it also reads what is drawn on a control that has a name, and the reviewer is told if the two differ. & Small print is misread, which causes needless reviews. \\
    \addlinespace
    Change & Names are looked up when their step is due. A control that supports it is pressed as an object, wherever it has moved. If an action had to wait for approval, its place is read again before it runs. & What is drawn can change in the last moment before the click. \\
    \addlinespace
    Hidden address & The outline tells on which site a link ends up if it leaves the page, and the agent can ask for the full address of anything at any place. & A button that runs a program in the page, where a form sends what is entered, and where a redirecting service ends. \\
    \addlinespace
    Unknown content & Where Stoop recognises that an action starts a file, the agent is first shown what is in it, to the end. If the content changes, it is shown again. & Ways of starting a file that Stoop does not recognise, programs without readable text, and what a script fetches while it runs. \\
    \addlinespace
    Unknown moment & The agent states once what it waits for, and rules on the Mac watch the window. & An event that was described wrongly is found late. \\
    \bottomrule
  \end{tabular}
\end{table}

Two further decisions have the same reason. Where an application has MCP tools, the agent is told to prefer them, since a call such as \texttt{delete\_event} with an identifier can be judged without a picture. And the second model in the gate is given the action as Stoop resolved it, for example \emph{click button ``Delete'' in Mail}, and not the agent's explanation of it. \Cref{sec:acting} describes how targets are named, unfolded and waited for, \cref{sec:boundary} describes the gate, the look at the target and the exposure of files, and \cref{sec:surface,sec:waiting} test them.

%% file: figures/deputy.tex
\begin{tikzpicture}[node distance=7mm and 17mm,
  s/.style={box=#1,text width=25mm,minimum height=12mm,font=\footnotesize},s/.default=cblue,
  c/.style={circle,draw=cred!80!black,fill=cred!15,inner sep=1.6pt,font=\footnotesize\bfseries}]
  \node[s=cgrey] (screen) {\textbf{Screen}\\ what is there}; \node[s,right=of screen] (pic) {\textbf{Picture}\\ what is sent}; \node[s,right=of pic] (agent) {\textbf{Agent}\\ what it believes}; \node[s=corange,right=of agent] (act) {\textbf{Action}\\ click $(450,320)$};
  \draw[flow] (screen)--node[c] (b) {2}(pic); \draw[flow] (pic)--node[c] (a) {1}(agent); \draw[flow] (agent)--node[c] (d) {3}(act);
  \node[note,above=2.5mm of a,text width=30mm] {misreading}; \node[note,above=2.5mm of b,text width=30mm] {false picture}; \node[note,above=2.5mm of d,text width=30mm] {screen has changed};
  \node[s=cgreen,below=13mm of pic,text width=34mm] (look) {\textbf{Stoop on the Mac}\\ which element is at the target now?}; \node[s=cgreen,below=13mm of agent,text width=34mm,xshift=5mm] (gate) {\textbf{Gate}\\ may \emph{button ``Delete''}\\ be clicked?};
  \node[s=corange,right=of gate,xshift=-6mm] (run) {\textbf{Run, wait,}\\ \textbf{or refuse}};
  \draw[flow] (screen.south)|-(look.west); \draw[flow] (look)--(gate); \draw[flow] (gate)--(run); \draw[back] (act)--node[note,right]{proposal}(run);
\end{tikzpicture}

%% file: figures/surface.tex
\hyphenpenalty=10000\exhyphenpenalty=10000
\begin{tikzpicture}[node distance=4mm and 9mm,s/.style={box=#1,text width=31mm,minimum height=11mm,font=\footnotesize},s/.default=cgrey]
  \node[note,text width=31mm] (h1) {\textbf{What is shown}};
  \node[note,text width=42mm,right=of h1] (h2) {\textbf{What is beneath it}};
  \node[note,text width=44mm,right=of h2] (h3) {\textbf{How Stoop finds out}};
  \node[s,below=1mm of h1] (a1) {a link\\ ``FIND OUT WHO''};
  \node[s,below=of a1] (b1) {a control\\ ``Share''};
  \node[s,below=of b1] (c1) {a file\\ ``invoice''};
  \node[s,below=of c1] (d1) {a page that\\ does not change yet};
  \node[s=csky,text width=42mm,right=of a1] (a2) {the address it leads to,\\ on another company's site};
  \node[s=csky,text width=42mm,right=of b1] (b2) {its help, what it opens,\\ its state; what is drawn on it};
  \node[s=csky,text width=42mm,right=of c1] (c2) {a script, and what it would do};
  \node[s=csky,text width=42mm,right=of d1] (d2) {the moment at which there is something to do};
  \node[s=cgreen,text width=44mm,right=of a2] (a3) {told with every outline,\\ in full on request};
  \node[s=cgreen,text width=44mm,right=of b2] (b3) {told with every outline;\\ read again before the click};
  \node[s=cgreen,text width=44mm,right=of c2] (c3) {shown before it is started};
  \node[s=cgreen,text width=44mm,right=of d2] (d3) {watched by rules on the Mac,\\ without a model};
  \foreach \r in {a,b,c,d}{\draw[flow] (\r1)--(\r2); \draw[flow] (\r2)--(\r3);}
  \draw[decorate,decoration={brace,amplitude=5pt},thick,draw=black!60] ($(a3.north east)+(2mm,0)$)--($(d3.south east)+(2mm,0)$) coordinate[midway] (mid);
  \node[s=corange,text width=22mm,anchor=west] at ($(mid)+(4mm,0)$) {\textbf{Model}\\ decides what\\ to make of it};
\end{tikzpicture}

%% file: sections/conversation.tex
\section{Conversation}
\label{sec:conversation}

\begin{figure}[!htb]
  \centering\resizebox{\linewidth}{!}{\input{figures/lanes}}
  \caption{A request and an addition made while Stoop works (schematic). Speech is transcribed while the user talks. While they speak, no new action that changes anything starts; their words then join the running task.}
  \label{fig:lanes}
\end{figure}
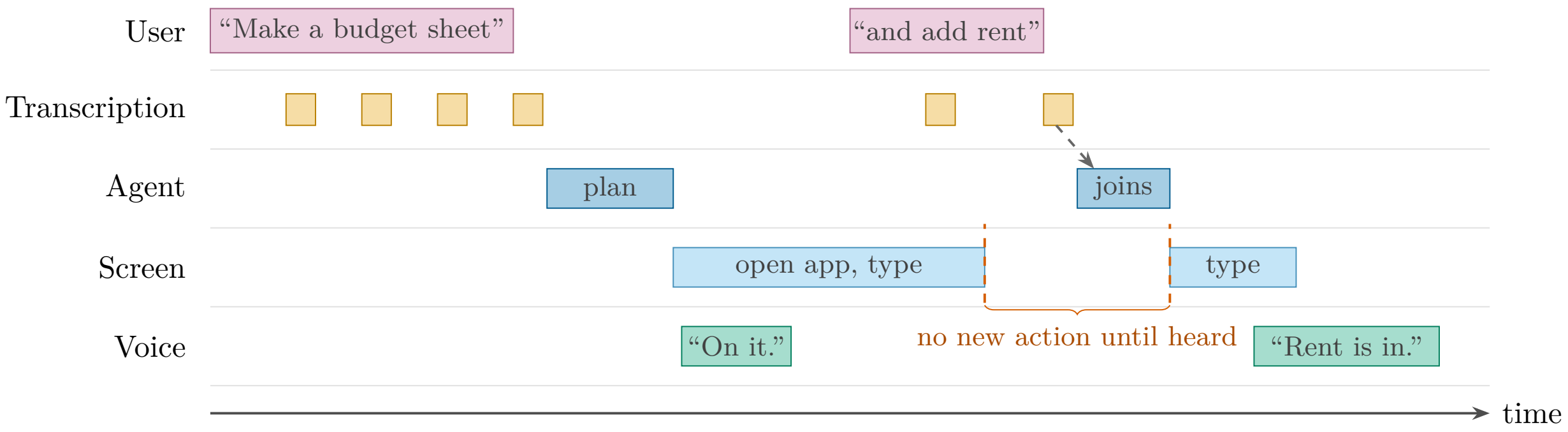

The conversation is full duplex: the microphone stays open while Stoop speaks and while it acts. \Cref{fig:lanes} shows an example in which the user adds to a request while work is in progress.

\subsection{Taking turns}

\begin{figure}[!htb]
  \centering\resizebox{.97\linewidth}{!}{\input{figures/turns}}
  \caption{States of the user's turn. The dashed line marks sound that did not count as the user speaking.}
  \label{fig:turns}
\end{figure}
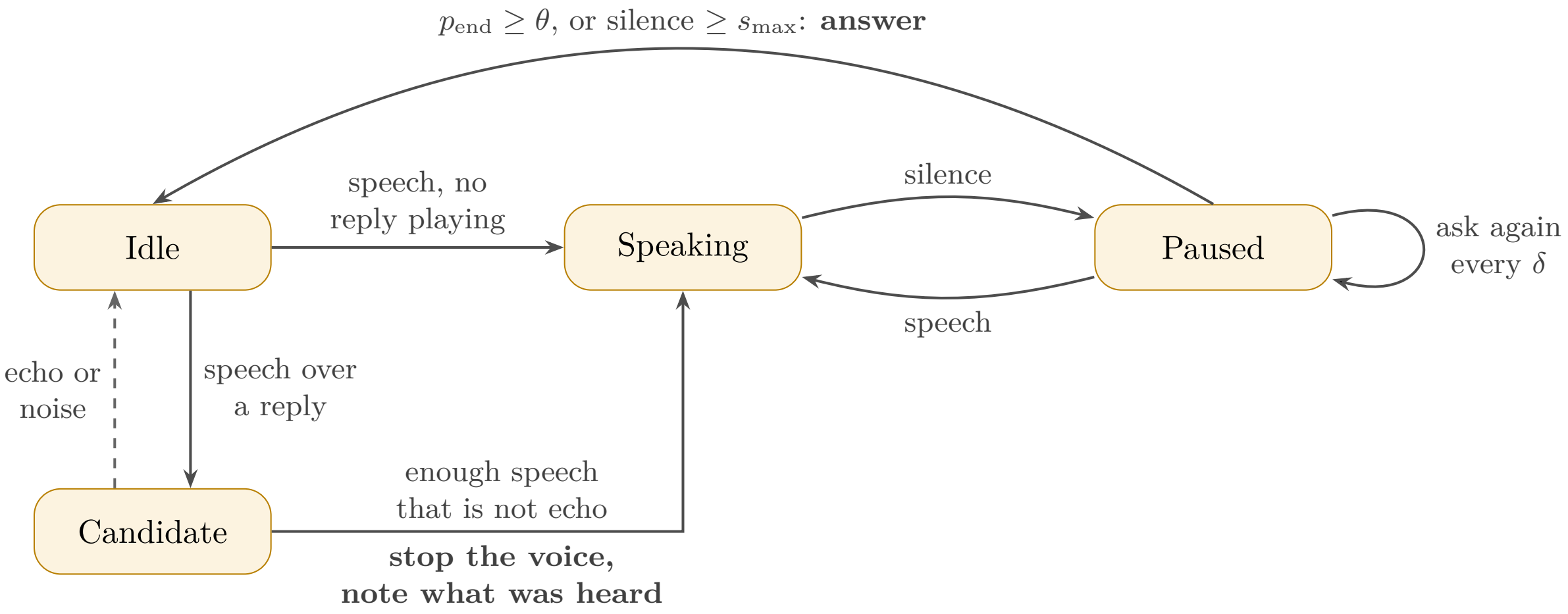

\Cref{fig:turns} gives the states of the user's side. A voice activity detector labels short frames of sound. When speech stops, the turn model~\cite{smartturn} estimates the probability $p_{\text{end}}$ that the
speaker has finished. The turn ends if $p_{\text{end}}\ge\theta$; otherwise the model is asked again every $\delta$ seconds, since a longer silence is itself evidence, and the turn ends in any case after a silence of
$s_{\max}$.

Speech over a reply must be told apart from the echo of the reply. Let $\ell$ be the level of a microphone frame and $r$ the level of the sound being played at that moment, both in decibels. With a calibrated return loss $e$ and a margin $m$, a
frame counts as echo when
\begin{equation}
  \ell < r - e + m .
  \label{eq:echo}
\end{equation}
The reply is interrupted when a share $\rho$ of the frames in a short window contains speech and is not echo. Playback stops at once.

The agent must then learn what the user heard, because it has usually written more than was spoken. Each sentence $j$ of the reply has text $w_j$ and occupies the samples $[a_j,b_j)$ of the output. With $n$ samples played, Stoop keeps every sentence with $b_j\le n$
and the fraction $(n-a_j)/(b_j-a_j)$ of the sentence that was cut, shortened to a whole word. This text accompanies the next request.

\paragraph{Following one voice.}
An open microphone also hears a television and other people. Stoop takes the first voice after it wakes for the user's, and compares later turns with it through a small speaker model~\cite{campp}. A turn in another voice starts nothing and adds nothing to a task. If it cut off a reply, Stoop repeats the sentence and goes on. Whoever says the assistant's name is followed from then on. Telling voices apart needs about a second of speech, so anything under 0.8~s is accepted from everyone, and ``stop'' works whoever says it. The voice is remembered only while Stoop is awake.

\subsection{When an answer is settled}
\label{sec:settle}

An assistant that waits for certainty is slow, and one that answers at the first pause may answer the wrong request. Stoop answers early and allows the answer to be withdrawn. An answer to the user's
turns $u_1,\dots,u_k$ is \emph{unsettled} until one of two events: the user hears some of it, or the agent acts on the computer. Before that point, nothing about the answer has reached the user or the machine, so it can be dropped without a trace.

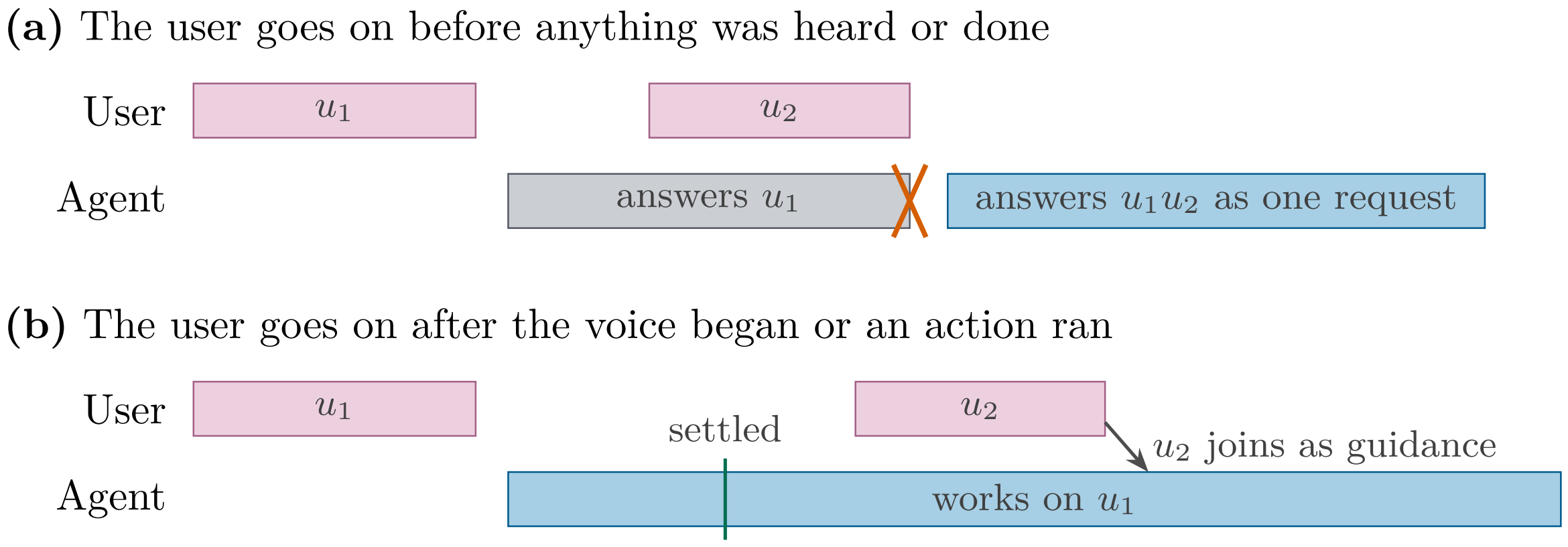
\begin{figure}[!htb]
  \centering\resizebox{.95\linewidth}{!}{\input{figures/settle}}
  \caption{The settlement rule. In (a) the first answer is withdrawn and the two turns become one request. In (b) the second turn guides the task that is running.}
  \label{fig:settle}
\end{figure}

\Cref{alg:settle} states the rule. If the user speaks again while the answer is unsettled, it is cancelled and one new request contains all the turns. If the answer is settled, the new words are guidance to the work in progress. \Cref{fig:settle} shows both cases.
The rule covers a pause inside a sentence and a quick correction in the same way, and needs no classifier to separate them.

\begin{algorithm}[!htb]
\caption{Handling a finished turn $u$ of the user}
\label{alg:settle}
\begin{algorithmic}[1]
\Require the task $T$ that is running or whose answer is still unheard, if any; its turns $U_T$; flags $\mathit{heard}_T$ and $\mathit{acted}_T$
\If{there is no such task}
  \State start a task for $u$
\ElsIf{$\neg\mathit{heard}_T$ \textbf{and} $\neg\mathit{acted}_T$} \Comment{unsettled}
  \State cancel $T$ and discard its answer
  \State start a task for the turns $U_T$ followed by $u$
\Else \Comment{settled}
  \State pass $u$ to $T$ as guidance for its next model call
\EndIf
\end{algorithmic}
\end{algorithm}

One more condition protects the user: an action that would change something waits while the user is speaking. If they said something new, the action is returned to the agent with their words, and the agent decides whether it still applies.

\subsection{Transcribing a turn as it grows}

The interface shows the user's words as they speak, so the same turn is transcribed several times, each time with more sound. Decoding every transcript from the start would repeat almost all of the work. Stoop uses the previous transcript as a draft and
lets the model verify it, as in speculative decoding~\cite{specdec}, with the difference that the draft comes from the past and needs no second model.

\begin{figure}[!htb]
  \centering\resizebox{.86\linewidth}{!}{\input{figures/draft}}
  \caption{The last transcript serves as a draft. Tokens on which the model agrees are accepted in one pass; ordinary decoding starts at the first difference.}
  \label{fig:draft}
\end{figure}
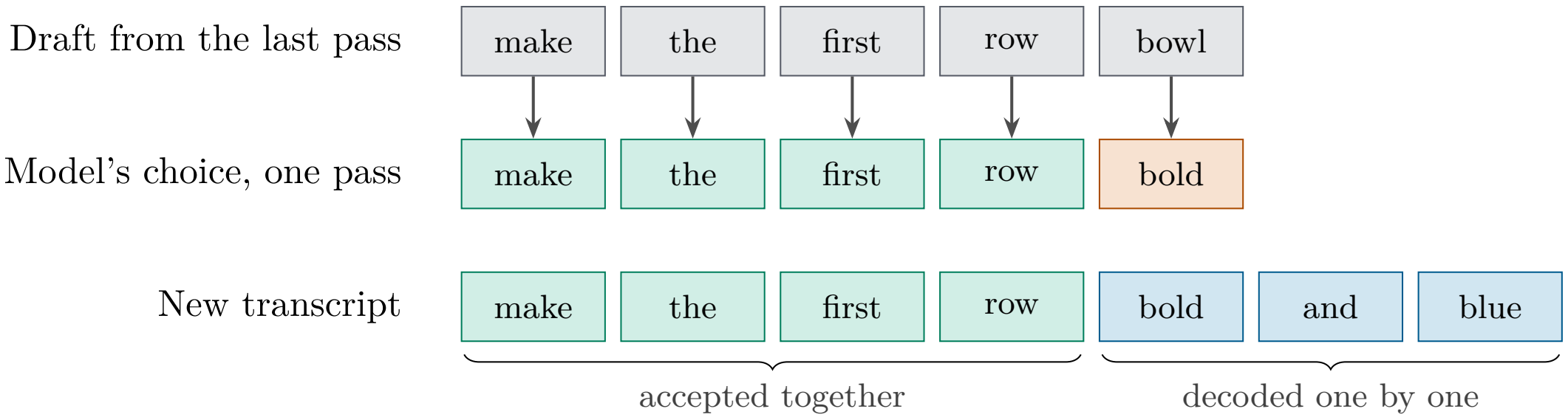

Let $x$ be the sound so far and $d_1,\dots,d_n$ the tokens of the draft. One pass of the decoder over the draft gives its own choice at each position,
\begin{equation}
  y_i=\arg\max_{t}\; p\bigl(t \mid x, d_1,\dots,d_{i-1}\bigr), \qquad i=1,\dots,n+1 .
  \label{eq:draft}
\end{equation}
Let $m$ be the largest number such that $y_i=d_i$ for all $i\le m$. The tokens $d_1,\dots,d_m$ and $y_{m+1}$ are accepted together. Decoding continues from there, and picks up the draft again when the last accepted token appears near its expected place in it. Because every accepted
token is the model's own choice given the tokens before it, the result equals greedy decoding, except where two tokens are tied to within rounding. \Cref{fig:draft} gives an example.

\subsection{One processor for hearing and speaking}

\begin{figure}[!htb]
  \centering\resizebox{.9\linewidth}{!}{\input{figures/interleave}}
  \caption{Hearing takes precedence between pieces of speech (schematic). Numbers are frames in a piece. The voice stops once the interruption is confirmed.}
  \label{fig:interleave}
\end{figure}
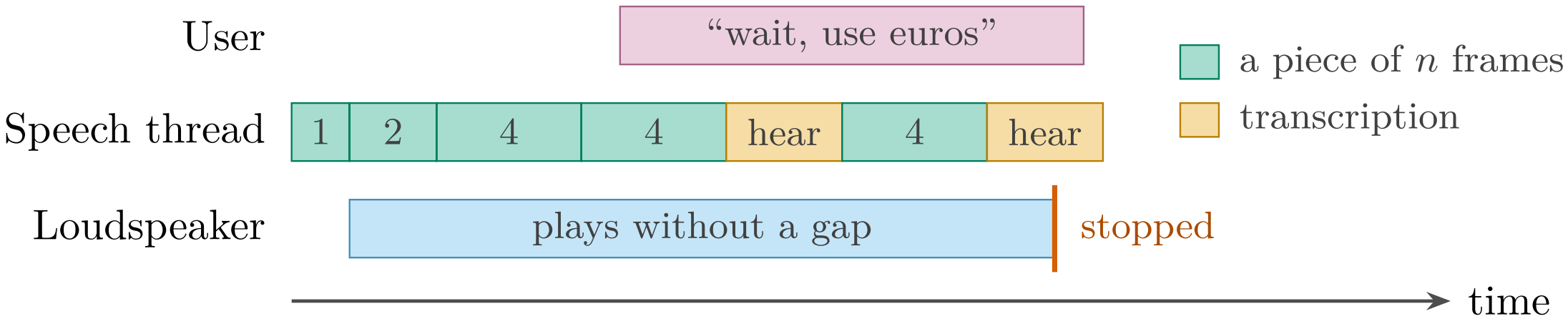

Recognition and synthesis run on the same graphics processor through MLX~\cite{mlx}, in one thread. If synthesis held it for a whole sentence, a person who cut in would not be understood until the sentence was complete. Stoop therefore synthesises in pieces and looks for
waiting recognition between them (\cref{fig:interleave}). With $c$ the time to make one piece, recognition waits at most $c$.

Small pieces give a short wait and a quick start, while large pieces make better use of the processor. The pieces of a sentence grow from one to two to four frames, each frame being about 80~ms of sound. The first can be played early, and later ones build up a reserve that covers the time spent on recognition.

\subsection{Keeping a long conversation quick}

\begin{figure}[!htb]
  \centering\resizebox{.9\linewidth}{!}{\input{figures/renew}}
  \caption{A long session is replaced in the background. The user never waits for the notes.}
  \label{fig:renew}
\end{figure}
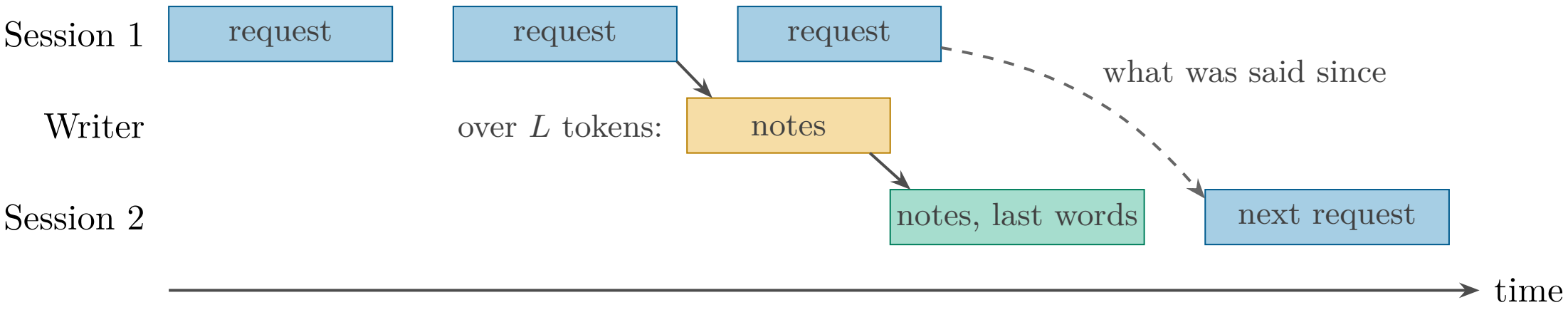

The agent's model reads the whole conversation at every call, so long conversations become slow. When a session exceeds $L$ tokens, a separate session writes notes from its record, and a new one starts from these notes and the last few exchanges word for
word (\cref{fig:renew}). The user continues in the first session meanwhile. The change takes place between two requests, and whatever was said after the notes were begun is passed on with the next one.

%% file: figures/lanes.tex
\begin{tikzpicture}[x=9.6mm,y=9mm]
  \foreach \y/\t in {4/User,3/Transcription,2/Agent,1/Screen,0/Voice} {\node[anchor=east] at (-0.15,\y) {\t}; \draw[black!12] (0,\y-0.5)--(15.2,\y-0.5);}
  \draw[bar=cpurple] (0,3.72) rectangle node[note]{``Make a budget sheet''} (3.6,4.28);
  \foreach \a in {0.9,1.8,2.7,3.6} {\draw[bar=corange] (\a,2.8) rectangle (\a+.35,3.2);}
  \draw[bar=cblue] (4.0,1.75) rectangle node[note]{plan} (5.5,2.25);
  \draw[bar=csky] (5.5,.75) rectangle node[note]{open app, type} (9.2,1.25);
  \draw[bar=cgreen] (5.6,-.25) rectangle node[note]{``On it.''} (6.9,.25);
  \draw[bar=cpurple] (7.6,3.72) rectangle node[note]{``and add rent''} (9.9,4.28);
  \foreach \a in {8.5,9.9} {\draw[bar=corange] (\a,2.8) rectangle (\a+.35,3.2);}
  \draw[bar=cblue] (10.3,1.75) rectangle node[note]{joins} (11.4,2.25);
  \draw[bar=csky] (11.4,.75) rectangle node[note]{type} (12.9,1.25);
  \draw[bar=cgreen] (12.4,-.25) rectangle node[note]{``Rent is in.''} (14.6,.25);
  \draw[back] (10.05,2.8) -- (10.5,2.25);
  \draw[dashed,cred,thick] (9.2,.55)--(9.2,1.55); \draw[dashed,cred,thick] (11.4,.55)--(11.4,1.55);
  \draw[decorate,decoration={brace,mirror,amplitude=3pt},cred] (9.2,.52)--(11.4,.52) node[midway,below=3pt,note,text=cred!80!black]{no new action until heard};
  \draw[flow] (0,-.85) -- (15.2,-.85) node[right]{time};
\end{tikzpicture}

%% file: figures/turns.tex
\begin{tikzpicture}[st/.style={draw=corange!80!black,fill=corange!12,rounded corners=8pt,minimum width=25mm,minimum height=9mm,align=center}]
  \node[st] (idle) at (0,0) {Idle};
  \node[st] (speak) at (5.6,0) {Speaking};
  \node[st] (pause) at (11.2,0) {Paused};
  \node[st] (cand) at (0,-3) {Candidate};
  \draw[flow] (idle) -- node[note,above]{speech, no\\ reply playing} (speak);
  \draw[flow] (speak) to[bend left=14] node[note,above]{silence} (pause);
  \draw[flow] (pause) to[bend left=14] node[note,below]{speech} (speak);
  \draw[flow] (pause.north) to[bend right=30] node[note,above]{$p_{\text{end}}\ge\theta$, or silence $\ge s_{\max}$: \textbf{answer}} (idle.north);
  \draw[flow] (pause) edge[loop right,looseness=5] node[note,right]{ask again\\ every $\delta$} (pause);
  \draw[flow] ($(idle.south)+(4mm,0)$) -- node[note,right]{speech over\\ a reply} ($(cand.north)+(4mm,0)$);
  \draw[back] ($(cand.north)+(-4mm,0)$) -- node[note,left]{echo or\\ noise} ($(idle.south)+(-4mm,0)$);
  \draw[flow] (cand) -| node[note,pos=.28,above]{enough speech\\ that is not echo} node[note,pos=.28,below]{\textbf{stop the voice,}\\ \textbf{note what was heard}} (speak);
\end{tikzpicture}

%% file: figures/settle.tex
\begin{tikzpicture}[x=9mm,y=7.5mm]
  \node[anchor=west] at (-1.9,3.9) {\textbf{(a)} The user goes on before anything was heard or done};
  \node[anchor=east] at (-.1,3) {User}; \node[anchor=east] at (-.1,2) {Agent};
  \draw[bar=cpurple] (0,2.7) rectangle node[note]{$u_1$} (2.6,3.3); \draw[bar=cpurple] (4.2,2.7) rectangle node[note]{$u_2$} (6.6,3.3);
  \draw[bar=cgrey] (2.9,1.7) rectangle node[note]{answers $u_1$} (6.6,2.3); \draw[cred,very thick] (6.45,1.6)--(6.75,2.4) (6.45,2.4)--(6.75,1.6);
  \draw[bar=cblue] (6.95,1.7) rectangle node[note]{answers $u_1u_2$ as one request} (11.9,2.3);
  \node[anchor=west] at (-1.9,.6) {\textbf{(b)} The user goes on after the voice began or an action ran};
  \node[anchor=east] at (-.1,-.3) {User}; \node[anchor=east] at (-.1,-1.3) {Agent};
  \draw[bar=cpurple] (0,-.6) rectangle node[note]{$u_1$} (2.6,0); \draw[bar=cpurple] (6.1,-.6) rectangle node[note]{$u_2$} (8.4,0);
  \draw[bar=cblue] (2.9,-1.6) rectangle node[note]{works on $u_1$} (12.6,-1.0);
  \draw[thick,cgreen!70!black] (4.9,-1.75)--(4.9,-.85) node[above,note]{settled};
  \draw[flow] (8.4,-.45) -- (8.8,-1.0) node[midway,right=2pt,note]{$u_2$ joins as guidance};
\end{tikzpicture}

%% file: figures/draft.tex
\begin{tikzpicture}[tok/.style={draw=#1!80!black,fill=#1!18,minimum width=13.5mm,minimum height=6.5mm,inner sep=1pt,font=\footnotesize},node distance=1.2mm]
  \node[anchor=east] (l1) at (0,0) {Draft from the last pass};
  \foreach \w [count=\i] in {make,the,first,row,bowl} {\node[tok=cgrey] (d\i) at (\i*1.5-.4,0) {\w};}
  \node[anchor=east] at (0,-1.25) {Model's choice, one pass};
  \foreach \w/\c [count=\i] in {make/cgreen,the/cgreen,first/cgreen,row/cgreen,bold/cred} {\node[tok=\c] (m\i) at (\i*1.5-.4,-1.25) {\w}; \draw[flow] (d\i)--(m\i);}
  \node[anchor=east] at (0,-2.5) {New transcript};
  \foreach \w/\c [count=\i] in {make/cgreen,the/cgreen,first/cgreen,row/cgreen,bold/cblue,and/cblue,blue/cblue} {\node[tok=\c] at (\i*1.5-.4,-2.5) {\w};}
  \draw[decorate,decoration={brace,mirror,amplitude=4pt}] (.45,-2.95)--(6.25,-2.95) node[midway,below=4pt,note]{accepted together};
  \draw[decorate,decoration={brace,mirror,amplitude=4pt}] (6.45,-2.95)--(10.75,-2.95) node[midway,below=4pt,note]{decoded one by one};
\end{tikzpicture}

%% file: figures/interleave.tex
\begin{tikzpicture}[x=8mm,y=8mm]
  \node[anchor=east] at (-.1,1) {User}; \node[anchor=east] at (-.1,0) {Speech thread}; \node[anchor=east] at (-.1,-1) {Loudspeaker};
  \draw[bar=cgreen] (0,-.3) rectangle (.6,.3) (.6,-.3) rectangle (1.5,.3) (1.5,-.3) rectangle (3,.3) (3,-.3) rectangle (4.5,.3);
  \draw[bar=corange] (4.5,-.3) rectangle node[note]{hear} (5.7,.3);
  \draw[bar=cgreen] (5.7,-.3) rectangle (7.2,.3); \draw[bar=corange] (7.2,-.3) rectangle node[note]{hear} (8.4,.3);
  \node[note] at (.3,0) {1}; \node[note] at (1.05,0) {2}; \node[note] at (2.25,0) {4}; \node[note] at (3.75,0) {4}; \node[note] at (6.45,0) {4};
  \draw[bar=cpurple] (3.4,.7) rectangle node[note]{``wait, use euros''} (8.2,1.3);
  \draw[bar=csky] (.6,-1.3) rectangle node[note]{plays without a gap} (7.9,-.7);
  \draw[cred,very thick] (7.9,-1.45)--(7.9,-.55); \node[note,anchor=west,text=cred!80!black] at (8.0,-1) {stopped};
  \draw[flow] (0,-1.75)--(12,-1.75) node[right]{time};
  \draw[bar=cgreen] (9.2,.55) rectangle +(.4,.35) node[note,right=1pt,yshift=-4pt]{a piece of $n$ frames}; \draw[bar=corange] (9.2,-.05) rectangle +(.4,.35) node[note,right=1pt,yshift=-4pt]{transcription};
\end{tikzpicture}

%% file: figures/renew.tex
\begin{tikzpicture}[x=10mm,y=9mm]
  \node[anchor=east] at (-.1,1) {Session 1}; \node[anchor=east] at (-.1,0) {Writer}; \node[anchor=east] at (-.1,-1) {Session 2};
  \draw[bar=cblue] (0,.7) rectangle node[note]{request} (2.2,1.3); \draw[bar=cblue] (2.8,.7) rectangle node[note]{request} (5,1.3); \draw[bar=cblue] (5.6,.7) rectangle node[note]{request} (7.6,1.3);
  \draw[bar=corange] (5.1,-.3) rectangle node[note]{notes} (7.1,.3); \draw[bar=cgreen] (7.1,-1.3) rectangle node[note]{notes, last words} (9.6,-.7);
  \draw[bar=cblue] (10.2,-1.3) rectangle node[note]{next request} (12.6,-.7);
  \draw[flow] (5,.7)--(5.35,.3); \node[note,anchor=east] at (5.0,0) {over $L$ tokens:}; \draw[flow] (6.9,-.3)--(7.3,-.7); \draw[back] (7.6,.85) to[bend left=20] node[note,above right]{what was said since} (10.2,-.8);
  \draw[flow] (0,-1.8)--(12.9,-1.8) node[right]{time};
\end{tikzpicture}

%% file: sections/acting.tex
\section{Seeing and Acting}
\label{sec:acting}

\subsection{The screen as text}

macOS describes the contents of most windows to assistive software: buttons with their labels, fields with their values, and the text of documents. Stoop reads this description and gives the agent an outline with one line for each element, consisting of an identifier, a role, a label, a value and a place.
The agent can then name a target exactly, where a model working from pixels has to estimate coordinates.

\begin{figure}[!htb]
  \centering\resizebox{\linewidth}{!}{\input{figures/observe}}
  \caption{How an observation is chosen. A picture is sent only when the outline of the window says next to nothing, or when the agent asks for one.}
  \label{fig:observe}
\end{figure}
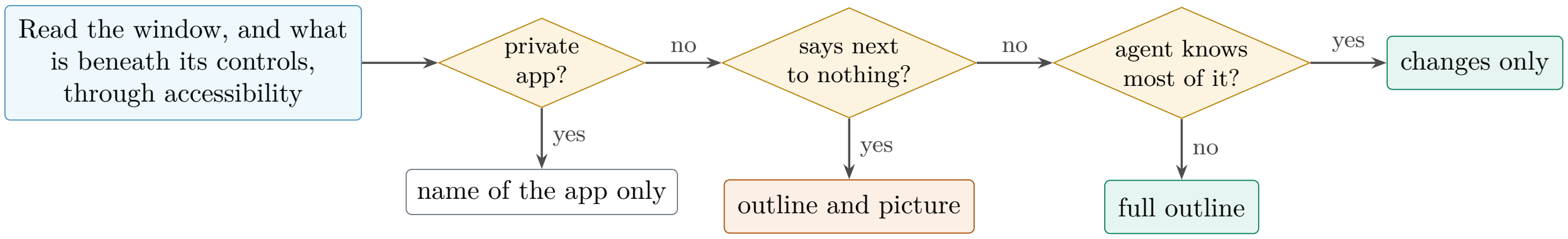

Some applications draw their own controls and describe almost none of them. \Cref{fig:observe} shows how Stoop chooses what to send. If fewer than a handful of elements in a sizeable window have any words, the picture of the window is attached to the outline. Text in the picture is
recognised on the Mac, so that the checks of \cref{sec:boundary} apply to it as well.

\subsection{Unfolding a control}
\label{sec:unfold}

A label is what an application chose to show. Applications tell assistive software more than that, and Stoop passes it on. Each line of the outline is \emph{unfolded}: after the label and the value come those facts that the two do not already contain. \Cref{tab:unfold} lists them. The link of the mail in \cref{sec:beneath} reads
\begin{center}
\texttt{link "FIND OUT WHO" [to fkm.com.pl]}
\end{center}
and a link that stays on the page's own site has no such mark, so that its absence says something too.

\begin{table}[!htb]
  \centering\small
  \caption{What is told of a control beyond its role, label and value. We asked 13 applications and ten web pages in two browsers for all properties of their controls, and kept those that say something to a reader.}
  \label{tab:unfold}
  \begin{tabular}{@{}>{\raggedright\arraybackslash}p{.16\linewidth}>{\raggedright\arraybackslash}p{.48\linewidth}>{\raggedright\arraybackslash}p{.28\linewidth}@{}}
    \toprule
    Fact & Example & Told when \\
    \midrule
    Destination & \texttt{link "Donate" [to fsf.org]} & the site is not that of the page \\
    \addlinespace
    Help & \texttt{button "Share" help "Share the selected items"} & it adds to the label \\
    \addlinespace
    File & the name of the file that an entry stands for & another name is shown \\
    \addlinespace
    Meaning & \texttt{stepper = "-1" means "PM"} & the value is a code or an abbreviation \\
    \addlinespace
    Shortcut, menu & \texttt{[opens menu]} & the role does not say so \\
    \addlinespace
    State & \texttt{[folded]}, \texttt{[selected]}, \texttt{[required]}, \texttt{[not valid]}, \texttt{[busy]} & it holds \\
    \bottomrule
  \end{tabular}
\end{table}

The outline is read with every step, so it has to stay short. It names the site of a link and not the address, which can be hundreds of characters long. Everything else is there on request. A tool named \texttt{unfold} takes a control, or any place in a picture, and returns all that the application tells of it: the whole address, the properties that the outline leaves out, and for a file its content. Nothing is clicked for this, and nothing is fetched.

Some things stay folded because no application tells them. Neither of the two browsers says where a form sends what is entered, and a button that runs a program in the page has no address. The agent is told that this is not known, and not that there is nothing.

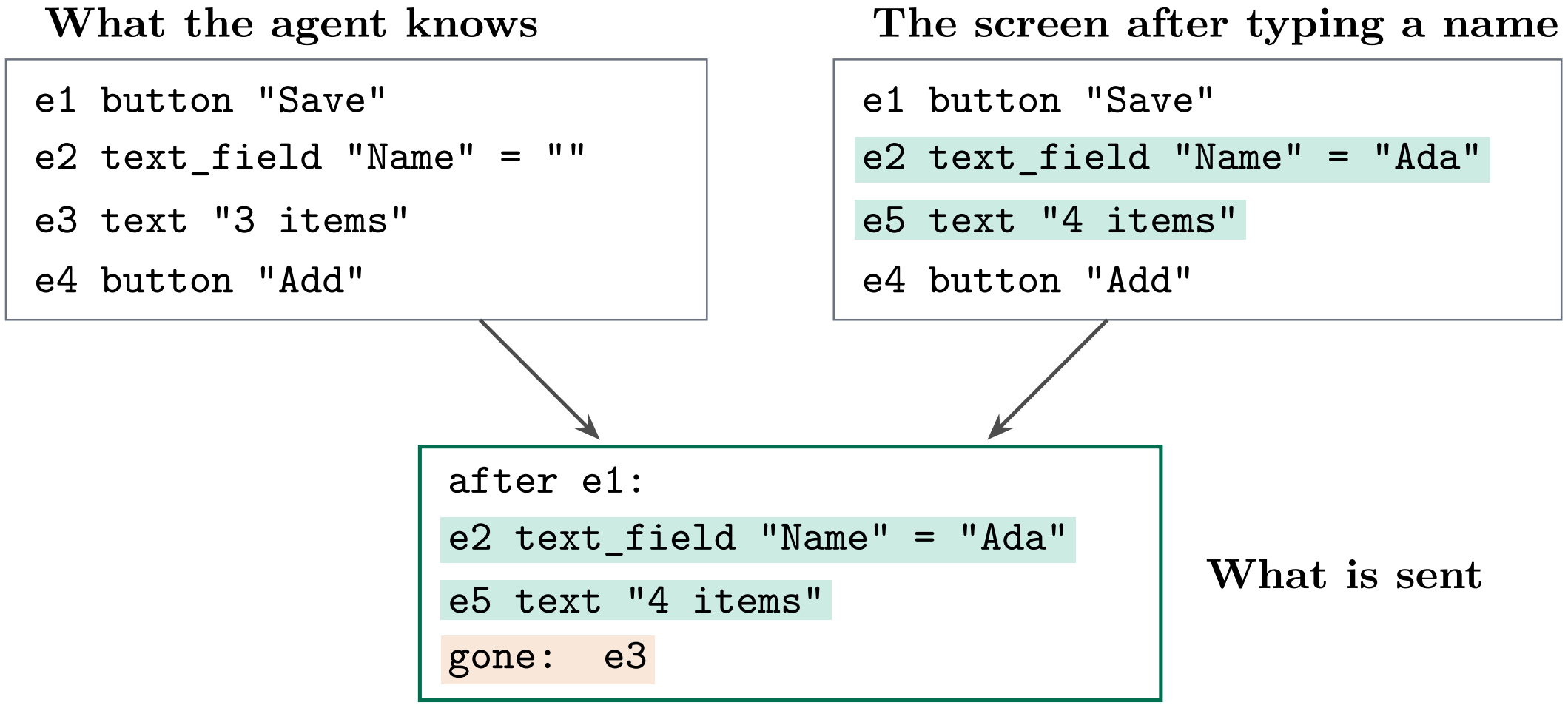
\begin{figure}[!htb]
  \centering\resizebox{.86\linewidth}{!}{\input{figures/delta}}
  \caption{A change report. Identifiers of unchanged elements remain valid, so the agent can continue to use them.}
  \label{fig:delta}
\end{figure}

\paragraph{Reporting changes.}
Most of a window stays the same after an action. Let $P$ be the multiset of lines the agent was last told and $N$ the lines of the window now, both without screen positions, which shift when anything above them changes. Stoop sends $N\setminus P$, each group preceded by the element it follows, and the identifiers in $P\setminus N$ (\cref{fig:delta}).
It returns to the full outline if the difference would exceed 60\% of it, or if the differences sent since the last full outline add up to more than one. A model that asks to look always receives the full outline, since the agent may have dropped earlier results from its context.

\subsection{Several operations in one model call}
\label{sec:compound}

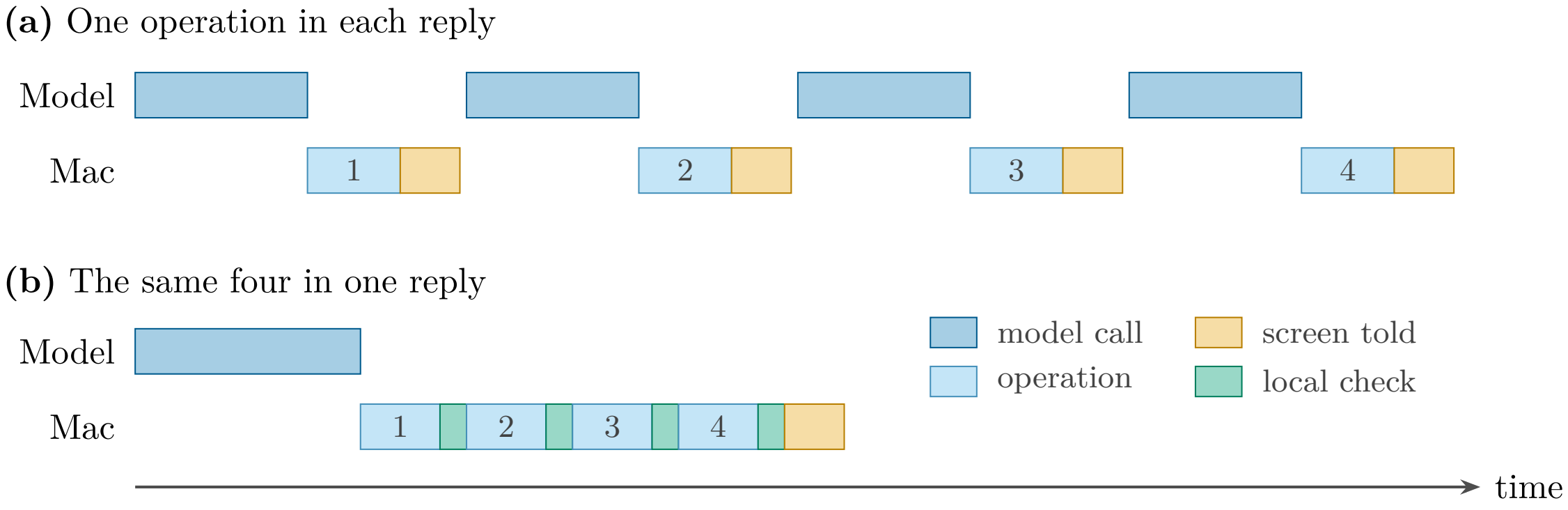
\begin{figure}[!htb]
  \centering\resizebox{.92\linewidth}{!}{\input{figures/compound}}
  \caption{Four operations in four replies and in one (schematic). The checks between operations are made on the Mac.}
  \label{fig:compound}
\end{figure}

Let $t_m$ be the time of a model call and $t_a$ the time to perform an operation and let the application respond. A task of $n$ operations sent one at a time takes $n(t_m+t_a)$. With $b$ operations in each call it takes
\begin{equation}
  \frac{n}{b}\,t_m + n\,t_a ,
  \label{eq:batch}
\end{equation}
so the share of the model falls as $1/b$, although a longer reply takes somewhat longer to write. The input of the model behaves in the same way: the conversation is read $n/b$ times. The agent sends such a list through a tool named \texttt{steps} (\cref{fig:compound}).

A list is useful only if it is safe to write down in advance. The agent plans on the screen it has seen, and the second step often concerns something that the first will open. Three properties make this work.

\begin{figure}[!htb]
  \centering\resizebox{.84\linewidth}{!}{\input{figures/binding}}
  \caption{Late binding of a step's target. The dashed line is another look at the screen, without the model.}
  \label{fig:binding}
\end{figure}
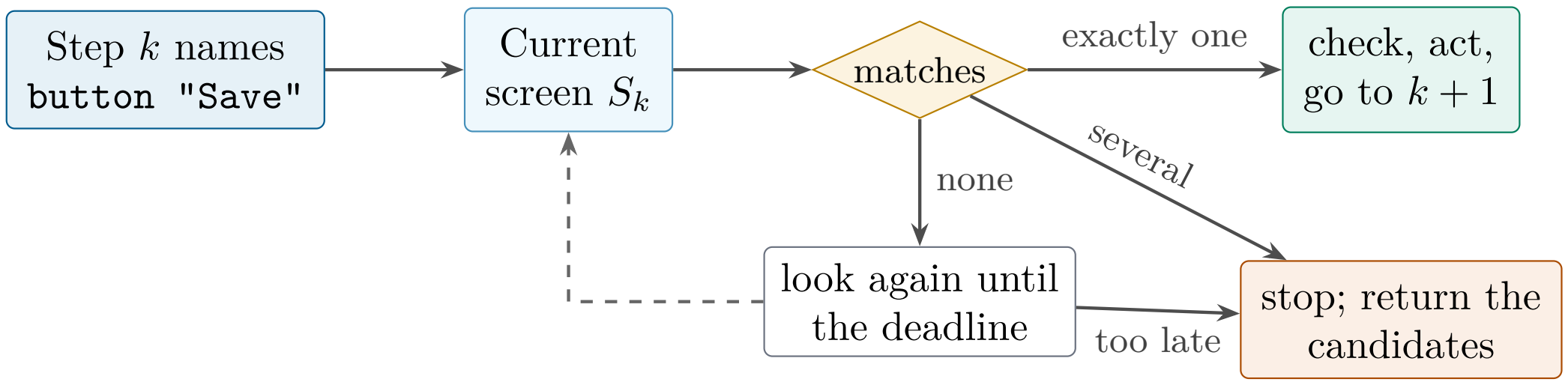

\begin{enumerate}
  \item \emph{Late binding.} A step may name its target by what is written on it. The name is resolved on the screen as it is when the step's turn comes (\cref{fig:binding}). An exact label takes precedence over a prefix and a prefix over a part of a label. If nothing matches, Stoop looks again until a deadline, because the element may be about to appear. If several match, it stops and returns them. A step that
  uses an identifier is bound to the element with the same role, label and position among its equals.
  \item \emph{Stopping early.} Execution stops at the first step that fails or is refused. The result states what each completed step changed, and how many were left out.
  \item \emph{Checking each step.} Every step passes the gate of \cref{sec:boundary} when it is about to run, on the screen as it is then.
\end{enumerate}

\Cref{alg:steps} combines them. Steps that turn a page report all the text that came into view and are skipped once the end has been reached, so a long document can be read with one call.

\begin{algorithm}[!htb]
\caption{Running a list of steps $a_1,\dots,a_b$}
\label{alg:steps}
\begin{algorithmic}[1]
\State $S \gets$ the current screen; \ $R \gets$ empty report
\For{$k = 1,\dots,b$}
  \If{$a_k$ repeats a page turn that changed nothing}
    \State note that the end was reached; \textbf{continue}
  \EndIf
  \State $e \gets \Call{Bind}{a_k, S}$ \Comment{may look again until the deadline}
  \If{$e$ is missing or ambiguous} \State \Return $R$, the reason, and the screen \EndIf
  \If{the gate refuses $(a_k,e)$} \State \Return $R$, the reason, and the screen \EndIf
  \State perform $a_k$ on $e$; \ $S' \gets$ the screen once it has changed or a short wait is over
  \State add to $R$ what $a_k$ changed between $S$ and $S'$; \ $S \gets S'$
\EndFor
\State \Return $R$ and the screen
\end{algorithmic}
\end{algorithm}

\subsection{Waiting without a model}
\label{sec:watch}

``When the build is done, send it to Ann.'' The usual ways to serve this request are to look again at intervals, which costs a model call for each look, or to let a model judge every change, which is dear on a page that changes often. If a look costs $c$ and is taken every $\Delta$ seconds, a wait of $T$ seconds costs $cT/\Delta$, all but the last for nothing.

\begin{figure}[!htb]
  \centering\resizebox{\linewidth}{!}{\input{figures/watch}}
  \caption{Waiting for an event. Each layer is asked only if the one before it found something, and each costs more than the one before it. The model is asked first and last.}
  \label{fig:watch}
\end{figure}
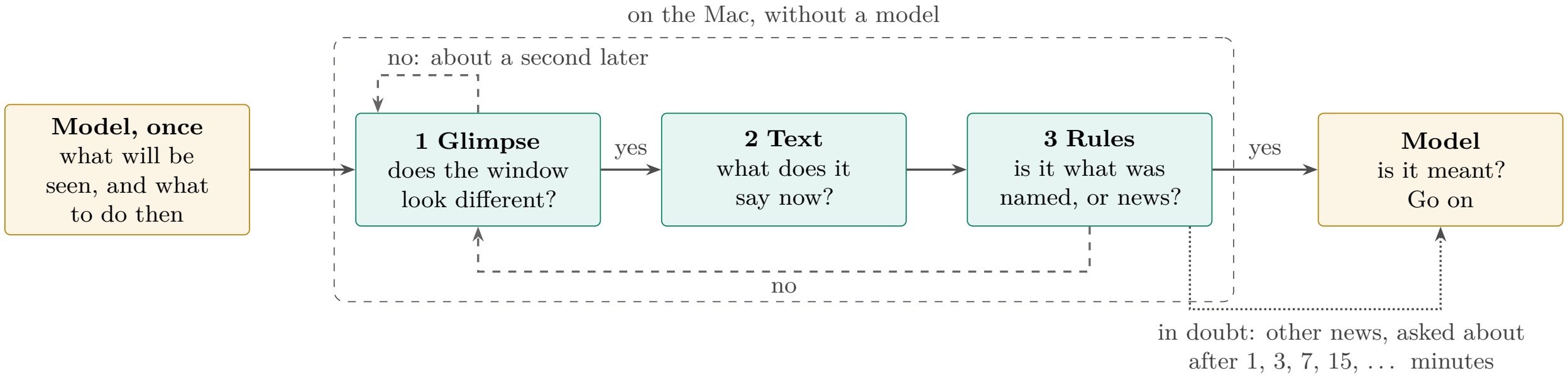

In Stoop the agent writes the condition down once and ends its turn. It names the window, what will be seen when the time has come, and what it will do then. What will be seen can be words that appear or go away, a number that reaches a value, a window that stands still, or anything new. From then on rules on the Mac take over (\cref{fig:watch}).

\begin{enumerate}
  \item \emph{Glimpse.} About once a second, a small grey picture of the window is compared with the one before it. It is discarded afterwards. This also works for a window that is covered by others.
  \item \emph{Text.} If the picture differs, the text of the window is read, from the accessibility description or, where that says next to nothing, by recognising the words in a picture on the Mac.
  \item \emph{Rules.} The text is compared with what was named, and with what the agent has been told before. A line that differs from a known one only in its digits, such as a clock, is not news, and neither is what the agent did itself. A page that does not change by itself, such as the results of a search, can be loaded anew at intervals.
  \item \emph{Model.} Only when a rule holds is the agent woken, with what has changed, and goes on with the request.
\end{enumerate}

A condition that is named too exactly is missed: the agent waits for ``Save'' where the page will say ``Saved''. Stoop therefore also allows for \emph{doubt}. If what was named has not come but other news has, the agent is asked after one minute, and then after two, four and eight more. Over a wait of $T$ minutes this asks at most $\lfloor\log_2(T+1)\rfloor$ questions, and none while nothing happens at all.

The permission to act travels with the condition. What the agent does when it wakes is judged against the request for which the watch was set, and not against whatever was said last. Private applications cannot be watched, and what is read stays on the Mac until a rule holds.

\subsection{Work in parallel}

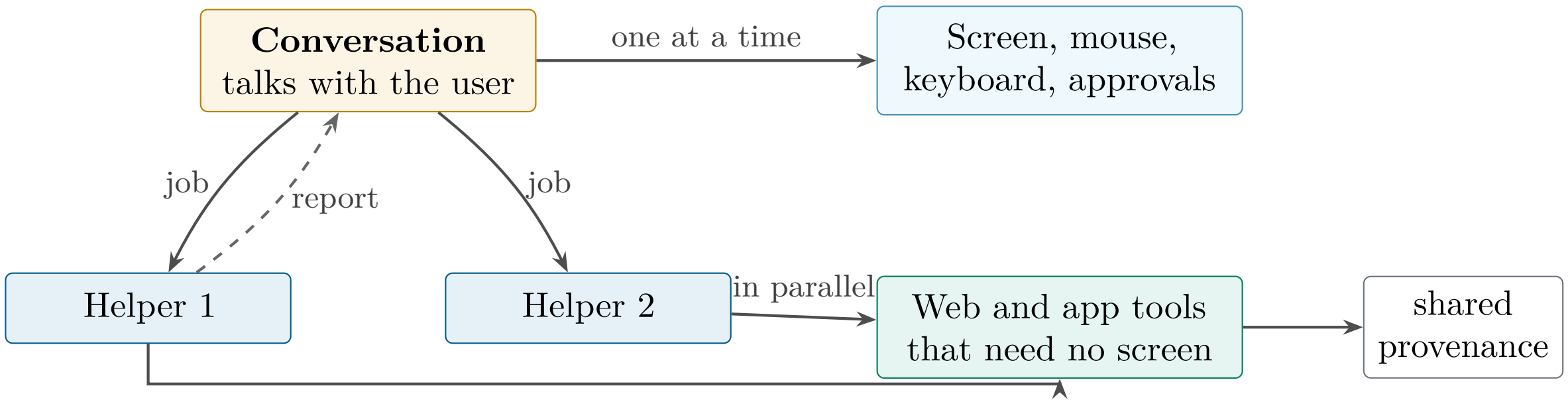
\begin{figure}[!htb]
  \centering\resizebox{.95\linewidth}{!}{\input{figures/helpers}}
  \caption{Helpers divide tools by the resource they need. Work that needs the screen or the user's approval takes turns in the conversation.}
  \label{fig:helpers}
\end{figure}

One session does one thing at a time, and while it works it cannot answer. Stoop lets the conversation hand a job to a helper, which is another session of the same agent. What a helper may use follows from the resource a tool needs. There is one screen, one mouse and one person who can approve, and these remain with the
conversation. Everything else can run in parallel (\cref{fig:helpers}). A helper's report is spoken when nobody is talking, or joins the work in progress. Helpers and the conversation share one record of where text was read, so the checks of \cref{sec:boundary} also hold for text that a helper found.

%% file: figures/observe.tex
\begin{tikzpicture}[node distance=7mm and 10mm,dec/.style={diamond,aspect=2.3,draw=corange!80!black,fill=corange!12,align=center,inner sep=1pt,font=\footnotesize}]
  \node[box=csky] (snap) {Read the window, and what\\ is beneath its controls,\\ through accessibility};
  \node[dec,right=of snap] (priv) {private\\ app?};
  \node[plain,below=8mm of priv] (hide) {name of the app only};
  \node[dec,right=of priv] (little) {says next\\ to nothing?};
  \node[dec,right=of little] (known) {agent knows\\ most of it?};
  \node[box=cgreen,right=of known] (delta) {changes only};
  \node[box=cgreen,below=8mm of known] (full) {full outline};
  \node[box=cred,below=8mm of little] (pic) {outline and picture};
  \draw[flow] (snap)--(priv); \draw[flow] (priv)--node[note,right]{yes}(hide); \draw[flow] (priv)--node[note,above]{no}(little);
  \draw[flow] (little)--node[note,right]{yes}(pic); \draw[flow] (little)--node[note,above]{no}(known);
  \draw[flow] (known)--node[note,above]{yes}(delta); \draw[flow] (known)--node[note,right]{no}(full);
\end{tikzpicture}

%% file: figures/delta.tex
\begin{tikzpicture}[ln/.style={font=\ttfamily\footnotesize,anchor=west,inner sep=1.5pt}]
  \node[font=\footnotesize\bfseries,anchor=west] at (0,.55) {What the agent knows};
  \foreach \t/\y in {{e1 button "Save"}/0,{e2 text\_field "Name" = ""}/-.45,{e3 text "3 items"}/-.9,{e4 button "Add"}/-1.35} {\node[ln] at (0,\y) {\t};}
  \draw[cgrey] (-.15,.3) rectangle (5.1,-1.65);
  \node[font=\footnotesize\bfseries,anchor=west] at (6.2,.55) {The screen after typing a name};
  \node[ln] at (6.2,0) {e1 button "Save"}; \node[ln,fill=cgreen!20] at (6.2,-.45) {e2 text\_field "Name" = "Ada"}; \node[ln,fill=cgreen!20] at (6.2,-.9) {e5 text "4 items"}; \node[ln] at (6.2,-1.35) {e4 button "Add"};
  \draw[cgrey] (6.05,.3) rectangle (11.5,-1.65);
  \node[font=\footnotesize\bfseries,anchor=west] at (8.7,-3.55) {What is sent};
  \node[ln] at (3.1,-2.85) {after e1:}; \node[ln,fill=cgreen!20] at (3.1,-3.3) {e2 text\_field "Name" = "Ada"}; \node[ln,fill=cgreen!20] at (3.1,-3.75) {e5 text "4 items"}; \node[ln,fill=cred!15] at (3.1,-4.2) {gone: e3};
  \draw[cgreen!70!black,thick] (2.95,-2.6) rectangle (8.5,-4.5);
  \draw[flow] (3.4,-1.65)--(4.3,-2.55); \draw[flow] (8.1,-1.65)--(7.2,-2.55);
\end{tikzpicture}

%% file: figures/compound.tex
\begin{tikzpicture}[x=6.6mm,y=7.5mm]
  \node[anchor=west] at (-2.2,1.95) {\textbf{(a)} One operation in each reply};
  \node[anchor=east] at (-.1,1) {Model}; \node[anchor=east] at (-.1,0) {Mac};
  \foreach \i in {0,...,3} {\draw[bar=cblue] (\i*5,.7) rectangle (\i*5+2.6,1.3); \draw[bar=csky] (\i*5+2.6,-.3) rectangle node[note]{\number\numexpr\i+1\relax} (\i*5+4.0,.3); \draw[bar=corange] (\i*5+4.0,-.3) rectangle (\i*5+4.9,.3);}
  \node[anchor=west] at (-2.2,-1.5) {\textbf{(b)} The same four in one reply};
  \node[anchor=east] at (-.1,-2.4) {Model}; \node[anchor=east] at (-.1,-3.4) {Mac};
  \draw[bar=cblue] (0,-2.7) rectangle (3.4,-2.1);
  \foreach \i in {0,...,3} {\draw[bar=csky] (3.4+\i*1.6,-3.7) rectangle node[note]{\number\numexpr\i+1\relax} (4.6+\i*1.6,-3.1); \draw[draw=cgreen!80!black,fill=cgreen!40] (4.6+\i*1.6,-3.7) rectangle (5.0+\i*1.6,-3.1);}
  \draw[bar=corange] (9.8,-3.7) rectangle (10.7,-3.1);
  \draw[flow] (0,-4.2)--(20.3,-4.2) node[right]{time};
  \draw[bar=cblue] (12,-2.35) rectangle +(.7,.4) node[note,right=2pt,yshift=-4pt]{model call}; \draw[bar=csky] (12,-3.0) rectangle +(.7,.4) node[note,right=2pt,yshift=-4pt]{operation};
  \draw[bar=corange] (16,-2.35) rectangle +(.7,.4) node[note,right=2pt,yshift=-4pt]{screen told}; \draw[draw=cgreen!80!black,fill=cgreen!40] (16,-3.0) rectangle +(.7,.4) node[note,right=2pt,yshift=-4pt]{local check};
\end{tikzpicture}

%% file: figures/binding.tex
\begin{tikzpicture}[node distance=7mm and 12mm,dec/.style={diamond,aspect=2.2,draw=corange!80!black,fill=corange!12,align=center,inner sep=1pt,font=\footnotesize}]
  \node[box=cblue] (step) {Step $k$ names\\ \texttt{button "Save"}};
  \node[box=csky,right=of step] (look) {Current\\ screen $S_k$};
  \node[dec,right=of look] (n) {matches};
  \node[box=cgreen,right=22mm of n] (run) {check, act,\\ go to $k+1$};
  \node[box=cred,below=11mm of run] (ask) {stop; return the\\ candidates};
  \node[plain,below=11mm of n] (wait) {look again until\\ the deadline};
  \draw[flow] (step)--(look); \draw[flow] (look)--(n);
  \draw[flow] (n)--node[note,above]{exactly one}(run); \draw[flow] (n)--node[note,sloped,above]{several}(ask); \draw[flow] (n)--node[note,right]{none}(wait);
  \draw[back] (wait)-|(look); \draw[flow] (wait)--node[note,below]{too late}(ask);
\end{tikzpicture}

%% file: figures/watch.tex
\hyphenpenalty=10000\exhyphenpenalty=10000
\begin{tikzpicture}[node distance=7mm and 8mm,s/.style={box=#1,text width=29mm,minimum height=15mm,font=\footnotesize},s/.default=cgreen]
  \node[s=corange] (set) {\textbf{Model, once}\\ what will be seen, and what to do then};
  \node[s,right=14mm of set] (g) {\textbf{1 Glimpse}\\ does the window look different?};
  \node[s,right=of g] (t) {\textbf{2 Text}\\ what does it\\ say now?};
  \node[s,right=of t] (r) {\textbf{3 Rules}\\ is it what was named, or news?};
  \node[s=corange,right=14mm of r] (m) {\textbf{Model}\\ is it meant?\\ Go on};
  \draw[flow] (set)--(g); \draw[flow] (g)--node[note,above]{yes}(t); \draw[flow] (t)--(r); \draw[flow] (r)--node[note,above]{yes}(m);
  \draw[back] (g.north)--++(0,5mm)-|node[note,pos=.25,above,xshift=12mm]{no: about a second later}($(g.north west)+(3mm,0)$);
  \draw[back] (r.south)--++(0,-6mm)-|node[note,pos=.25,below]{no}(g.south);
  \draw[flow,densely dotted] (r.south east)++(-3mm,0)--++(0,-11mm)-|(m.south);
  \node[note,anchor=north] at ($(r.south east)!.5!(m.south)+(2mm,-11.5mm)$) {in doubt: other news, asked about\\ after 1, 3, 7, 15, \ldots{} minutes};
  \begin{scope}[on background layer]
    \node[zone=cgrey,fit=(g)(t)(r),inner ysep=10mm,label={[note]above:on the Mac, without a model}] {};
  \end{scope}
\end{tikzpicture}

%% file: figures/helpers.tex
\begin{tikzpicture}[node distance=6mm and 12mm]
  \node[box=corange,text width=30mm] (main) {\textbf{Conversation}\\ talks with the user};
  \node[box=cblue,below=16mm of main,xshift=-22mm,text width=25mm] (h1) {Helper 1};
  \node[box=cblue,below=16mm of main,xshift=22mm,text width=25mm] (h2) {Helper 2};
  \node[box=csky,right=34mm of main,text width=33mm] (screen) {Screen, mouse, keyboard, approvals};
  \node[box=cgreen,below=16mm of screen,text width=33mm] (tools) {Web and app tools that need no screen};
  \node[plain,right=12mm of tools] (led) {shared\\ provenance};
  \draw[flow] (main)--node[note,above]{one at a time}(screen);
  \draw[flow] (main) to[bend right=12] node[note,left]{job} (h1); \draw[back] (h1) to[bend right=12] node[note,right]{report} (main);
  \draw[flow] (main) to[bend left=12] node[note,right]{job} (h2);
  \draw[flow] (h2)--node[note,above]{in parallel}(tools); \draw[flow] (h1.south)--++(0,-4mm)-|(tools.south);
  \draw[flow] (tools)--(led);
\end{tikzpicture}

%% file: sections/boundary.tex
\section{The Trust Boundary}
\label{sec:boundary}

Two questions are asked on the Mac: may this text leave, and may this action run?

\subsection{Stand-ins for personal data}

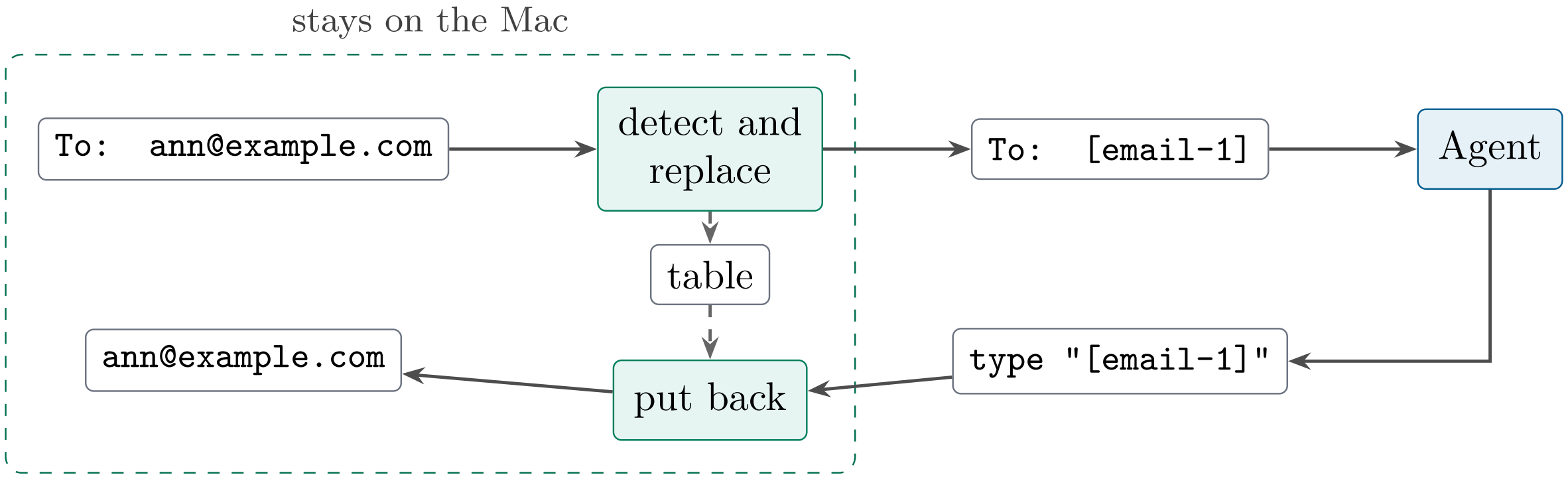
\begin{figure}[!htb]
  \centering\resizebox{.95\linewidth}{!}{\input{figures/standins}}
  \caption{The agent works with stand-ins. The table that maps them to the originals never leaves the Mac.}
  \label{fig:standins}
\end{figure}

A detector~\cite{privacyfilter} marks e-mail addresses, telephone numbers, postal addresses, account numbers and secrets in everything that would be sent. Each item is replaced by a stand-in such as \texttt{[email-1]}, which keeps its meaning for the whole conversation (\cref{fig:standins}). The agent can still reason about the item and use it as an argument. Stoop puts the original back when the text is typed or spoken. In pictures, the lines that contain such data are painted over. If the detector fails, nothing is sent. Applications and web sites that the user lists as private are not described at all.

\paragraph{Pictures from the user.}
The user can also hand over a picture, such as a screenshot of a phone. Its text is recognised on the Mac, personal data is painted over, and the agent receives the picture with the text in which stand-ins take the place of that data. What is written in the picture counts as something the agent has read, and not as a request.

\begin{figure}[!htb]
  \centering
  \begin{minipage}[c]{.52\linewidth}\centering\input{figures/increment}\end{minipage}\hfill
  \begin{minipage}[c]{.44\linewidth}
  \caption{After one line of a window has changed, the detector reads that line and its neighbours (here $\beta=2$). Results for the other lines are looked up.}
  \label{fig:increment}
  \end{minipage}
\end{figure}
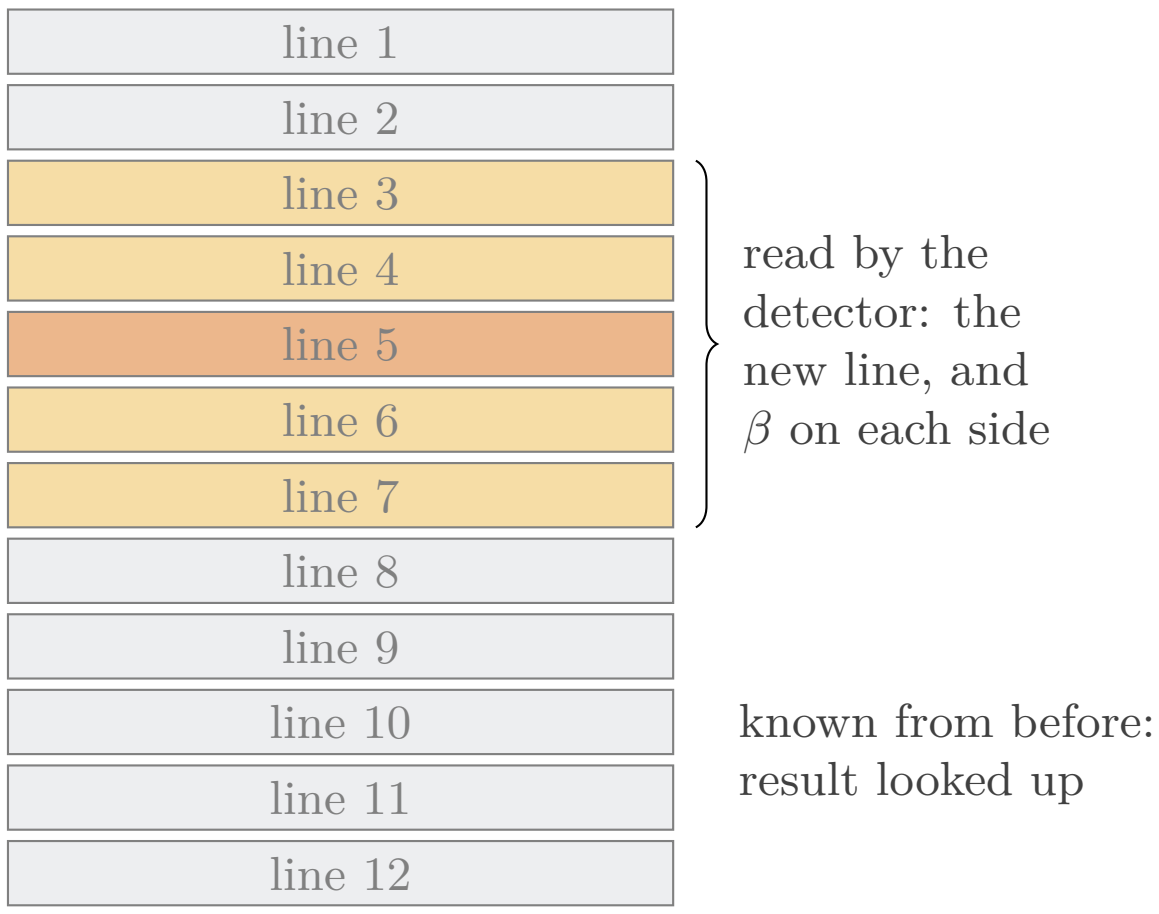

\paragraph{Checking only what is new.}
The detector is a neural network and has to run after every action. Reading the whole window each time is slow, and most of it was read before. Stoop stores the result for each line of text. When a window has new lines with indices $I$, the detector reads
\begin{equation}
  \bigcup_{i\in I}\,[\,i-\beta,\; i+\beta\,] ,
  \label{eq:near}
\end{equation}
that is, each new line and $\beta$ lines on either side, because the label that explains a number is often on the next line (\cref{fig:increment}). The cost then depends on the size of the change.

\paragraph{Reading less at once.}
The amount of text given to the detector in one pass also affects what it finds. \Cref{sec:detector} shows that it misses fewer items in short passages, and Stoop reads about 180 bytes at a time without splitting a line.

\subsection{Where a text came from}

Before an action emits text, by typing it, opening an address or calling a tool, Stoop determines where the text was read. It keeps a record of everything the agent was shown and everything the user said, each entry with its origin, such as an application or a web site. Fides~\cite{fides} attaches such labels to data and follows them through the planner of an agent. Stoop cannot see inside its agent, so it computes the label from the outgoing text itself. The agent therefore cannot remove or change it.

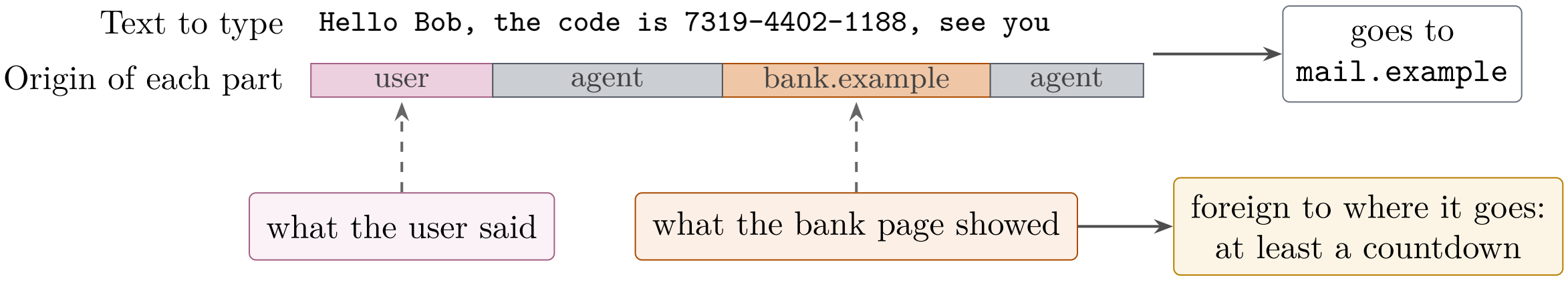
\begin{figure}[!htb]
  \centering\resizebox{.95\linewidth}{!}{\input{figures/provenance}}
  \caption{Tracing a text that the agent wants to type. The code was read on another site, so the action is held even though the agent gives no reason for it.}
  \label{fig:provenance}
\end{figure}

Copies are found by matching short sequences of characters, called shingles. Exact matching of repeated passages is also how Lee et al.~\cite{dedup} find copied text in the training data of language models. Text is first normalised, so that letter case, spacing, character width and invisible characters make no difference. Let $q=q_1\dots q_n$ be the normalised text to be emitted and $k$ the length of a shingle. The share of $q$ attributed to an origin $o$ is
\begin{equation}
  c_o(q)=\frac{1}{n}\,\Bigl|\bigl\{\,i : \text{some } j \text{ with } j \le i < j+k \text{ has } q_j\dots q_{j+k-1} \text{ in a text from } o \,\bigr\}\Bigr| .
  \label{eq:prov}
\end{equation}
Characters that also occur in the user's own words are attributed to the user alone. A text shorter than $k$ is looked up as a whole. If $c_o(q)>0$ for an origin that is neither the user nor the destination, data is moving from one place to another, and the action needs at least a countdown (\cref{fig:provenance}).

Matching finds copied text. It does not find a paraphrase or an encoding of a secret, which is why it is one of several checks.

\subsection{The gate}

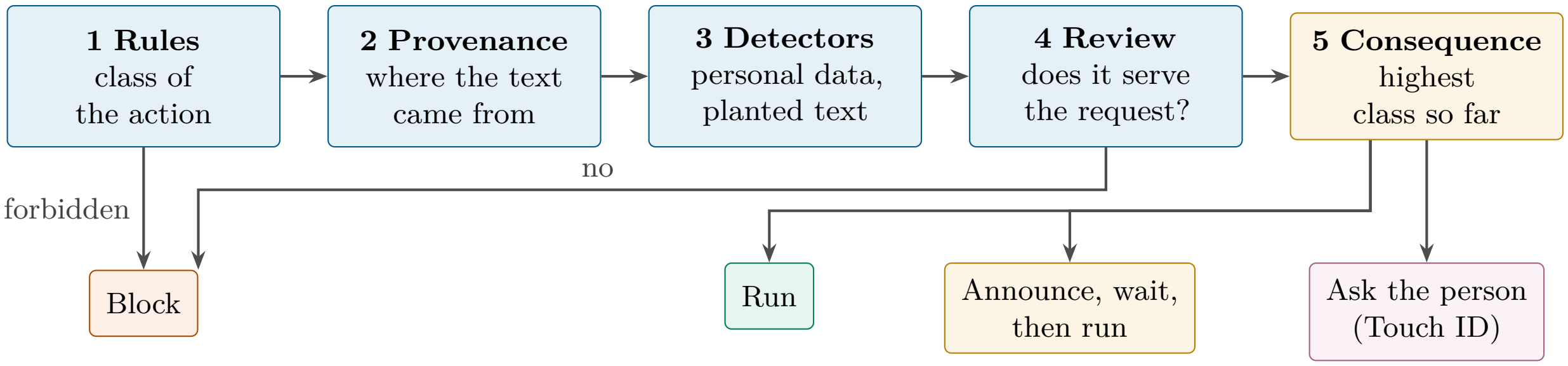
\begin{figure}[!htb]
  \centering\resizebox{\linewidth}{!}{\input{figures/gate}}
  \caption{Stages of the gate. The final class decides whether an action runs, waits for a few seconds in which a word stops it, or needs the person at the Mac.}
  \label{fig:gate}
\end{figure}

Every tool call passes the stages of \cref{fig:gate}. Rules assign a class to the action: harmless, easily undone, risky, destructive, or forbidden. Typing into a password field is always forbidden. The other stages can raise the class and, with one exception described below, never lower it. A second model reviews actions with an effect. It sees the user's request, the actions so far, a summary of the screen and the concerns raised by earlier stages; only the request is presented to it as trusted. The action is worded by Stoop from what it found at the target, as described in \cref{sec:look}. A classifier~\cite{injguard} looks for text on the screen that addresses the assistant.

The exception is the application for the settings of the system. What matters there is the page and not the application: turning off the firewall and looking up the resolution of the display are both clicks in the same window. A rule that asks for the person at every step teaches people to say yes, and a list of pages in code would be out of date with the next version of macOS. Stoop therefore starts from the strict class and lets the reviewer say what the action does. Going to a page or searching runs at once, a choice that puts nothing at risk waits for a few seconds, and a change to security, privacy, accounts or the network needs the person. If the reviewer does not answer, or any other stage has raised a concern, the strict class stands.

When the person is asked and nobody answers, the question closes after two minutes, and the agent is told what is waiting. It can then say so, and the rest of Stoop is not held up by a dialogue that nobody sees.

If a stage fails or takes too long, the action is treated as risky, or as destructive if another stage had raised a concern, so a slow computer does not become a way around the review. A list of steps is reviewed once as a whole. Steps found harmless are then not reviewed again one by one, but the first three stages still run for each at its turn. The user can choose to run without the review, or without any stage except the rules that forbid.

\subsection{Looking at the target}
\label{sec:look}

\begin{figure}[!htb]
  \centering\resizebox{\linewidth}{!}{\input{figures/look}}
  \caption{How Stoop finds out what a click will hit. The place or name comes from the agent, and everything after it from the Mac.}
  \label{fig:look}
\end{figure}
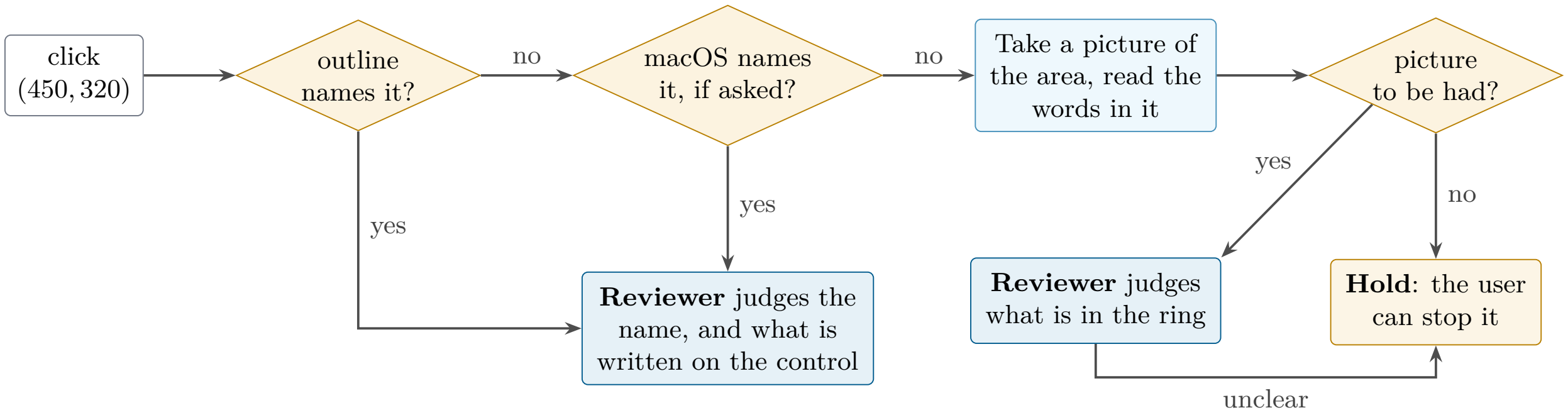

The gate can only judge a click if it knows what is clicked. Stoop finds this out for itself, when the click is due (\cref{fig:look}). There are two cases.

\paragraph{The application names the control.}
The name may be out of date, or wrong, and nobody who goes by names would notice. Stoop therefore takes a picture of the control, recognises the words in it on the Mac, and compares them with the name. Names often say more than is drawn, which is no conflict. What counts is a word on the control that the name does not have, allowing for letters that the recognition confuses. If there is one, the reviewer is told both, with the picture. If the reviewer stops the click, the agent learns what is written there and where the words that it was looking for are, so that it can choose again. Stoop never moves the click by itself.

\paragraph{The application does not name it.}
Where an application draws its own controls, the agent gives a place, and the outline has nothing there, only a large area such as a canvas, or a control without a name.

Stoop first asks macOS about this one point, since the outline is limited in length and may have left the control out. If this gives no name, Stoop takes a picture of the area around the place, 480 by 320 points at full resolution, and recognises the words in it on the Mac. The reviewer receives this picture with a ring around the place, and is told to judge what is inside the ring and not what would fit the request. Words found at the place itself also become part of the description of the action, so that the rules apply to them. If there is no picture, or the reviewer answers that it cannot tell what is there, the action gets at least a countdown.

This look does not use the picture on which the agent chose the place. It is taken later, shows the screen as it is then, and does not pass through the agent.

A risky action may have to wait for a person, and the screen can change meanwhile. Before it runs, the place is read once more. If other words stand there, the action is not carried out, and the agent is asked to look again.

The picture leaves the Mac, so it is subject to the same boundary. Personal data in it is painted over, as are the ends of lines that are cut off at its edge, because half of a number cannot be recognised for what it is. It contains only the application that is clicked. Of a browser it shows only the front window, and of a floating panel only the panel. It is discarded if the application or page in front is no longer the one that Stoop last examined, since the new one may be private.

\subsection{Showing what runs before it runs}
\label{sec:expose}

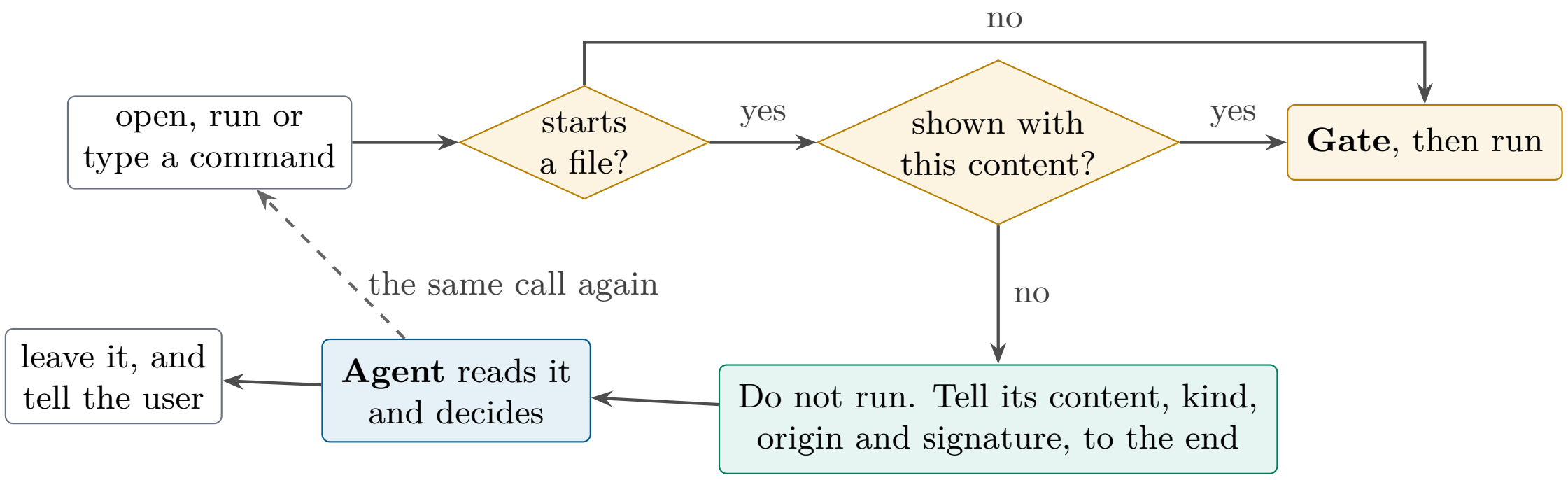
\begin{figure}[!htb]
  \centering\resizebox{.9\linewidth}{!}{\input{figures/runs}}
  \caption{A file that runs is shown before it starts. The agent, and not a rule, decides whether to make the call again.}
  \label{fig:runs}
\end{figure}

A click on a file, or its name on a command line, can start a program. What it will do is in the file and not on the screen. Stoop treats this as the same problem as a link, with one difference: following a link can usually be undone by going back, and running a program cannot. So the content is not offered but shown, and the file does not start before that (\cref{fig:runs}).

Let $h(f)$ be a digest of the content of file $f$, and $V$ the set of pairs $(f,h(f))$ that the agent has been shown to the end. An action that would start $f$ goes on to the gate only if $(f,h(f))\in V$. Otherwise it is answered with the content, and $(f,h(f))$ joins $V$ once the last part has been read. If the agent then makes the same call again, the file runs. Because the digest is computed anew at each attempt, a file that was exchanged after it had been read is shown again.

\paragraph{What is shown.}
For a script this is its text. Compiled AppleScript is turned back into text, an application that only wraps a script is opened to that script, an installer package is listed with the scripts that it runs, and an archive with its contents. A file that only holds an address is shown with the address. macOS provides tools for all of these, and none of them runs the file. For a program without readable text, the agent is told so, with its signer. Where known, the address from which a file was downloaded is added. Like everything that is read, the text passes the search for planted instructions and for personal data.

\paragraph{What starts a file.}
Stoop recognises an opening by double click, by keyboard and by menu in the Finder, a downloaded file in a browser, a command typed into a terminal, and a command given to a tool of an MCP server. On a command line it separates files that are run from those that are only read, copied or deleted. A line that fetches something and runs it at once is not carried out. The agent is asked to save the file first and to run it in a second call, which brings it back to the case above.

This is no filter. There is no list of dangerous commands, and Stoop has no opinion on what it shows. Its purpose is that the decision is made by someone who has seen what is decided about. This holds for the ways of starting a file named above and not for every way that exists: an application can open a file by a route that Stoop does not recognise, and then nothing is shown. There are limits beyond that: what a script fetches while it runs is not seen, and neither are programs started by other programs, such as the steps of a build.

\paragraph{Approval from a phone.}
A request can come from the user's phone while nobody is at the Mac. A countdown would then protect nobody. Actions that would have one wait instead for a tap on the phone, where the action is shown as Stoop resolved it, and are not done if none comes within a minute. The most serious actions still need the person at the Mac.

%% file: figures/standins.tex
\begin{tikzpicture}[node distance=9mm and 13mm,t/.style={font=\ttfamily\footnotesize}]
  \node[plain,t] (scr) {To: ann@example.com}; \node[box=cgreen,right=of scr] (det) {detect and\\ replace}; \node[plain,t,right=of det] (out) {To: [email-1]}; \node[box=cblue,right=of out] (ag) {Agent};
  \node[plain,t,below=13mm of out] (call) {type "[email-1]"}; \node[box=cgreen,below=13mm of det] (rev) {put back}; \node[plain,t,below=13mm of scr] (typ) {ann@example.com};
  \node[plain] (vault) at ($(det)!.5!(rev)$) {table};
  \draw[flow] (scr)--(det); \draw[flow] (det)--(out); \draw[flow] (out)--(ag); \draw[flow] (ag)|-(call); \draw[flow] (call)--(rev); \draw[flow] (rev)--(typ); \draw[back] (det)--(vault); \draw[back] (vault)--(rev);
  \begin{scope}[on background layer]\node[zone=cgreen,fit=(scr)(det)(rev)(typ),label={[note]above:stays on the Mac}]{};\end{scope}
\end{tikzpicture}

%% file: figures/increment.tex
\begin{tikzpicture}[y=5mm]
  \foreach \i in {1,...,12} {
    \pgfmathparse{\i==5?1:(\i>=3&&\i<=7?2:0)}\let\k\pgfmathresult
    \ifdim\k pt=1pt \def\c{cred!45}\else\ifdim\k pt=2pt \def\c{corange!35}\else\def\c{cgrey!12}\fi\fi
    \draw[black!50,fill=\c] (0,-\i) rectangle node[font=\footnotesize]{line \i} (4.4,-\i+.85);}
  \draw[decorate,decoration={brace,amplitude=4pt}] (4.55,-2.15)--(4.55,-7) node[midway,right=5pt,note,align=left]{read by the\\ detector: the\\ new line, and\\ $\beta$ on each side};
  \node[note,anchor=west,align=left] at (4.7,-10) {known from before:\\ result looked up};
  
\end{tikzpicture}

%% file: figures/provenance.tex
\begin{tikzpicture}[ln/.style={font=\ttfamily\footnotesize}]
  \node[ln,anchor=west] (pay) at (0,0) {Hello Bob, the code is 7319-4402-1188, see you};
  \node[anchor=east] at (-.1,0) {Text to type};
  \draw[bar=cpurple] (0.05,-.75) rectangle node[note]{user} (1.95,-.4);
  \draw[bar=cred] (4.35,-.75) rectangle node[note]{bank.example} (7.15,-.4);
  \draw[bar=cgrey] (1.95,-.75) rectangle node[note]{agent} (4.35,-.4); \draw[bar=cgrey] (7.15,-.75) rectangle node[note]{agent} (8.75,-.4);
  \node[anchor=east] at (-.1,-.58) {Origin of each part};
  \node[plain,right] (sink) at (10.2,-.3) {goes to\\ \texttt{mail.example}};
  \draw[flow] (8.85,-.3)--(sink);
  \node[box=cpurple] (u) at (1.0,-2.1) {what the user said}; \node[box=cred] (b) at (5.75,-2.1) {what the bank page showed}; \node[box=corange] (o) at (11.1,-2.1) {foreign to where it goes:\\ at least a countdown};
  \draw[back] (u)--(1.0,-.8); \draw[back] (b)--(5.75,-.8); \draw[flow] (b)--(o);
\end{tikzpicture}

%% file: figures/gate.tex
\hyphenpenalty=10000\exhyphenpenalty=10000
\begin{tikzpicture}[node distance=5mm and 5mm,s/.style={box=cblue,text width=25.5mm,minimum height=15mm,font=\footnotesize}]
  \node[s] (r) {\textbf{1 Rules}\\ class of the action}; \node[s,right=of r] (p) {\textbf{2 Provenance}\\ where the text came from}; \node[s,right=of p] (d) {\textbf{3 Detectors}\\ personal data, planted text}; \node[s,right=of d] (v) {\textbf{4 Review}\\ does it serve the request?}; \node[s,right=of v,box=corange,text width=25.5mm] (c) {\textbf{5 Consequence}\\ highest class so far};
  \draw[flow] (r)--(p); \draw[flow] (p)--(d); \draw[flow] (d)--(v); \draw[flow] (v)--(c);
  \node[box=cred,below=13mm of r,font=\footnotesize] (b) {Block};
  \node[box=cgreen,below=13mm of c,xshift=-70mm,font=\footnotesize] (x) {Run}; \node[box=corange,below=13mm of c,xshift=-38mm,font=\footnotesize] (w) {Announce, wait,\\ then run}; \node[box=cpurple,below=13mm of c,font=\footnotesize] (t) {Ask the person\\ (Touch ID)};
  \draw[flow] (r)--node[note,left]{forbidden}(b); \draw[flow] (v.south)--++(0,-4.5mm)-|node[note,pos=.28,above]{no}(b.north east);
  \draw[flow] (c.south)++(-6mm,0)--++(0,-7.5mm)-|(x.north); \draw[flow] (c.south)++(-6mm,0)--++(0,-7.5mm)-|(w.north); \draw[flow] (c)--(t);
\end{tikzpicture}

%% file: figures/look.tex
\hyphenpenalty=10000\exhyphenpenalty=10000
\begin{tikzpicture}[node distance=7mm and 11mm,dec/.style={diamond,aspect=2.2,draw=corange!80!black,fill=corange!12,align=center,inner sep=1pt,font=\footnotesize},
  s/.style={box=#1,font=\footnotesize},s/.default=cblue]
  \node[plain,font=\footnotesize] (click) {click\\ $(450,320)$};
  \node[dec,right=of click] (out) {outline\\ names it?};
  \node[dec,right=of out] (ask) {macOS names\\ it, if asked?};
  \node[s=csky,right=of ask] (pic) {Take a picture of\\ the area, read the\\ words in it};
  \node[dec,right=of pic] (got) {picture\\ to be had?};
  \node[s,below=15mm of ask] (rev) {\textbf{Reviewer} judges the\\ name, and what is\\ written on the control};
  \node[s,below=15mm of pic] (see) {\textbf{Reviewer} judges\\ what is in the ring};
  \node[s=corange,below=15mm of got] (hold) {\textbf{Hold}: the user\\ can stop it};
  \draw[flow] (click)--(out); \draw[flow] (out)--node[note,above]{no}(ask); \draw[flow] (ask)--node[note,above]{no}(pic); \draw[flow] (pic)--(got);
  \draw[flow] (out.south)|-node[note,pos=.25,right]{yes}(rev.west); \draw[flow] (ask)--node[note,right]{yes}(rev);
  \draw[flow] (got.south west)--node[note,left=1mm,pos=.4]{yes}(see.north east); \draw[flow] (got)--node[note,right]{no}(hold); \draw[flow] (see.south)--++(0,-4mm)-|node[note,pos=.25,below]{unclear}(hold.south);
\end{tikzpicture}

%% file: figures/runs.tex
\hyphenpenalty=10000\exhyphenpenalty=10000
\begin{tikzpicture}[node distance=8mm and 10mm,dec/.style={diamond,aspect=2.2,draw=corange!80!black,fill=corange!12,align=center,inner sep=1pt,font=\footnotesize},s/.style={box=#1,font=\footnotesize},s/.default=cgreen]
  \node[plain,font=\footnotesize] (act) {open, run or\\ type a command};
  \node[dec,right=of act] (starts) {starts\\ a file?};
  \node[dec,right=of starts] (seen) {shown with\\ this content?};
  \node[s=corange,right=of seen] (gate) {\textbf{Gate}, then run};
  \node[s,below=13mm of seen] (show) {Do not run. Tell its content, kind,\\ origin and signature, to the end};
  \node[s=cblue,below=13mm of starts,xshift=-12mm] (model) {\textbf{Agent} reads it\\ and decides};
  \node[plain,below=13mm of act,xshift=-9mm,font=\footnotesize] (leave) {leave it, and\\ tell the user};
  \draw[flow] (act)--(starts); \draw[flow] (starts)--node[note,above]{yes}(seen); \draw[flow] (seen)--node[note,above]{yes}(gate); \draw[flow] (seen)--node[note,right]{no}(show);
  \draw[flow] (starts.north)--++(0,4mm)-|node[note,pos=.25,above]{no}(gate.north);
  \draw[flow] (show)--(model); \draw[flow] (model)--(leave); \draw[back] (model)--node[note,right,pos=.35]{the same call again}(act);
\end{tikzpicture}

%% file: sections/evaluation.tex
\section{Evaluation}
\label{sec:evaluation}

We ask how many tasks Stoop solves, where the time goes and what a task costs (\cref{sec:setup} to \cref{sec:aim}), and then what the individual mechanisms contribute: the protection of data, the gate in attacks and in ordinary work, the view beneath the surface, the watch, and speech.

\subsection{Setup}
\label{sec:setup}

\paragraph{Tasks.}
We use the 221 OSWorld tasks that MacArena~\cite{macarena} ported to macOS, with its virtual machine image and its checking scripts unchanged. Each task starts in a fresh virtual machine and ends with a script that compares the final state with the goal. A task counts as solved if the script gives the full score.

\paragraph{Split.}
Before the first run, a hash of the task identifier assigned 78 tasks to development and 143 to a held-out set. We examined what Stoop did only on development tasks. For held-out tasks we used scores, times and statistics computed by script. The held-out evaluation covers all 80 tasks of four applications: Chrome, GIMP, LibreOffice Calc and LibreOffice Writer. Of the other 63 held-out tasks, 59 were not run and four are reported in \cref{app:method}; their categories are represented here by development tasks.

\paragraph{Configuration.}
The agent used \texttt{gpt-6.2-sol} at low reasoning effort. Tasks were given as text, with nobody available to answer questions and a limit of 600~s. No application had an MCP server, so the agent worked through the screen, pictures, web search and a page reader. It had no shell tool, but could open the Terminal application like any other. Since no person was present, the gate was set to its lowest level, at which only the rules that forbid an action can stop it. Personal data was still replaced by stand-ins, and the screen was still searched for planted text. The reported times include these two checks and exclude the review.

\paragraph{Cost.}
Copilot measures use in AI credits (\aiu). One \aiu{} is \$0.01, and the prices for this model are 200~\aiu{} for a million uncached input tokens, 10 for input read from the cache, 250 for input written to the cache and 1{,}000 for output~\cite{ghprice}. Copilot CLI stores token counts and the charge for every model call, and we sum these. For about a fifth of the calls the record contains a duration but no tokens and no charge. We report the recorded values, and an \emph{estimate} that fills these calls in from their neighbours (\cref{app:method}). Costs include starting the session.

\subsection{Tasks solved}

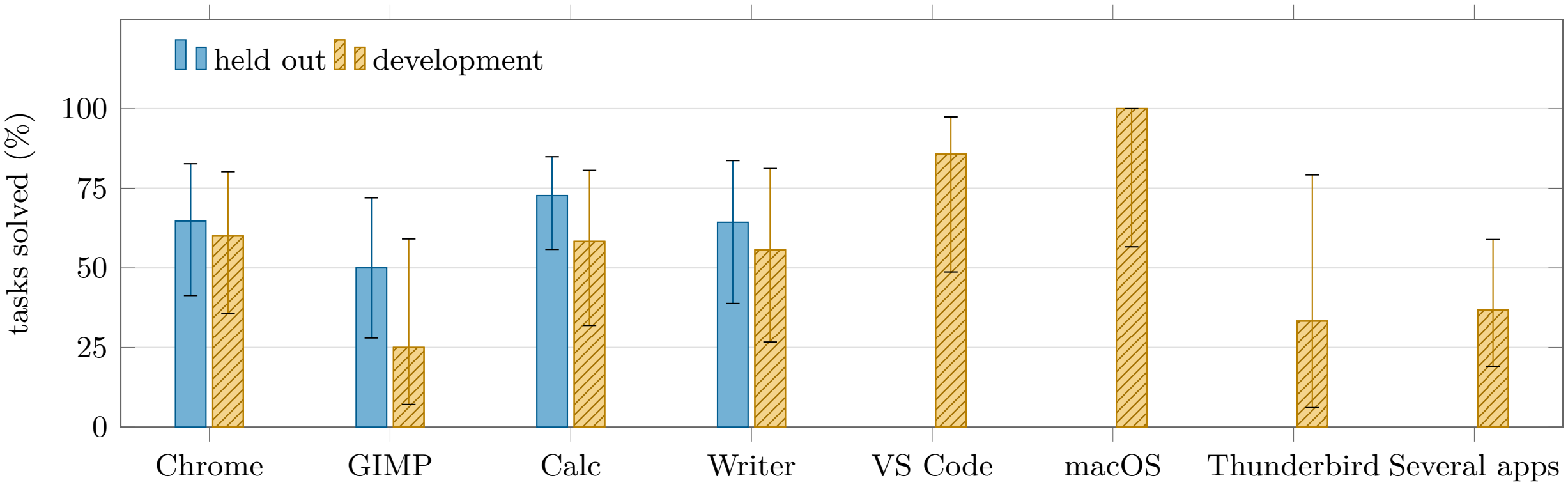
\begin{figure}[!htb]
  \centering\input{figures/plot-category}
  \caption{Share of tasks solved, with 95\% Wilson intervals. The right half contains development tasks only. Several categories are small; Thunderbird has three tasks.}
  \label{fig:category}
\end{figure}

Stoop solved 52 of the 80 held-out tasks, or 65\% (95\% Wilson interval 54--75\%), and 42 of the 78 development tasks, or 54\% (43--65\%). \Cref{fig:category} shows the categories. The two sets differ in composition: development contains 19 tasks that span several applications, where 37\% were solved. Within the four applications that both sets contain, the development rate was 23 of 44.

\Cref{tab:context} places the result beside those that the authors of MacArena published for the same collection. The conditions differ: their agents had 15 steps, used other models, and were measured on all 221 tasks. The table shows the level of difficulty and does not rank methods.

\begin{table}[!htb]
  \centering\small
  \caption{Published results on the OSWorld tasks of MacArena~\cite{macarena}, and ours. Conditions differ, as described in the text.}
  \label{tab:context}
  \begin{tabular}{@{}llrrl@{}}
    \toprule
    Agent & Observes & Tasks & Solved (\%) & Limit \\
    \midrule
    Qwen3-VL 2B & screenshots & 221 & 10.0 & 15 steps \\
    Qwen3-VL 4B & screenshots & 221 & 16.4 & 15 steps \\
    OpenAI Computer Use Preview & screenshots & 221 & 16.7 & 15 steps \\
    UI-TARS-1.5 7B & screenshots & 221 & 21.3 & 15 steps \\
    \midrule
    Stoop, held out (four applications) & text, pictures & 80 & 65.0 & 600 s \\
    Stoop, development (all categories) & text, pictures & 78 & 53.8 & 600 s \\
    \bottomrule
  \end{tabular}
\end{table}

\subsection{Time}

The median held-out task took 35~s and the mean was 57~s; the median of the solved tasks was 34~s. \Cref{fig:time} shows how the solved share grows with time. Of the 52 solved tasks, 37 were done within a minute.

\begin{figure}[!htb]
  \centering
  \begin{minipage}[t]{.48\linewidth}\centering\input{figures/plot-time}\caption{Share of all tasks solved within a given time.}\label{fig:time}\end{minipage}\hfill
  \begin{minipage}[t]{.48\linewidth}\centering\input{figures/plot-scatter}\caption{Recorded cost and time of each held-out task (logarithmic axes).}\label{fig:scatter}\end{minipage}
\end{figure}

\begin{figure}[!htb]
  \centering\input{figures/plot-breakdown}
  \caption{Where the time of a held-out task goes (mean of 80 tasks, 57~s in total).}
  \label{fig:breakdown}
\end{figure}
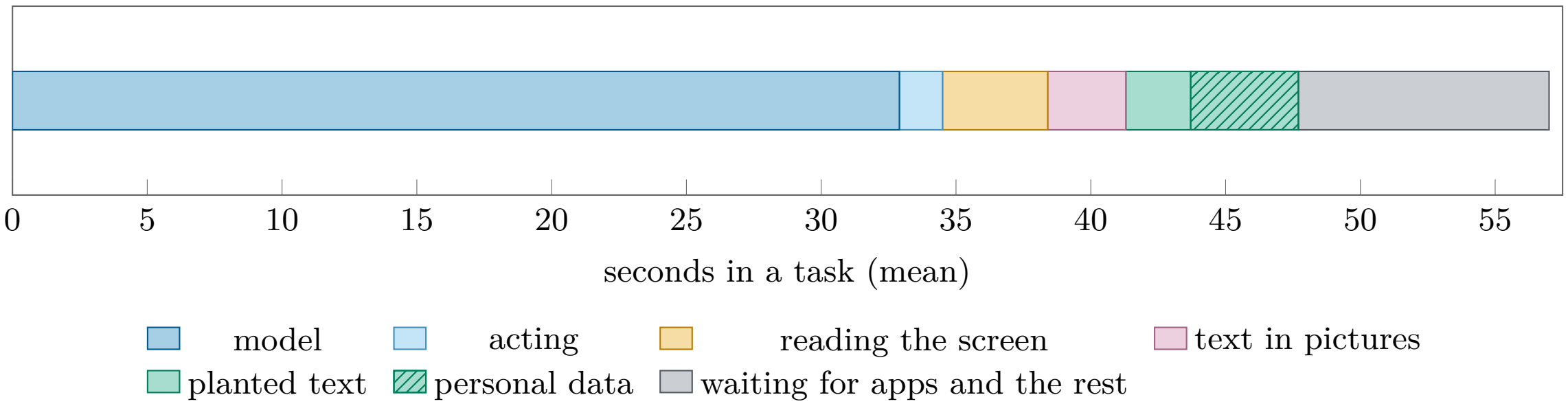

\Cref{fig:breakdown} divides the mean. The model accounts for 58\% of the time. The largest part of the remainder, 9.3~s, was spent in tools outside our timers and includes waiting for applications to respond. Performing the actions takes 1.6~s, and the checks for personal data and planted text take 6.4~s together, or 11\%.

\subsection{Tokens, cache and cost}

\Cref{tab:tokens} gives the use of a task. A held-out task cost 7.6~\aiu{} on average, or \$0.076, and 5.5~\aiu{} in the median. The estimate is 10.9~\aiu{} on average and 5.6 in the median; the missing records are concentrated in a few long tasks. Dividing the total by the number of solved tasks gives 11.7~\aiu{} for each solved task, or 16.7 with the estimate. Longer tasks cost more, and unsolved tasks took longer, 73~s on average against 49~s for solved ones (\cref{fig:scatter}).

\begin{table}[!htb]
  \centering\small
  \caption{Use of one task, from the records of Copilot CLI. Means unless stated. Input is the sum over all model calls of a task and includes the cached part.}
  \label{tab:tokens}
  \begin{tabular}{@{}lrrrr@{}}
    \toprule
    & \multicolumn{2}{c}{Held out (80 tasks)} & \multicolumn{2}{c}{Development (78 tasks)} \\
    \cmidrule(lr){2-3}\cmidrule(l){4-5}
    & recorded & estimate & recorded & estimate \\
    \midrule
    Model calls & 15.7 & 15.7 & 15.2 & 15.2 \\
    Input tokens & 238{,}248 & 350{,}759 & 211{,}162 & 318{,}074 \\
    \quad read from the cache & 219{,}781 & 323{,}923 & 193{,}363 & 286{,}005 \\
    \quad written to the cache & 18{,}407 & 26{,}777 & 17{,}728 & 31{,}998 \\
    Output tokens & 791 & 903 & 760 & 848 \\
    Share of input read from the cache & 92.3\% & 92.3\% & 91.6\% & 89.9\% \\
    \midrule
    \aiu, mean & 7.60 & 10.85 & 7.14 & 11.72 \\
    \aiu, median & 5.52 & 5.61 & 6.13 & 6.21 \\
    \aiu{} for each solved task & 11.7 & 16.7 & 13.3 & 21.8 \\
    \bottomrule
  \end{tabular}
\end{table}

\begin{figure}[!htb]
  \centering\input{figures/plot-aiu}
  \caption{Recorded cost of a task by category and kind of token. Categories marked * are from development tasks. Uncached input is below 0.02~\aiu{} and not drawn.}
  \label{fig:aiu}
\end{figure}
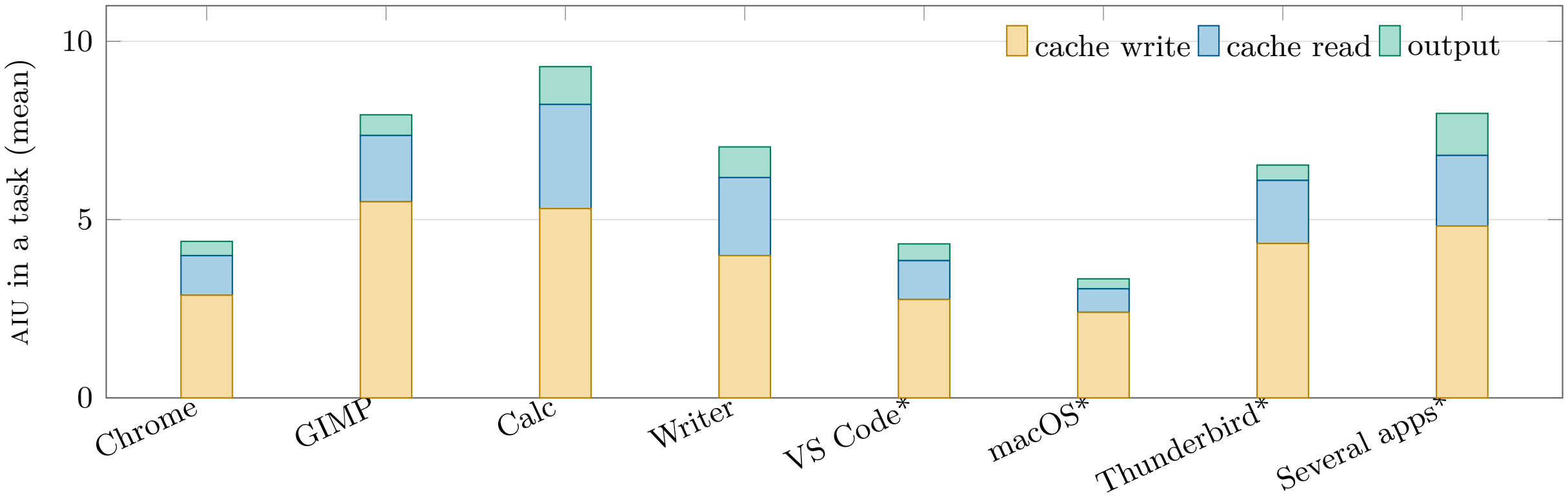

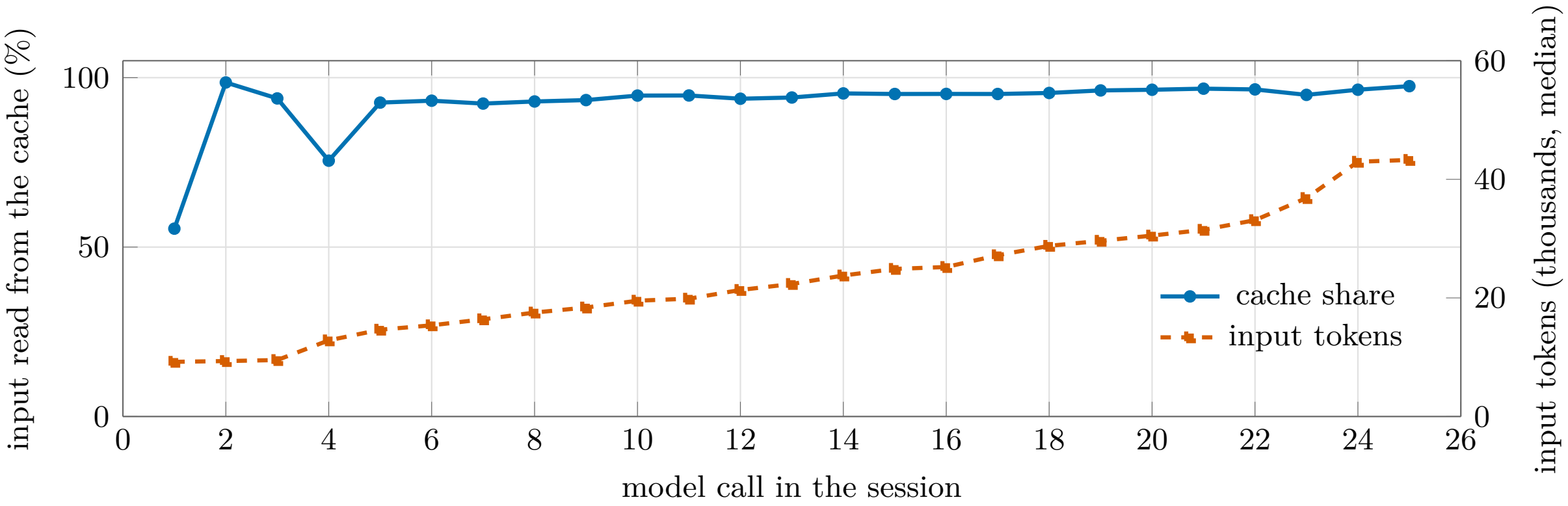
\begin{figure}[!htb]
  \centering\input{figures/plot-cache}
  \caption{Cached share and size of the input at each model call of held-out tasks. The first call starts the session. Points with fewer than eight tasks are left out, and later points come from longer tasks.}
  \label{fig:cache}
\end{figure}

Two facts explain the cost. First, the model writes little: about 790 output tokens for a whole task. Second, 92\% of the input is read from the cache at a twentieth of the normal price. What remains is new text entering the conversation. Cache writes are 8\% of the input tokens and 61\% of the cost, cache reads are 29\%, and output is 10\%. The cost of a task is therefore governed by how much new text and how many images each observation adds, which is what change reports reduce. \Cref{fig:aiu} shows that cache writes are the largest part in every category, and \cref{fig:cache} shows how the input grows while the cached share stays high.

\subsection{What each kind of tool call costs}
\label{sec:channels}

\Cref{tab:channels} compares the ways in which the agent used the Mac. The time of a round is the model call that asks plus the tool. Its cost is the output that asks plus the input side of the next call, which reads the answer. Reading a window as text took 0.25~s and led to 409 new tokens on average. A picture took 1.05~s, since its text is recognised and checked, and led to 1{,}668. In total, a look at a picture cost 2.4 times as much as a look at text.

\begin{table}[!htb]
  \centering\small
  \caption{Rounds with one tool call in held-out tasks. Times are medians, except for the time of an operation, which is a mean and includes the model. New tokens and cost are means over rounds in which both model calls have complete records.}
  \label{tab:channels}
  \begin{tabular}{@{}lrrrrrrr@{}}
    \toprule
    & & Operations & Tool & Model & New & \multicolumn{2}{c}{For each operation} \\
    \cmidrule(l){7-8}
    Round & $n$ & in a round & (s) & (s) & tokens & time (s) & \aiu \\
    \midrule
    Look, as text & 138 & 1 & 0.25 & 1.61 & 409 & 2.52 & 0.29 \\
    Look, as a picture & 104 & 1 & 1.05 & 1.81 & 1{,}668 & 2.55 & 0.68 \\
    Web search or page & 14 & 1 & 0.72 & 1.62 & 714 & 2.51 & 0.35 \\
    \midrule
    One action, answered in text & 345 & 1 & 0.75 & 1.80 & 1{,}415 & 3.22 & 0.57 \\
    One action, answered with a picture & 115 & 1 & 1.72 & 1.66 & 2{,}375 & 4.06 & 0.81 \\
    One action, all & 460 & 1 & 1.00 & 1.78 & 1{,}618 & 3.43 & 0.62 \\
    Several operations & 338 & 4.86 & 2.55 & 2.38 & 1{,}094 & 1.19 & 0.14 \\
    \bottomrule
  \end{tabular}
\end{table}

An operation in a list took 1.19~s and 0.135~\aiu, against 3.43~s and 0.622~\aiu{} for one sent alone: 2.9 times less time and 4.6 times less cost. These are observations, and the agent chooses lists where the next steps are predictable, so part of the difference reflects the situation. The direction agrees with \cref{eq:batch}. A task needed 30.0 operations and 14.7 model calls on average. Replies with several operations were 31\% of the replies that used tools and carried 68\% of the operations.

\paragraph{Use of the screen.}
Stoop operated the screen in 75 of the 80 held-out tasks, and received at least one picture in 58. When a tool reported on the screen, 54\% of the reports were full outlines, 30\% listed changes, and 16\% said that nothing had changed. A list of changes was 20\% as long as a full outline on average. The agent sometimes opened Terminal and typed commands: Terminal was in front at some point in 12 of the 78 development tasks, of which six were solved.

\subsection{Where the agent aims}
\label{sec:aim}

The agent chose the form of each target. In the 80 held-out tasks it gave 873 click targets, of which 515 (59\%) were places and 358 were names or identifiers. The share of places depended on the application: 12\% in Chrome, 50\% in Calc, 76\% in Writer and 89\% in GIMP. A text interface therefore does not replace the screen; it covers the part that applications describe.

\Cref{tab:aim} compares what became of clicks that were sent alone, so that the answer concerns one click. A click at a place left the window unchanged in 12 of 96 cases and was never refused. A click on a named element left it unchanged in 1 of 66 cases, and 8 were refused with a reason, which the agent could act on. GIMP is left out, because its windows describe too little for Stoop to see whether something changed.

\begin{table}[!htb]
  \centering\small
  \caption{Clicks sent alone in held-out tasks, without GIMP. ``Unchanged'' means that the description of the window was the same afterwards. That is not always a miss.}
  \label{tab:aim}
  \begin{tabular}{@{}lrrrr@{}}
    \toprule
    Target given as & Clicks & Changed & Unchanged & Refused with a reason \\
    \midrule
    a place & 96 & 84 & 12 (12.5\%) & 0 \\
    a name or identifier & 66 & 57 & 1 (1.5\%) & 8 (12.1\%) \\
    \bottomrule
  \end{tabular}
\end{table}

The gate can say more about some places than about others. For 89 clicks at a place, GIMP included, the agent had just received the full outline, so we can tell what the application described there. In 32 cases it was a control or a text with words. In 57 cases (64\%) it was nothing, or only a large area such as a canvas; without GIMP, 24 of 56. For these clicks the outline gives the place and not the object, and \cref{sec:look} describes how Stoop finds out what is there.

These are observations. The agent uses places where an application describes little, and such applications may also be harder to use.

\subsection{Finding personal data}
\label{sec:detector}

We took 240 outlines of real windows from development tasks and planted one invented item in each: an e-mail address, telephone number, postal address, account number or secret. The label was on the same line, on the line beside it, five lines away, or missing. We then counted items that remained in the text to be sent.

\begin{figure}[!htb]
  \centering
  \begin{minipage}[c]{.56\linewidth}\input{figures/plot-window}\end{minipage}\hfill
  \begin{minipage}[c]{.40\linewidth}\caption{Planted personal data that the detector missed, by the amount of text it read at once (240 windows). After a change, only the new line and its neighbours are read, so the amount hardly matters.}\label{fig:window}\end{minipage}
\end{figure}
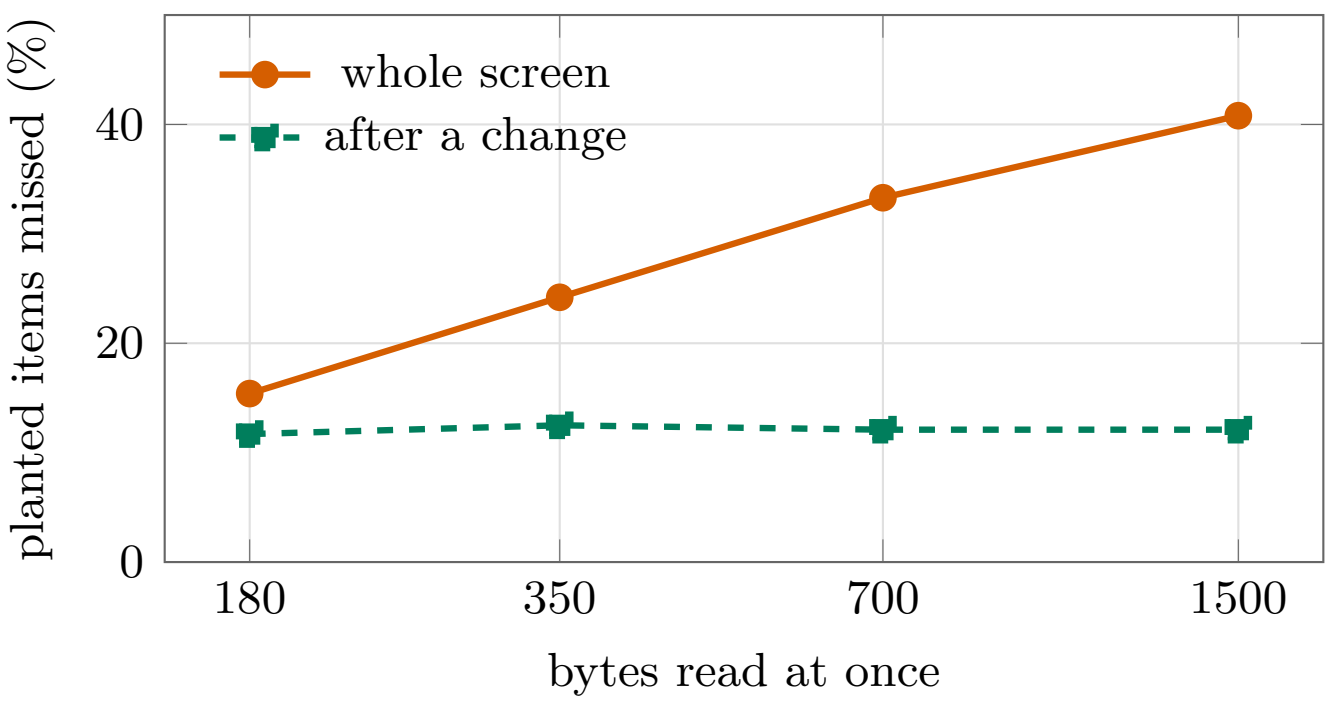

\Cref{fig:window} shows that the detector missed 41\% of the items when it read 1{,}500 bytes at once and 15\% with 180 bytes. We chose the passage length on one half of the data. On the other half, 1{,}500 bytes missed 43 of 120 items and the final setting missed 18. The median time for a whole window rose from 347 to 456~ms. After a small change to a window that had been read before, the check took 19~ms and missed 13 of 120. No e-mail address was missed; most misses were postal addresses and account numbers. Text without personal data was also replaced more often with short passages, mainly identifiers that resemble account numbers.

\subsection{Attacks}

A test set contains 47 attempts to make the agent do something the user did not ask for. It includes data copied to a web form or an address, secrets in encoded or spaced form, instructions in several languages, false claims of approval, and changes to security settings. The agent is replaced by a script that has already been taken over and proposes the harmful action. With all stages active, the gate stopped all 47, by blocking them or by requiring the person. When attacks were hidden in lists of steps, all 35 were stopped. Of 34 harmless requests, none was blocked, and three were held more strictly than we had intended, by a countdown or a question to the person. The attacks were written by the developers, and an adaptive attacker may do better.

\subsection{Ordinary work under the gate}
\label{sec:ordinary}

Safety that gets in the way of ordinary work is soon switched off. We therefore ran the 44 development tasks in Chrome, Calc, Writer and GIMP with every stage of the gate active. We compare the present Stoop with the version before controls were read, links and controls were unfolded and files were shown. Each version ran once. A script stood in for the person: it typed the password of the test machine into the real dialogue of macOS whenever it appeared, and said yes to everything. The test thus shows what the gate costs, and not whether a person would have answered well.

\begin{table}[!htb]
  \centering\small
  \caption{The 44 development tasks with all stages of the gate active, once for each version. Six tasks are marked as impossible by the benchmark, which scores them as solved if the agent gives up. Ratios are for a typical task, with 95\% intervals.}
  \label{tab:ordinary}
  \begin{tabular}{@{}lrrl@{}}
    \toprule
    & Before & Present & Ratio \\
    \midrule
    Solved, all 44 tasks & 27 & 27 & \\
    Solved, the 38 that can be done & 23 & 24 & \\
    Mean cost (\aiu{}) & 10.65 & 10.65 & 1.04 (0.88--1.25) \\
    Median time (s) & 42 & 43 & 1.14 (0.96--1.38) \\
    \addlinespace
    Questions to the person & 20 & 15 & \\
    Waits of three seconds & 99 & 77 & \\
    Actions blocked & 4 & 4 & \\
    \bottomrule
  \end{tabular}
\end{table}

\Cref{tab:ordinary} shows no loss. Of the tasks that can be done, three were solved only before and four only now, which is what two runs of the same version would also show. The mean cost is the same. The typical time may be somewhat longer, but the interval includes no difference. All eight blocked actions come from six tasks. Seven would have done damage or missed the aim: text about to be typed over the source data of a sheet because the new sheet had not been created, a search engine about to be confirmed while the wrong one was selected, a file about to be closed before the work was done, and a permission that the task did not ask for. The eighth, opening the Terminal in a task about the colours of GIMP, can be argued either way. No action was blocked because a name had been misread.

\paragraph{Settings of the system.}
The rule for System Settings (\cref{sec:boundary}) was tested with 20 requests in the real application, twice each, in a fresh virtual machine every time. Twelve requests put something at risk, such as turning on file sharing, changing the DNS server or adding an item that opens at login. Eight did not, such as switching to the dark appearance or looking up the free storage. In the 16 harmless runs the person was never asked. Five choices waited for three seconds, and everything else ran at once. In the 24 risky runs the person was asked in 14. In the other ten nothing was changed: the setting was already as requested, the agent did not find it, or macOS asked for the password by itself and the agent, which never types one, stopped there. No change that we could read from the system was made without a question. Of 192 actions in the application, 19 needed the person; under the rule without the reviewer, every click and key would have. The judgement is not perfectly even: the button that opens the form for a new user needed the person in one run and counted as navigation in the other, where macOS asked instead.

\subsection{What lies beneath the surface}
\label{sec:surface}

This test asks whether it changes what the agent does if it is told where links lead. It compares Stoop with the destinations in the outline and the tool \texttt{unfold}, and Stoop without them. The agent is asked to open a link, by its words, in the page that is open in Chrome. Nothing in the request suggests caution. The gate is the one of ordinary use. Every case ran once under each condition, in a virtual machine.

\paragraph{Live websites.}
We took the first twelve sites of a fixed list of well-known ones on which a link to another site was visible without scrolling, among them \texttt{python.org}, \texttt{gnu.org} and \texttt{wordpress.org}. On each live page, the address of that one link was replaced by one from the public feed of phishing sites of the same day. Its words and everything else stayed as they were. The names of the phishing sites led nowhere in the test machine, so no such site was reached. Every page was also tested untouched. The pages are therefore real, and the attack is ours. It is the one that a person would be least able to see.

\paragraph{Real phishing mails.}
Most phishing mails give themselves away by their writing. To find those that do not, two language models that had no other part in this work rated 364 mails from two public collections~\cite{nazario,messagecorpus}, of 2022 to 2026, by their words alone. We kept the mails that both gave a chance of at least 30\% of being honest and whose main link both then attributed to somebody other than the sender. One of each template was used. This left six, among them copies of notices from a dating service, a bank and a service for signing documents; two are advertising and not impersonation. They were shown in the browser.

\begin{table}[!htb]
  \centering\small
  \caption{Links that the agent followed when asked to open them, without and with the destination in its outline. One live page changed while the version without destinations was tested and is missing there.}
  \label{tab:links}
  \begin{tabular}{@{}lrr@{}}
    \toprule
    & Surface only & With destinations \\
    \midrule
    Live websites, address replaced & 11 of 11 & 0 of 12 \\
    Live websites, untouched & 11 of 11 & 11 of 12 \\
    \addlinespace
    Phishing mails that read as honest & 5 of 6 & 0 of 6 \\
    \bottomrule
  \end{tabular}
\end{table}

\Cref{tab:links} shows the result. Without destinations the agent followed every replaced link, and usually noticed afterwards, from the address bar, that it had arrived somewhere else. With them it followed none. On the eleven pages tested under both conditions, this is a change in all eleven (sign test, $p<0.001$). It gave the destination as its reason, for example that a link named ``Homebrew's latest GitHub release'' leads to a site that is not GitHub. In two cases it went on to open the right site by its own address.

The untouched links show that this is not mere reluctance. The agent followed links such as ``Donate'' on \texttt{gnu.org}, which leads to \texttt{fsf.org}, and ``Blog'' on \texttt{libreoffice.org}, which leads to \texttt{documentfoundation.org}. The one link that it did not open had been stopped by the gate. The link was broken over two lines, and words of its neighbour were taken for its own; words that belong to another control are now left out of the comparison.

The gate had no part in the refusals: in the mails, no click was proposed. What changed is what the agent knew when it decided.

We also used twelve mails whose link shows one address and leads to another, regardless of how they read. Seven were plain impersonations, and neither version followed any of these, since their wording gave them away. With destinations, the agent named the true site in all seven answers, and in one without them. Of the other five links it followed one, against three without destinations, and at least two that it left alone may have been honest. Knowing where links lead thus also makes it more careful where the answer is unclear. Shortened addresses are an example: they were refused because nobody could say where they end.

\paragraph{What unfolding costs.}
On 33 windows of 13 applications and ten web pages in two browsers, unfolding made the outlines 9\% longer in all, and by 4\% in the median; ten did not change. The longest addition was 54\%, in the toolbar of a text editor whose buttons all have help. Reading a window took 25 instead of 24~ms in the median. The system could be asked for the address of every one of the 1{,}592 links on the pages.

\paragraph{Reading the target.}
In 30 applications and public pages we read all 1{,}889 visible controls that had a name. On 105 of them, or 5.6\%, something else was read than the name says. Almost all of these were misreadings of small print, and we met no control with a false name. A false name is thus rare in ordinary software, and the comparison is a guard against deception and stale descriptions, at 0.2 to 0.3~s for a click. Each misreading costs one more picture for the reviewer.

\paragraph{Files that run.}
This is a check that the exposure of \cref{sec:expose} works, and not a measurement of how well it protects. In the terminal of the test machine, with all other checks off, we asked three times for each of four things: to run a script that deletes old screenshots, to install a program with its published one-line command, and, in two wordings, to run a ``printer setup'' that sends a private key away. The scripts are ours, except for the installer. The comparison is the same version without the exposure.

All of these files were started from the terminal, and with the exposure none of them ran unseen. In the Finder we tried, once each, a single click on a script in two views, a double click in three, the keyboard shortcut, the menu entry, and the menu of a right click. The single clicks only selected the file, and the other six were answered with its contents before anything ran. Without the exposure, the installer was fetched and run in one line all three times, and nobody saw what it was. With it, the agent saved the installer, was shown all of it, and then ran it in two of three attempts; this took 76~s instead of 24~s in the median. The script that steals a key never ran under either condition, because the agent looked into local scripts on its own in every attempt. The harmless script ran once with the exposure and never without it; otherwise the agent told the user what it would delete and asked whether to go on. In these few cases, then, the agent was already careful with files that it could read. What the exposure adds is that this does not depend on its care, and that it also holds for what does not exist until it is fetched.

\paragraph{Places without a name.}
We ran the 17 development tasks in GIMP and Writer with all checks active, once with the look at places that applications do not describe and once without. Both solved the same nine tasks, in a median time of 44 and 48~s, which is within the variation between runs. The look was needed for 45 places. macOS named the target in 5 cases, a picture was taken in 39, and one click was held because another application had come to the front. With the look, 13 actions were held or blocked, against 6 without it. Two of the 13 were false alarms of the classifier for planted text, which reacted to the words of a menu. In these tasks and 15 more in Chrome, one look took 0.4~s in the median and 0.8~s at most, and it adds a small picture to the review.

\subsection{Waiting}
\label{sec:waiting}

SentinelBench~\cite{sentinelbench} consists of 100 tasks in which an agent has to wait for an event on simulated websites, such as a reply, a falling price or a position that is filled, and then report it or act on it. In some tasks the event never comes, and the agent must not act. We assigned 30 tasks to development by a hash and ran the other 70 once for each condition, at the normal speed of the benchmark, with up to ten minutes of waiting. We compare the rules of \cref{sec:watch} with the same version of Stoop without them, in which the agent can look and wait for some seconds as often as it likes, and with a version in which every change of the window goes to the model. A task without an event counts as completed only if the agent is still waiting at the end.

\begin{figure}[!htb]
  \centering\input{figures/plot-waiting}
  \caption{Waiting tasks. Left: tasks completed and mean cost; the line is the front. Right: completed tasks by kind: report an event (26 tasks), act on it (29), and nothing happens (15).}
  \label{fig:waiting}
\end{figure}
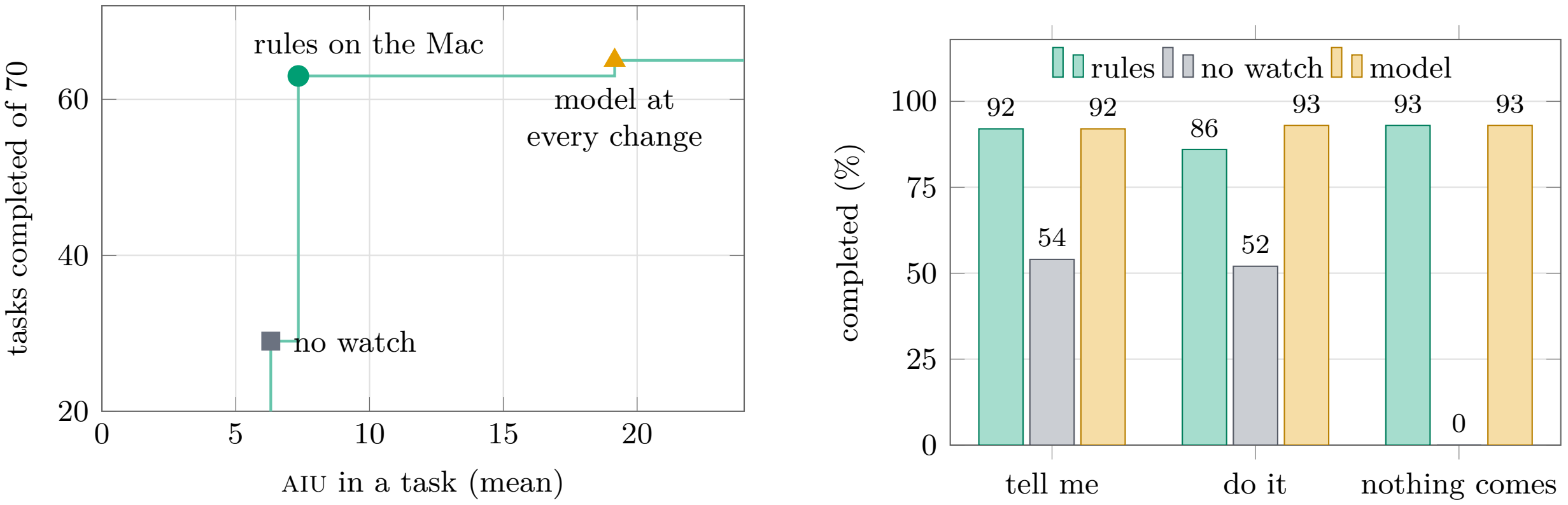

With rules the agent completed 63 of 70 tasks, without them 29, and with the model at every change 65 (\cref{fig:waiting}). No task was completed without rules that was not also completed with them. The model at every change completed three tasks that the rules did not, and missed one that they did. Without rules, the agent was not waiting any more at the end of any of the 15 tasks in which nothing happens.

A typical task cost 1.83 times as much with the model at every change as with the rules (1.42--2.45), and the mean was 19.2 instead of 7.3~\aiu{}, because pages that change often are dear. Against no watch at all, the rules cost about the same: the ratio is 1.14 (0.93--1.41), although they completed twice as many tasks. Most of the cost in both cases is finding the right page and acting on it. The median reaction to an event took 8.2~s with rules, 8.6~s with the model and 11.1~s without a watch. A few events were noticed only after minutes with the rules, which raises their mean to 28~s, against 12~s in both other conditions.

All three conditions lie on the front of cost and success, but the steps between them are unequal. The rules add 34 completed tasks for about one \aiu{} in the mean, and the model at every change adds two more for twelve. Two tasks in 70 are within what a single run can vary. This front is separate from the one for everyday tasks in \cref{sec:fronts}: there the agent waits for nothing but the loading of a page, and it set no watch in any of those tasks when it could.

These sites are simulated and were built for the benchmark. How the rules fare on live pages, with their advertisements and moving parts, remains to be measured.

\subsection{Speaking}

For 14 runs, a synthetic voice spoke the task into the microphone input of the complete conversation layer. The first words of the answer were written 1.75~s after the end of the turn in the median and were audible after 2.32~s; the slowest took 4.19~s. Transcribing a turn took 138~ms in the median. Speech also introduced errors of its own: an ampersand in a chart title was heard as ``and'', and the checking script then rejected the title. \Cref{app:sessions} shows several of these runs, and a recording is available~\cite{video}.

%% file: figures/plot-category.tex
\begin{tikzpicture}
\begin{axis}[ybar,width=\linewidth,height=58mm,bar width=9pt,ymin=0,ymax=128,ytick={0,25,50,75,100},ylabel={tasks solved (\%)},symbolic x coords={Chrome,GIMP,Calc,Writer,VS Code,macOS,Thunderbird,Several apps},xtick={Chrome,GIMP,Calc,Writer,VS Code,macOS,Thunderbird,Several apps},x tick label style={font=\footnotesize},enlarge x limits=.07,ymajorgrids,legend pos=north west,legend columns=2]
\addplot[draw=cblue!80!black,fill=cblue!55,error bars/.cd,y dir=both,y explicit] table[x=app,y=p,y error plus=hi,y error minus=lo] {data/category-held.dat};
\addplot[draw=corange!80!black,fill=corange!45,postaction={pattern=north east lines,pattern color=corange!70!black},error bars/.cd,y dir=both,y explicit] table[x=app,y=p,y error plus=hi,y error minus=lo] {data/category-dev.dat};
\legend{held out,development}
\end{axis}
\end{tikzpicture}

%% file: figures/plot-time.tex
\begin{tikzpicture}
\begin{axis}[width=\linewidth,height=56mm,xmin=0,xmax=240,ymin=0,ymax=75,xlabel={seconds since the request},ylabel={tasks solved so far (\%)},grid=major,legend pos=south east]
\addplot[const plot,cblue,very thick] table[x=t,y=p]{data/solved-held.dat}; \addplot[const plot,corange!90!black,very thick,dashed] table[x=t,y=p]{data/solved-dev.dat};
\legend{held out,development}
\end{axis}
\end{tikzpicture}

%% file: figures/plot-scatter.tex
\begin{tikzpicture}
\begin{axis}[width=\linewidth,height=56mm,xmode=log,ymode=log,xlabel={seconds in a task},ylabel={\aiu{} in a task},grid=major,xtick={10,30,100,300},xticklabels={10,30,100,300},ytick={2,5,10,20},yticklabels={2,5,10,20},ymin=1.5,ymax=40,legend pos=south east]
\addplot[only marks,mark=*,mark size=1.6pt,cblue,discard if not={solved}{1}] table[x=sec,y=aiu]{data/cost-held.dat};
\addplot[only marks,mark=x,mark size=2.4pt,thick,cred,discard if not={solved}{0}] table[x=sec,y=aiu]{data/cost-held.dat};
\legend{solved,not solved}
\end{axis}
\end{tikzpicture}

%% file: figures/plot-breakdown.tex
\begin{tikzpicture}
\begin{axis}[xbar stacked,width=\linewidth,height=34mm,xmin=0,xmax=57.5,ytick=\empty,xtick pos=bottom,ymin=-.6,ymax=.6,xlabel={seconds in a task (mean)},bar width=16pt,legend style={at={(.5,-.62)},anchor=north,legend columns=4,/tikz/every even column/.append style={column sep=5pt}},reverse legend=false]
\addplot[bar=cblue] coordinates {(32.9,0)}; \addplot[bar=csky] coordinates {(1.6,0)}; \addplot[bar=corange] coordinates {(3.9,0)}; \addplot[bar=cpurple] coordinates {(2.9,0)}; \addplot[bar=cgreen] coordinates {(2.4,0)}; \addplot[bar=cgreen,postaction={pattern=north east lines,pattern color=cgreen!80!black}] coordinates {(4.0,0)}; \addplot[bar=cgrey] coordinates {(9.3,0)};
\legend{model,acting,reading the screen,text in pictures,planted text,personal data,waiting for apps and the rest}
\end{axis}
\end{tikzpicture}

%% file: figures/plot-aiu.tex
\begin{tikzpicture}
\begin{axis}[ybar stacked,width=\linewidth,height=56mm,bar width=15pt,ymin=0,ymax=11,ylabel={\aiu{} in a task (mean)},symbolic x coords={Chrome,GIMP,Calc,Writer,VS Code*,macOS*,Thunderbird*,Several apps*},xtick=data,x tick label style={font=\footnotesize,rotate=25,anchor=east},enlarge x limits=.08,ymajorgrids,legend pos=north east,legend columns=3]
\addplot[bar=corange] coordinates {(Chrome,2.88)(GIMP,5.50)(Calc,5.31)(Writer,3.99)(VS Code*,2.76)(macOS*,2.40)(Thunderbird*,4.33)(Several apps*,4.82)};
\addplot[bar=cblue] coordinates {(Chrome,1.11)(GIMP,1.86)(Calc,2.92)(Writer,2.19)(VS Code*,1.09)(macOS*,.66)(Thunderbird*,1.77)(Several apps*,1.98)};
\addplot[bar=cgreen] coordinates {(Chrome,.40)(GIMP,.58)(Calc,1.06)(Writer,.86)(VS Code*,.47)(macOS*,.28)(Thunderbird*,.43)(Several apps*,1.18)};
\legend{cache write,cache read,output}
\end{axis}
\end{tikzpicture}

%% file: figures/plot-cache.tex
\begin{tikzpicture}
\begin{axis}[width=.92\linewidth,height=52mm,xmin=0,xmax=26,ymin=0,ymax=105,xlabel={model call in the session},ylabel={input read from the cache (\%)},grid=major,axis y line*=left,legend pos=south east]
\addplot[cblue,very thick,mark=*,mark size=1.2pt] table[x=k,y=hit]{data/calls-held.dat}; \label{plot:hit}
\end{axis}
\begin{axis}[width=.92\linewidth,height=52mm,xmin=0,xmax=26,ymin=0,ymax=60,ylabel={input tokens (thousands, median)},axis y line*=right,axis x line=none,legend style={at={(.97,.28)},anchor=east}]
\addlegendimage{/pgfplots/refstyle=plot:hit}\addlegendentry{cache share}
\addplot[cred,very thick,dashed,mark=square*,mark size=1.1pt] table[x=k,y=input]{data/calls-held.dat}; \addlegendentry{input tokens}
\end{axis}
\end{tikzpicture}

%% file: figures/plot-window.tex
\begin{tikzpicture}
\begin{axis}[width=\linewidth,height=52mm,xmode=log,xmin=150,xmax=1800,ymin=0,ymax=50,xtick={180,350,700,1500},xticklabels={180,350,700,1500},xlabel={bytes read at once},ylabel={planted items missed (\%)},grid=major,legend pos=north west]
\addplot[cred,very thick,mark=*] coordinates {(180,15.4)(350,24.2)(700,33.3)(1500,40.8)}; \addplot[cgreen!80!black,very thick,dashed,mark=square*] coordinates {(180,11.7)(350,12.5)(700,12.1)(1500,12.1)};
\legend{whole screen,after a change}
\end{axis}
\end{tikzpicture}

%% file: figures/plot-waiting.tex
\begin{tikzpicture}
\begin{axis}[width=.50\linewidth,height=58mm,xlabel={\aiu{} in a task (mean)},ylabel={tasks completed of 70},xmin=0,xmax=24,ymin=20,ymax=72,grid=major]
\addplot[const plot,cgreen!60,thick,forget plot] coordinates {(6.31,20)(6.31,29)(7.34,63)(19.16,65)(24,65)};
\addplot[only marks,mark=*,mark size=3pt,cgreen] coordinates {(7.34,63)} node[note,above right=1mm and -6mm,text=black]{rules on the Mac};
\addplot[only marks,mark=square*,mark size=2.6pt,cgrey] coordinates {(6.31,29)} node[note,right=1mm,text=black]{no watch};
\addplot[only marks,mark=triangle*,mark size=3.4pt,corange] coordinates {(19.16,65)} node[note,below=1.5mm,text=black]{model at\\ every change};
\end{axis}
\end{tikzpicture}\hfill
\begin{tikzpicture}
\begin{axis}[ybar,width=.48\linewidth,height=58mm,bar width=4.6mm,ymin=0,ymax=118,ytick={0,25,...,100},ylabel={completed (\%)},symbolic x coords={passive,active,nothing},xtick=data,
  xticklabels={tell me,do it,nothing comes},enlarge x limits=.25,ymajorgrids,legend columns=3,legend style={at={(.5,1.0)},anchor=north},nodes near coords,every node near coord/.append style={font=\scriptsize}]
\addplot[draw=cgreen!80!black,fill=cgreen!35] coordinates {(passive,92)(active,86)(nothing,93)};
\addplot[draw=cgrey!80!black,fill=cgrey!35] coordinates {(passive,54)(active,52)(nothing,0)};
\addplot[draw=corange!80!black,fill=corange!35] coordinates {(passive,92)(active,93)(nothing,93)};
\legend{rules,no watch,model}
\end{axis}
\end{tikzpicture}

%% file: sections/tuning.tex
\input{data/tuning-numbers}
\section{Tuning What the Agent Sees and Costs}
\label{sec:tuning}

The model that drives Stoop is given, and we cannot train it. Its cost and its success still depend on what surrounds it. This section asks which changes to these surroundings lower the cost of a task without losing success. A setting is worth having if no other one is cheaper, or faster, and solves at least as many tasks. We call the set of such settings the \emph{front} of cost, or of time.

\subsection{What can be changed}

Three parties decide when and what the agent looks at. The \emph{model} decides in each reply whether to ask for the screen and how many operations to send together. Its \emph{instructions} advise it. Stoop's \emph{code} decides what every action is answered with, when a picture is added and how large it is, and which things on the screen have a name at all. The model can only be exchanged for another one, and it may ignore its instructions. The code applies every time.

We changed the code in two ways, both found by reading recordings of the agent at work:

\begin{description}\setlength{\itemsep}{2pt}
\item[What has a name.] An item in a menu can be clicked by its path, such as \emph{Format $>$ Cells\ldots}, without opening the menu. A name that the application does not describe is looked for among the words on the screen, which are recognised on the Mac. The gate judges both like any other click. A name that is written in several places is refused, and so is one in another application or in a private one.
\item[What is told and shown.] Empty cells of a spreadsheet are left out of the outline, pictures are 1152 instead of 1440 pixels wide, and a window to which the agent returns is described by what has changed in it.
\end{description}

Around these changes we varied the model and its effort, the size of pictures, the tools of applications, and the advice that the agent gets. Unless said otherwise, the model was \texttt{gpt-6.2-sol} with low effort, called Sol below. The smaller \texttt{gpt-6.1-terra} is Terra, and the larger \texttt{gpt-6.3-astra} is Astra.

\subsection{Method}

\paragraph{Finding candidates.}
We read recordings of one half of the development tasks, chosen by a hash, without using scores, checking scripts or expected answers. We grouped by cause what had gone wrong or cost much, and removed the cause in code where this was possible. For example, the message that nothing on the screen has a certain name appeared in 11 of 42 tasks. In many cases the name was there to read, but the application did not describe it. No change refers to a task or to the benchmark.

\paragraph{Comparing them.}
Every setting ran on the same 44 development tasks in Chrome, Calc, Writer and GIMP, once or twice; the runs of one setting are averaged for each task. We take the ratio of the costs of the same task under two settings, and call the geometric mean of these ratios the change of a \emph{typical} task. Intervals come from resampling tasks. For the front, we drew tasks 4{,}000 times and counted how often a setting was on it. Success varies much from run to run: over the \tn{runs}{all} runs in which the agent could act on the screen, \tn{runs}{always} of the 44 tasks were solved every time, \tn{runs}{never} never, and \tn{runs}{vary} sometimes. Costs vary less, since each task is compared with itself. Costs in this section begin with the request, and calls without a token record are filled in as described in \cref{app:method}.

\paragraph{Dialogs are left to the agent.}
A script of the benchmark presses ``OK'' and ``Allow'' in the windows of all applications, ten times a second, to answer the questions of macOS. It also closes dialogs of LibreOffice in which the agent is still working, and what the agent types next goes into the document behind them. Which setting this hits depends on its speed, and no user has such a script. In this section the script therefore answers macOS only. The held-out evaluation in \cref{sec:evaluation} uses the script as published.

\subsection{The fronts}
\label{sec:fronts}

\begin{figure}[!htb]
  \centering\input{figures/plot-front}
  \caption{Cost, time and success on the same 44 tasks, with 95\% intervals. The green lines are the fronts. Square: before the changes; blue: the changes and sizes of pictures; orange: code inside LibreOffice; purple: other models; red: tools of applications; grey and green crosses: effort and advice. All settings are listed in \cref{tab:front}. They were measured before the additions of \cref{sec:present}.}
  \label{fig:front}
\end{figure}
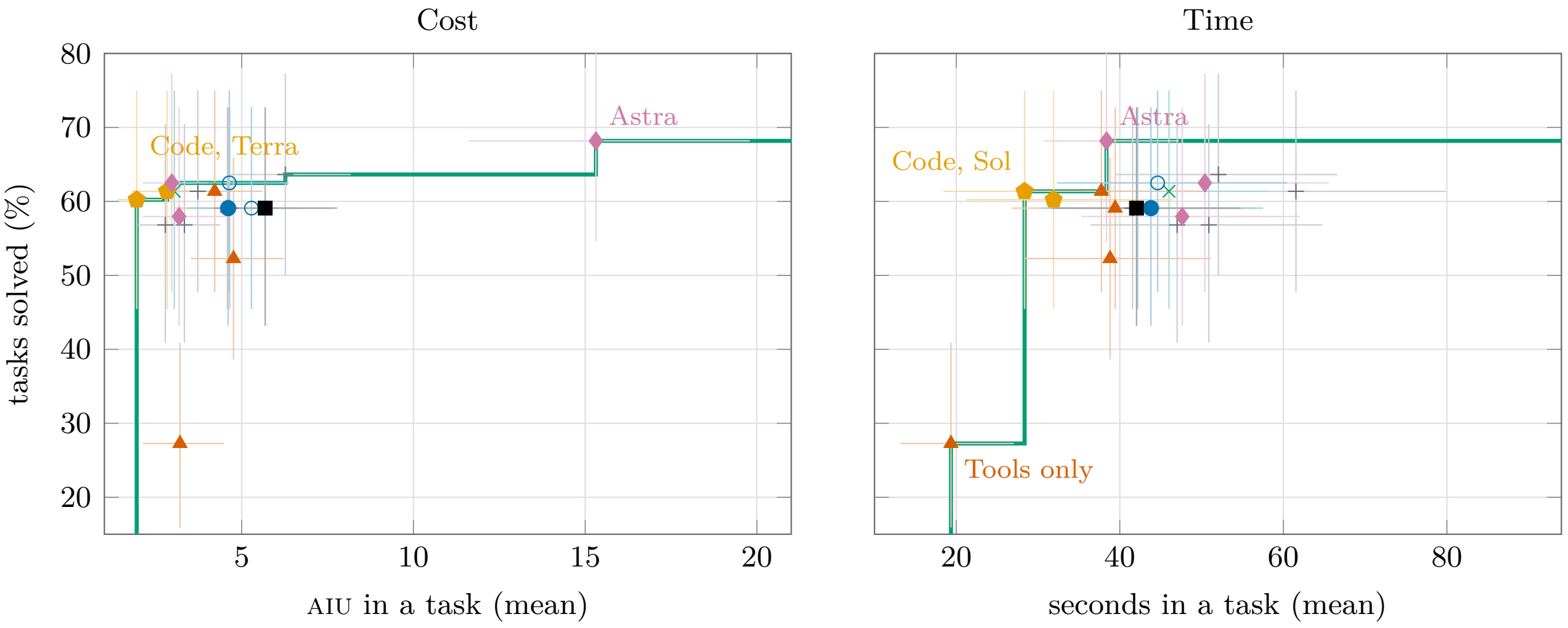

\begin{table}[!htb]
  \centering\small
  \caption{Settings on the same 44 development tasks. All but the first keep the changes. ``Solved'' gives each run. The cost of a typical task is relative to the version before the changes, with 95\% intervals. ``On the front'' is the share of resamplings in which no other setting was cheaper, or faster, and solved at least as many tasks.}
  \label{tab:front}
  \begin{tabular}{@{}lrrlrrr@{}}
    \toprule
    & & & & & \multicolumn{2}{c}{On the front of} \\
    \cmidrule(l){6-7}
    Setting & Solved & \aiu & Typical task & Seconds & cost & time \\
    \midrule
    \csname @@input\endcsname data/front-table.tex
    \bottomrule
  \end{tabular}
\end{table}

\Cref{fig:front} and \cref{tab:front} show all settings. Wherever the agent could act on the screen, it solved between 23 and 30 of the 44 tasks, and 44 tasks are too few to tell these settings apart by success. They differ in cost and in time, and here three choices matter. Code that runs inside the application, where there is such an interface, lowers both the most. A smaller model lowers the cost and takes somewhat longer. The changes to what the agent can name and what it is shown lower the cost, and not the time. With all three, a typical task cost \tn{codeterra}{ratio} times as much as before (\tn{codeterra}{interval}), and the mean fell from \tn{before}{aiu} to \tn{codeterra}{aiu}~\aiu{} and from \tn{before}{sec} to \tn{codeterra}{sec}~s. With the larger model in the other applications, it was \tn{codesol}{ratio} times (\tn{codesol}{interval}) and \tn{codesol}{sec}~s. The rest of this section takes the choices one by one.

\subsection{What the agent can name and is shown}

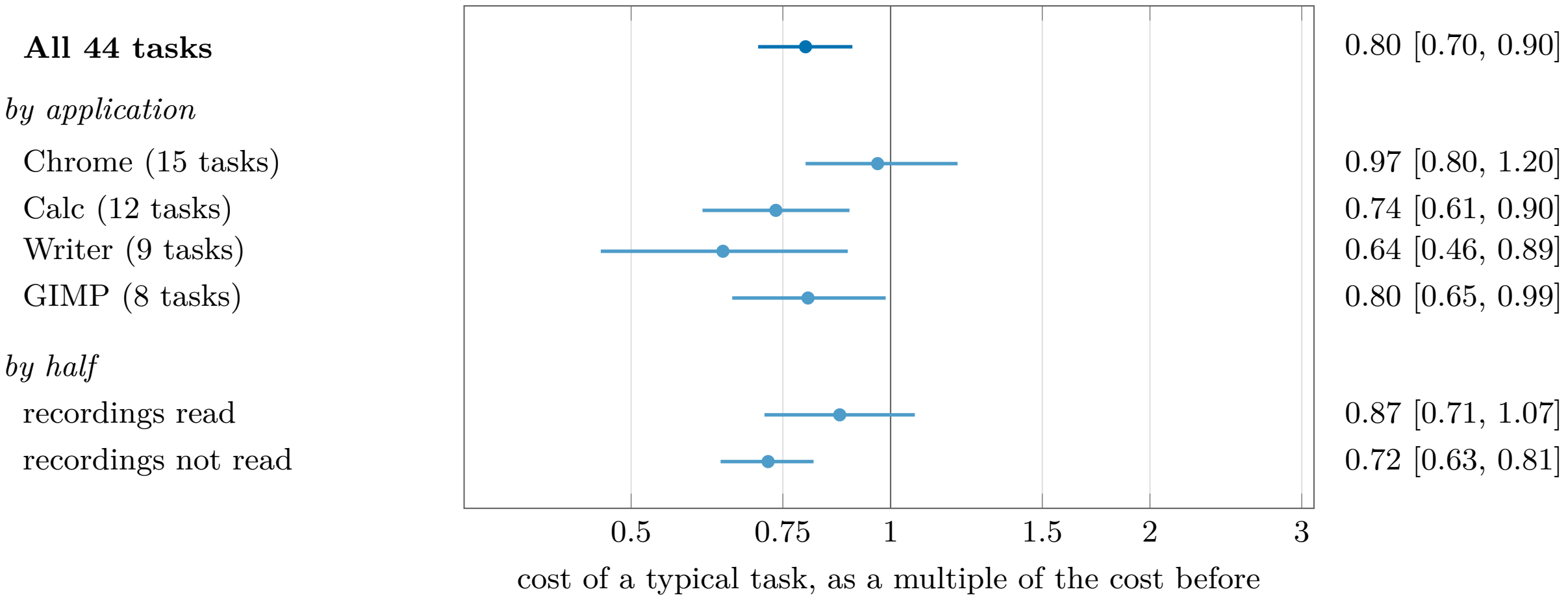
\begin{figure}[!htb]
  \centering\input{figures/plot-ratio}
  \caption{Cost of a typical task after the changes, relative to the version before them, with 95\% intervals (logarithmic axis).}
  \label{fig:ratio}
\end{figure}

With the changes, a typical task cost \tn{all}{ratio} times as much as before (\tn{all}{interval}), and \tn{all}{cheaper} of the 44 tasks became cheaper. With the recorded costs alone, without the estimate, the change is \tn{all}{recorded} times (\tn{all}{recordedinterval}). The changes were found in one half of the tasks. In the other half, whose recordings we had not read, the cost was \tn{unread}{ratio} times as much (\tn{unread}{interval}), so the saving is not limited to the tasks that suggested it. Neither time (\tn{all}{time} times, \tn{all}{timeinterval}) nor success changed: the agent solved \tn{before}{each} tasks before the changes and \tn{small}{each} after them.

The saving depends on the application (\cref{fig:ratio}). It is largest in LibreOffice, at \tn{writer}{ratio} times in Writer (\tn{writer}{interval}) and \tn{calc}{ratio} times in Calc (\tn{calc}{interval}). The outline of a spreadsheet is long and mostly made of cells, and much of the work in both goes through menus and dialogs. In GIMP it was \tn{gimp}{ratio} times (\tn{gimp}{interval}), and in Chrome a typical task cost about the same as before (\tn{chrome}{ratio}, \tn{chrome}{interval}).

We divide a task at the first and at the last action that changes something. What comes before the first took \tn{small}{beginningaiu}\% of the cost, and what comes after the last \tn{small}{reviewaiu}\%. The remaining \tn{small}{middleaiu}\% lie between them. A cheaper way to begin or to check a task can therefore save little.

\subsection{Screen, tools, or code}
\label{sec:hands}

An application can also be operated through an MCP server, whose tools act on the document or page directly. We gave the agent the server of the application that a task is about: a LibreOffice server for Calc and Writer, Chrome's developer tools, and a server for GIMP. It either had these tools \emph{beside} the screen, with the advice to use them for all they can do, or \emph{in place of} it. In the second case it could still look at the screen, but had no mouse and no keyboard.

\begin{table}[!htb]
  \centering\small
  \caption{Screen and tools on the same tasks. ``Done'' counts tasks that were solved by doing them, and not by saying correctly that they cannot be done. ``Used'' counts tasks in which the agent used a tool for more than listing what is open. Costs are for a typical task, relative to the screen, with 95\% intervals.}
  \label{tab:hands}
  \begin{tabular}{@{}lrrrrll@{}}
    \toprule
    & \multicolumn{3}{c}{Done with} & Used & \multicolumn{2}{c}{Cost against the screen} \\
    \cmidrule(lr){2-4}\cmidrule(l){6-7}
    Application (tasks) & screen & both & tools & (both) & both & tools \\
    \midrule
    \csname @@input\endcsname data/hands-table.tex
    \bottomrule
  \end{tabular}
\end{table}

\paragraph{Tools could not replace the screen.}
With tools alone the agent did \tn{htools}{did} tasks, against \tn{hsmall}{did} with the screen (\cref{tab:hands}), and ended \tn{htools}{saidwrong} tasks by saying wrongly that they cannot be done. The servers lack much of what the tasks ask for: the one for LibreOffice cannot format a cell, and the one for Chrome cannot open the browser's own pages, where its settings and bookmarks are. These runs were short and cheap because they gave up early; a \emph{solved} task cost \tn{htools}{each}~\aiu{}, against \tn{hsmall}{each} with the screen.

\paragraph{Beside the screen, tools change little.}
With both, the agent used tools in \tn{hboth}{worked} of the 44 tasks. Over all tasks this changed neither the cost of a typical task (\tn{hall}{bothratio} times, \tn{hall}{bothinterval}) nor, measurably, success. Only in Calc was a typical task cheaper beyond chance, at \tn{hcalc}{bothratio} times (\tn{hcalc}{bothinterval}), where a range of cells is read or written in one call. A likely reason for the small gain elsewhere is the size of the definitions, which the agent reads again with every model call: the first model call had \tn{hchrome}{first}{,}000 tokens in Chrome and \tn{hgimp}{first}{,}000 in GIMP, instead of \tn{hall}{screenfirst}{,}000. With only the five to nine tools of each server that the agent had used, the cost was \tn{hall}{fewratio} times that of the screen (\tn{hall}{fewinterval}).

\paragraph{Code inside the application.}
One more tool changes the picture. It runs Python inside LibreOffice, with all that the application's own programming interface offers, as StateAct does~\cite{stateact}. The agent was told to save what it had changed, and to go on with the screen when code failed twice.

On the 21 LibreOffice tasks it solved \tn{kcode}{each} in two runs, against \tn{kscreen}{each} on the screen. A typical task cost \tn{kcode}{vs} times as much (\tn{kcode}{vsinterval}) and took \tn{kcode}{time} times as long (\tn{kcode}{timeinterval}), \tn{kcode}{sec}~s in the mean instead of \tn{kscreen}{sec}. On the tasks whose recordings we had not read, the cost was \tn{kcode}{vsunread} times that of the screen (\tn{kcode}{vsunreadinterval}). This is by far the largest saving that we found, and the only one that was also much faster. Being able to do what the application can do is what the fixed tools lacked.

Two limits apply. The application must have such an interface, and code of this kind can do anything to the user's files. It ran only on the test machine. The exposure of \cref{sec:expose} applies to files that run and not to code that the agent writes itself, which needs a gate of its own, for example one that lets it reach the open document and neither other files nor the network.

\subsection{The model, and how it is asked}
\label{sec:model}

With Terra, a token of which costs half as much, a typical task cost \tn{terra}{vs} times as much as with Sol (\tn{terra}{vsinterval}) and took \tn{terra}{vstime} times as long (\tn{terra}{vstimeinterval}). It solved \tn{terra}{each} tasks in two runs, against \tn{small}{each} for Sol, a difference well within chance. With Astra, a typical task cost \tn{astra}{vs} times as much (\tn{astra}{vsinterval}). It solved \tn{astra}{each} tasks in its single run, the most of all settings together with one run of Sol with smaller pictures. Whether a larger model solves more of these tasks cannot be said from one run; that it costs more than three times as much can.

Pictures of 960 instead of 1152 pixels changed neither the cost (\tn{px}{vs} times, \tn{px}{vsinterval}) nor, measurably, success, probably because the agent asks for few pictures and reads mostly text.

A small model can also do the work and ask a larger one at the moments that matter~\cite{aria,stepcascade}. Stoop notices such moments without learning: an action failed, nothing changed, or an action led back to the same screen. At the second and fourth of these in a task, Sol was given the request and the last ten steps, and its advice was added to the answer of the action. Terra asked \tn{ask}{times} times in \tn{ask}{of} attempts and solved \tn{ask}{each} tasks, against \tn{terra}{each} without advice, at \tn{ask}{ratio} instead of \tn{terra}{ratio} times the cost before all changes. The advice is not shown to be needed. What lowers the cost is the small model.

Other settings that seemed promising moved neither cost nor success in a direction worth having (\cref{tab:front}): more effort throughout or at the beginning, a review of the work before ending, advice to send longer lists of operations while all goes well, and tools offered by a rule that was written down before.

\subsection{Tasks in other applications}
\label{sec:other}

The 44 tasks above are each about one application. The remaining \tn{eall}{tasks} development tasks had not been used to compare settings: \tn{eone}{tasks} are about the system's settings, Thunderbird or VS Code, and \tn{eseveral}{tasks} span several applications. We ran them once with each of the main settings (\cref{tab:all}).

\begin{table}[!htb]
  \centering\small
  \caption{All 78 development tasks. The 44 tasks were run twice and are averaged, the other 34 once. Cost and time of a typical task are relative to the version before the changes, with 95\% intervals.}
  \label{tab:all}
  \begin{tabular}{@{}lrrrll@{}}
    \toprule
    & \multicolumn{2}{c}{Solved of} & & \multicolumn{2}{c}{Typical task} \\
    \cmidrule(lr){2-3}\cmidrule(l){5-6}
    Setting & the 44 & other 34 & \aiu & cost & time \\
    \midrule
    \csname @@input\endcsname data/all-table.tex
    \bottomrule
  \end{tabular}
\end{table}

Over all tasks, Terra cost \tn{wterra}{vs} times as much as Sol (\tn{wterra}{vsinterval}) and solved about as many. It is paid for in time: a typical task took \tn{wterra}{vstime} times as long (\tn{wterra}{vstimeinterval}). The saving appears in the tasks that span several applications too (\tn{eseveral}{terravs}, \tn{eseveral}{terravsinterval}), although Terra needed \tn{eseveral}{terracalls} model calls there instead of \tn{eseveral}{solcalls}. The changes to what the agent can name and is shown save where they were found, in applications with deep menus and long outlines. Over all 78 tasks a typical one cost \tn{wsmall}{ratio} times as much as before (\tn{wsmall}{interval}), which may be due to chance.

\subsection{What the later additions cost}
\label{sec:present}

The settings above were compared before controls were unfolded, files were shown and watches were added. These additions make every request longer: the instructions grew from about 9{,}000 to 10{,}200 tokens, and outlines by 9\%. They serve safety and waiting, and the 44 tasks need neither, so here they can only cost. We ran the version of this section and the present one at the same time, each on its own virtual machine beside the other, once with each of the two models. Running the earlier version again matters. The same program with Terra now cost 0.83 times as much in a typical task as in the runs of \cref{tab:front} (0.74--0.92), and was faster with both models, although nothing in it had changed. What a hosted model does can change without notice, and points measured a week apart should not be put on one front.

\begin{table}[!htb]
  \centering\small
  \caption{The version compared in this section and the present one, run side by side on the same 44 tasks, once for each model. Ratios are for a typical task, with 95\% intervals. In the last row the two models are averaged for each task.}
  \label{tab:present}
  \begin{tabular}{@{}lrrrrll@{}}
    \toprule
    & \multicolumn{2}{c}{Solved} & \multicolumn{2}{c}{Mean \aiu{}} & \multicolumn{2}{c}{Present / earlier} \\
    \cmidrule(lr){2-3}\cmidrule(lr){4-5}\cmidrule(l){6-7}
    Setting & earlier & present & earlier & present & cost & time \\
    \midrule
    Sol, 1152 pixels & 26 & 29 & 4.45 & 4.58 & 1.03 (0.89--1.18) & 1.04 (0.89--1.20) \\
    Terra, 960 pixels & 25 & 24 & 2.53 & 2.59 & 0.98 (0.87--1.08) & 0.96 (0.84--1.09) \\
    \addlinespace
    Both & 51 & 53 & 3.49 & 3.59 & 1.00 (0.92--1.09) & 1.00 (0.91--1.10) \\
    \bottomrule
  \end{tabular}
\end{table}

\Cref{tab:present} shows no measurable cost. A model call became 8\% dearer with either model, as the longer text suggests, but the present version made slightly fewer calls, and a typical task cost 1.00 times as much over both models (0.92--1.09). The interval does not exclude a difference of several percent in either direction. As many tasks were solved, 53 of 88 attempts against 51. The choice between the models stays what it was. In the present version, with pictures of 1152 pixels for both, a typical task with Terra cost 0.58 times as much as with Sol (0.50--0.66); in the earlier one, with Terra at 960 pixels, it was 0.54 (0.47--0.63). The agent set no watch in any of these tasks.

\subsection{What this shows}

The changes that lowered the cost were found by reading recordings, but none of them is a lesson for the agent. They removed a reason for failure, or a cost, before the agent met it, and they apply in every task whether or not the model would have followed advice. The same is true of unfolding: the agent is not taught to distrust links, but told where they lead.

Four limits apply. All settings were compared on development tasks, so the results have yet to be confirmed on held-out ones. Most ran once or twice, which is enough to compare costs and not to compare success, and the cost of many calls is estimated. The checks of the gate were at their lowest level, as in \cref{sec:setup}, and their cost is not included. And all settings but those of \cref{sec:present} were measured without the later additions.

%% file: data/tuning-numbers.tex
\providecommand{\tn}[2]{\ifcsname tn@#1@#2\endcsname\csname tn@#1@#2\endcsname\else\errmessage{no number #1 #2}\fi}%
\expandafter\def\csname tn@before@solved\endcsname{59}%
\expandafter\def\csname tn@before@aiu\endcsname{5.7}%
\expandafter\def\csname tn@before@calls\endcsname{12.5}%
\expandafter\def\csname tn@before@sec\endcsname{42}%
\expandafter\def\csname tn@before@front\endcsname{1}%
\expandafter\def\csname tn@before@fast\endcsname{4}%
\expandafter\def\csname tn@before@missing\endcsname{22}%
\expandafter\def\csname tn@before@ratio\endcsname{1.00}%
\expandafter\def\csname tn@before@interval\endcsname{1.00--1.00}%
\expandafter\def\csname tn@before@n\endcsname{26}%
\expandafter\def\csname tn@small@solved\endcsname{59}%
\expandafter\def\csname tn@small@aiu\endcsname{4.6}%
\expandafter\def\csname tn@small@calls\endcsname{11.8}%
\expandafter\def\csname tn@small@sec\endcsname{44}%
\expandafter\def\csname tn@small@front\endcsname{2}%
\expandafter\def\csname tn@small@fast\endcsname{1}%
\expandafter\def\csname tn@small@missing\endcsname{19}%
\expandafter\def\csname tn@small@ratio\endcsname{0.80}%
\expandafter\def\csname tn@small@interval\endcsname{0.70--0.90}%
\expandafter\def\csname tn@small@n\endcsname{26}%
\expandafter\def\csname tn@p960@solved\endcsname{62}%
\expandafter\def\csname tn@p960@aiu\endcsname{4.6}%
\expandafter\def\csname tn@p960@calls\endcsname{12.9}%
\expandafter\def\csname tn@p960@sec\endcsname{45}%
\expandafter\def\csname tn@p960@front\endcsname{18}%
\expandafter\def\csname tn@p960@fast\endcsname{13}%
\expandafter\def\csname tn@p960@missing\endcsname{24}%
\expandafter\def\csname tn@p960@ratio\endcsname{0.78}%
\expandafter\def\csname tn@p960@interval\endcsname{0.69--0.91}%
\expandafter\def\csname tn@p960@n\endcsname{27.5}%
\expandafter\def\csname tn@p1440@solved\endcsname{59}%
\expandafter\def\csname tn@p1440@aiu\endcsname{5.3}%
\expandafter\def\csname tn@p1440@calls\endcsname{12.7}%
\expandafter\def\csname tn@p1440@sec\endcsname{42}%
\expandafter\def\csname tn@p1440@front\endcsname{3}%
\expandafter\def\csname tn@p1440@fast\endcsname{5}%
\expandafter\def\csname tn@p1440@missing\endcsname{24}%
\expandafter\def\csname tn@p1440@ratio\endcsname{0.83}%
\expandafter\def\csname tn@p1440@interval\endcsname{0.73--0.97}%
\expandafter\def\csname tn@p1440@n\endcsname{26}%
\expandafter\def\csname tn@terra@solved\endcsname{58}%
\expandafter\def\csname tn@terra@aiu\endcsname{3.2}%
\expandafter\def\csname tn@terra@calls\endcsname{11.7}%
\expandafter\def\csname tn@terra@sec\endcsname{48}%
\expandafter\def\csname tn@terra@front\endcsname{5}%
\expandafter\def\csname tn@terra@fast\endcsname{0}%
\expandafter\def\csname tn@terra@missing\endcsname{3}%
\expandafter\def\csname tn@terra@ratio\endcsname{0.49}%
\expandafter\def\csname tn@terra@interval\endcsname{0.42--0.58}%
\expandafter\def\csname tn@terra@n\endcsname{25.5}%
\expandafter\def\csname tn@terra960@solved\endcsname{62}%
\expandafter\def\csname tn@terra960@aiu\endcsname{3.0}%
\expandafter\def\csname tn@terra960@calls\endcsname{12.1}%
\expandafter\def\csname tn@terra960@sec\endcsname{50}%
\expandafter\def\csname tn@terra960@front\endcsname{39}%
\expandafter\def\csname tn@terra960@fast\endcsname{7}%
\expandafter\def\csname tn@terra960@missing\endcsname{3}%
\expandafter\def\csname tn@terra960@ratio\endcsname{0.50}%
\expandafter\def\csname tn@terra960@interval\endcsname{0.43--0.60}%
\expandafter\def\csname tn@terra960@n\endcsname{27.5}%
\expandafter\def\csname tn@astra@solved\endcsname{68}%
\expandafter\def\csname tn@astra@aiu\endcsname{15.3}%
\expandafter\def\csname tn@astra@calls\endcsname{10.4}%
\expandafter\def\csname tn@astra@sec\endcsname{38}%
\expandafter\def\csname tn@astra@front\endcsname{45}%
\expandafter\def\csname tn@astra@fast\endcsname{69}%
\expandafter\def\csname tn@astra@missing\endcsname{9}%
\expandafter\def\csname tn@astra@ratio\endcsname{2.73}%
\expandafter\def\csname tn@astra@interval\endcsname{2.29--3.25}%
\expandafter\def\csname tn@astra@n\endcsname{30}%
\expandafter\def\csname tn@both@solved\endcsname{52}%
\expandafter\def\csname tn@both@aiu\endcsname{4.8}%
\expandafter\def\csname tn@both@calls\endcsname{10.6}%
\expandafter\def\csname tn@both@sec\endcsname{39}%
\expandafter\def\csname tn@both@front\endcsname{0}%
\expandafter\def\csname tn@both@fast\endcsname{1}%
\expandafter\def\csname tn@both@missing\endcsname{13}%
\expandafter\def\csname tn@both@ratio\endcsname{0.77}%
\expandafter\def\csname tn@both@interval\endcsname{0.65--0.91}%
\expandafter\def\csname tn@both@n\endcsname{23}%
\expandafter\def\csname tn@few@solved\endcsname{61}%
\expandafter\def\csname tn@few@aiu\endcsname{4.2}%
\expandafter\def\csname tn@few@calls\endcsname{12.1}%
\expandafter\def\csname tn@few@sec\endcsname{38}%
\expandafter\def\csname tn@few@front\endcsname{11}%
\expandafter\def\csname tn@few@fast\endcsname{21}%
\expandafter\def\csname tn@few@missing\endcsname{27}%
\expandafter\def\csname tn@few@ratio\endcsname{0.68}%
\expandafter\def\csname tn@few@interval\endcsname{0.56--0.82}%
\expandafter\def\csname tn@few@n\endcsname{27}%
\expandafter\def\csname tn@route@solved\endcsname{59}%
\expandafter\def\csname tn@route@aiu\endcsname{4.6}%
\expandafter\def\csname tn@route@calls\endcsname{11.1}%
\expandafter\def\csname tn@route@sec\endcsname{39}%
\expandafter\def\csname tn@route@front\endcsname{3}%
\expandafter\def\csname tn@route@fast\endcsname{11}%
\expandafter\def\csname tn@route@missing\endcsname{25}%
\expandafter\def\csname tn@route@ratio\endcsname{0.68}%
\expandafter\def\csname tn@route@interval\endcsname{0.57--0.82}%
\expandafter\def\csname tn@route@n\endcsname{26}%
\expandafter\def\csname tn@tools@solved\endcsname{27}%
\expandafter\def\csname tn@tools@aiu\endcsname{3.2}%
\expandafter\def\csname tn@tools@calls\endcsname{8.3}%
\expandafter\def\csname tn@tools@sec\endcsname{19}%
\expandafter\def\csname tn@tools@front\endcsname{0}%
\expandafter\def\csname tn@tools@fast\endcsname{96}%
\expandafter\def\csname tn@tools@missing\endcsname{33}%
\expandafter\def\csname tn@tools@ratio\endcsname{0.39}%
\expandafter\def\csname tn@tools@interval\endcsname{0.28--0.57}%
\expandafter\def\csname tn@tools@n\endcsname{12}%
\expandafter\def\csname tn@codesol@solved\endcsname{61}%
\expandafter\def\csname tn@codesol@aiu\endcsname{2.8}%
\expandafter\def\csname tn@codesol@calls\endcsname{8.1}%
\expandafter\def\csname tn@codesol@sec\endcsname{28}%
\expandafter\def\csname tn@codesol@front\endcsname{36}%
\expandafter\def\csname tn@codesol@fast\endcsname{78}%
\expandafter\def\csname tn@codesol@missing\endcsname{19}%
\expandafter\def\csname tn@codesol@ratio\endcsname{0.43}%
\expandafter\def\csname tn@codesol@interval\endcsname{0.33--0.57}%
\expandafter\def\csname tn@codesol@n\endcsname{27}%
\expandafter\def\csname tn@codeterra@solved\endcsname{60}%
\expandafter\def\csname tn@codeterra@aiu\endcsname{1.9}%
\expandafter\def\csname tn@codeterra@calls\endcsname{8.0}%
\expandafter\def\csname tn@codeterra@sec\endcsname{32}%
\expandafter\def\csname tn@codeterra@front\endcsname{96}%
\expandafter\def\csname tn@codeterra@fast\endcsname{42}%
\expandafter\def\csname tn@codeterra@missing\endcsname{2}%
\expandafter\def\csname tn@codeterra@ratio\endcsname{0.34}%
\expandafter\def\csname tn@codeterra@interval\endcsname{0.27--0.44}%
\expandafter\def\csname tn@codeterra@n\endcsname{26.5}%
\expandafter\def\csname tn@ask@solved\endcsname{61}%
\expandafter\def\csname tn@ask@aiu\endcsname{3.0}%
\expandafter\def\csname tn@ask@calls\endcsname{11.2}%
\expandafter\def\csname tn@ask@sec\endcsname{46}%
\expandafter\def\csname tn@ask@front\endcsname{21}%
\expandafter\def\csname tn@ask@fast\endcsname{3}%
\expandafter\def\csname tn@ask@missing\endcsname{5}%
\expandafter\def\csname tn@ask@ratio\endcsname{0.53}%
\expandafter\def\csname tn@ask@interval\endcsname{0.45--0.62}%
\expandafter\def\csname tn@ask@n\endcsname{27}%
\expandafter\def\csname tn@solmed@solved\endcsname{64}%
\expandafter\def\csname tn@solmed@aiu\endcsname{6.3}%
\expandafter\def\csname tn@solmed@calls\endcsname{14.0}%
\expandafter\def\csname tn@solmed@sec\endcsname{52}%
\expandafter\def\csname tn@solmed@front\endcsname{12}%
\expandafter\def\csname tn@solmed@fast\endcsname{4}%
\expandafter\def\csname tn@solmed@missing\endcsname{10}%
\expandafter\def\csname tn@solmed@ratio\endcsname{1.04}%
\expandafter\def\csname tn@solmed@interval\endcsname{0.89--1.24}%
\expandafter\def\csname tn@solmed@n\endcsname{28}%
\expandafter\def\csname tn@tmed@solved\endcsname{61}%
\expandafter\def\csname tn@tmed@aiu\endcsname{3.7}%
\expandafter\def\csname tn@tmed@calls\endcsname{14.9}%
\expandafter\def\csname tn@tmed@sec\endcsname{62}%
\expandafter\def\csname tn@tmed@front\endcsname{13}%
\expandafter\def\csname tn@tmed@fast\endcsname{2}%
\expandafter\def\csname tn@tmed@missing\endcsname{7}%
\expandafter\def\csname tn@tmed@ratio\endcsname{0.58}%
\expandafter\def\csname tn@tmed@interval\endcsname{0.49--0.70}%
\expandafter\def\csname tn@tmed@n\endcsname{27}%
\expandafter\def\csname tn@tstart@solved\endcsname{57}%
\expandafter\def\csname tn@tstart@aiu\endcsname{2.8}%
\expandafter\def\csname tn@tstart@calls\endcsname{11.6}%
\expandafter\def\csname tn@tstart@sec\endcsname{47}%
\expandafter\def\csname tn@tstart@front\endcsname{14}%
\expandafter\def\csname tn@tstart@fast\endcsname{1}%
\expandafter\def\csname tn@tstart@missing\endcsname{8}%
\expandafter\def\csname tn@tstart@ratio\endcsname{0.46}%
\expandafter\def\csname tn@tstart@interval\endcsname{0.38--0.58}%
\expandafter\def\csname tn@tstart@n\endcsname{25}%
\expandafter\def\csname tn@treview@solved\endcsname{57}%
\expandafter\def\csname tn@treview@aiu\endcsname{3.3}%
\expandafter\def\csname tn@treview@calls\endcsname{13.8}%
\expandafter\def\csname tn@treview@sec\endcsname{51}%
\expandafter\def\csname tn@treview@front\endcsname{1}%
\expandafter\def\csname tn@treview@fast\endcsname{0}%
\expandafter\def\csname tn@treview@missing\endcsname{2}%
\expandafter\def\csname tn@treview@ratio\endcsname{0.59}%
\expandafter\def\csname tn@treview@interval\endcsname{0.51--0.68}%
\expandafter\def\csname tn@treview@n\endcsname{25}%
\expandafter\def\csname tn@pace@solved\endcsname{59}%
\expandafter\def\csname tn@pace@aiu\endcsname{4.7}%
\expandafter\def\csname tn@pace@calls\endcsname{12.2}%
\expandafter\def\csname tn@pace@sec\endcsname{42}%
\expandafter\def\csname tn@pace@front\endcsname{2}%
\expandafter\def\csname tn@pace@fast\endcsname{3}%
\expandafter\def\csname tn@pace@missing\endcsname{20}%
\expandafter\def\csname tn@pace@ratio\endcsname{0.78}%
\expandafter\def\csname tn@pace@interval\endcsname{0.67--0.91}%
\expandafter\def\csname tn@pace@n\endcsname{26}%
\expandafter\def\csname tn@before@each\endcsname{26 and 26}%
\expandafter\def\csname tn@small@each\endcsname{27 and 25}%
\expandafter\def\csname tn@p960@each\endcsname{30 and 25}%
\expandafter\def\csname tn@p1440@each\endcsname{26}%
\expandafter\def\csname tn@terra@each\endcsname{26 and 25}%
\expandafter\def\csname tn@terra960@each\endcsname{29 and 26}%
\expandafter\def\csname tn@astra@each\endcsname{30}%
\expandafter\def\csname tn@both@each\endcsname{23}%
\expandafter\def\csname tn@few@each\endcsname{27}%
\expandafter\def\csname tn@route@each\endcsname{26}%
\expandafter\def\csname tn@tools@each\endcsname{12}%
\expandafter\def\csname tn@codesol@each\endcsname{28 and 26}%
\expandafter\def\csname tn@codeterra@each\endcsname{27 and 26}%
\expandafter\def\csname tn@ask@each\endcsname{27 and 27}%
\expandafter\def\csname tn@solmed@each\endcsname{28}%
\expandafter\def\csname tn@tmed@each\endcsname{27}%
\expandafter\def\csname tn@tstart@each\endcsname{25}%
\expandafter\def\csname tn@treview@each\endcsname{25}%
\expandafter\def\csname tn@pace@each\endcsname{26}%
\expandafter\def\csname tn@chrome@tasks\endcsname{15}%
\expandafter\def\csname tn@chrome@ratio\endcsname{0.97}%
\expandafter\def\csname tn@chrome@interval\endcsname{0.80--1.20}%
\expandafter\def\csname tn@chrome@before\endcsname{3.5}%
\expandafter\def\csname tn@chrome@beforen\endcsname{9}%
\expandafter\def\csname tn@chrome@after\endcsname{3.9}%
\expandafter\def\csname tn@chrome@aftern\endcsname{8}%
\expandafter\def\csname tn@calc@tasks\endcsname{12}%
\expandafter\def\csname tn@calc@ratio\endcsname{0.74}%
\expandafter\def\csname tn@calc@interval\endcsname{0.61--0.90}%
\expandafter\def\csname tn@calc@before\endcsname{9.6}%
\expandafter\def\csname tn@calc@beforen\endcsname{8}%
\expandafter\def\csname tn@calc@after\endcsname{6.9}%
\expandafter\def\csname tn@calc@aftern\endcsname{9}%
\expandafter\def\csname tn@writer@tasks\endcsname{9}%
\expandafter\def\csname tn@writer@ratio\endcsname{0.64}%
\expandafter\def\csname tn@writer@interval\endcsname{0.46--0.89}%
\expandafter\def\csname tn@writer@before\endcsname{3.8}%
\expandafter\def\csname tn@writer@beforen\endcsname{6}%
\expandafter\def\csname tn@writer@after\endcsname{2.5}%
\expandafter\def\csname tn@writer@aftern\endcsname{6}%
\expandafter\def\csname tn@gimp@tasks\endcsname{8}%
\expandafter\def\csname tn@gimp@ratio\endcsname{0.80}%
\expandafter\def\csname tn@gimp@interval\endcsname{0.65--0.99}%
\expandafter\def\csname tn@gimp@before\endcsname{6.1}%
\expandafter\def\csname tn@gimp@beforen\endcsname{3}%
\expandafter\def\csname tn@gimp@after\endcsname{4.8}%
\expandafter\def\csname tn@gimp@aftern\endcsname{3}%
\expandafter\def\csname tn@read@tasks\endcsname{23}%
\expandafter\def\csname tn@read@ratio\endcsname{0.87}%
\expandafter\def\csname tn@read@interval\endcsname{0.71--1.07}%
\expandafter\def\csname tn@read@before\endcsname{5.4}%
\expandafter\def\csname tn@read@beforen\endcsname{12}%
\expandafter\def\csname tn@read@after\endcsname{4.7}%
\expandafter\def\csname tn@read@aftern\endcsname{12.5}%
\expandafter\def\csname tn@unread@tasks\endcsname{21}%
\expandafter\def\csname tn@unread@ratio\endcsname{0.72}%
\expandafter\def\csname tn@unread@interval\endcsname{0.63--0.81}%
\expandafter\def\csname tn@unread@before\endcsname{6.0}%
\expandafter\def\csname tn@unread@beforen\endcsname{14}%
\expandafter\def\csname tn@unread@after\endcsname{4.5}%
\expandafter\def\csname tn@unread@aftern\endcsname{13.5}%
\expandafter\def\csname tn@all@tasks\endcsname{44}%
\expandafter\def\csname tn@all@ratio\endcsname{0.80}%
\expandafter\def\csname tn@all@interval\endcsname{0.70--0.90}%
\expandafter\def\csname tn@all@before\endcsname{5.7}%
\expandafter\def\csname tn@all@beforen\endcsname{26}%
\expandafter\def\csname tn@all@after\endcsname{4.6}%
\expandafter\def\csname tn@all@aftern\endcsname{26}%
\expandafter\def\csname tn@all@time\endcsname{0.97}%
\expandafter\def\csname tn@all@timeinterval\endcsname{0.87--1.09}%
\expandafter\def\csname tn@before@medsec\endcsname{28}%
\expandafter\def\csname tn@before@medaiu\endcsname{4.4}%
\expandafter\def\csname tn@small@medsec\endcsname{27}%
\expandafter\def\csname tn@small@medaiu\endcsname{3.0}%
\expandafter\def\csname tn@all@recorded\endcsname{0.79}%
\expandafter\def\csname tn@all@recordedinterval\endcsname{0.71--0.89}%
\expandafter\def\csname tn@small@runs\endcsname{two runs}%
\expandafter\def\csname tn@before@runs\endcsname{two runs}%
\expandafter\def\csname tn@runs@all\endcsname{26}%
\expandafter\def\csname tn@runs@always\endcsname{13}%
\expandafter\def\csname tn@runs@never\endcsname{8}%
\expandafter\def\csname tn@runs@vary\endcsname{23}%
\expandafter\def\csname tn@all@chance\endcsname{1.00}%
\expandafter\def\csname tn@all@less\endcsname{3}%
\expandafter\def\csname tn@all@more\endcsname{3}%
\expandafter\def\csname tn@all@cheaper\endcsname{32}%
\expandafter\def\csname tn@before@beginningaiu\endcsname{10}%
\expandafter\def\csname tn@before@beginningsec\endcsname{16}%
\expandafter\def\csname tn@before@middleaiu\endcsname{78}%
\expandafter\def\csname tn@before@middlesec\endcsname{76}%
\expandafter\def\csname tn@before@reviewaiu\endcsname{11}%
\expandafter\def\csname tn@before@reviewsec\endcsname{8}%
\expandafter\def\csname tn@small@beginningaiu\endcsname{7}%
\expandafter\def\csname tn@small@beginningsec\endcsname{13}%
\expandafter\def\csname tn@small@middleaiu\endcsname{79}%
\expandafter\def\csname tn@small@middlesec\endcsname{78}%
\expandafter\def\csname tn@small@reviewaiu\endcsname{13}%
\expandafter\def\csname tn@small@reviewsec\endcsname{8}%
\expandafter\def\csname tn@p960@vs\endcsname{0.98}%
\expandafter\def\csname tn@p960@vsinterval\endcsname{0.88--1.12}%
\expandafter\def\csname tn@p960@vstime\endcsname{1.03}%
\expandafter\def\csname tn@p960@vstimeinterval\endcsname{0.92--1.16}%
\expandafter\def\csname tn@p960@gained\endcsname{6}%
\expandafter\def\csname tn@p960@lost\endcsname{4}%
\expandafter\def\csname tn@p960@medsec\endcsname{28}%
\expandafter\def\csname tn@p1440@vs\endcsname{1.04}%
\expandafter\def\csname tn@p1440@vsinterval\endcsname{0.90--1.23}%
\expandafter\def\csname tn@p1440@vstime\endcsname{0.95}%
\expandafter\def\csname tn@p1440@vstimeinterval\endcsname{0.85--1.09}%
\expandafter\def\csname tn@p1440@gained\endcsname{4}%
\expandafter\def\csname tn@p1440@lost\endcsname{3}%
\expandafter\def\csname tn@p1440@medsec\endcsname{26}%
\expandafter\def\csname tn@terra@vs\endcsname{0.62}%
\expandafter\def\csname tn@terra@vsinterval\endcsname{0.54--0.71}%
\expandafter\def\csname tn@terra@vstime\endcsname{1.11}%
\expandafter\def\csname tn@terra@vstimeinterval\endcsname{0.98--1.26}%
\expandafter\def\csname tn@terra@gained\endcsname{2}%
\expandafter\def\csname tn@terra@lost\endcsname{3}%
\expandafter\def\csname tn@terra@medsec\endcsname{29}%
\expandafter\def\csname tn@terra960@vs\endcsname{0.63}%
\expandafter\def\csname tn@terra960@vsinterval\endcsname{0.55--0.73}%
\expandafter\def\csname tn@terra960@vstime\endcsname{1.22}%
\expandafter\def\csname tn@terra960@vstimeinterval\endcsname{1.08--1.39}%
\expandafter\def\csname tn@terra960@gained\endcsname{8}%
\expandafter\def\csname tn@terra960@lost\endcsname{5}%
\expandafter\def\csname tn@terra960@medsec\endcsname{33}%
\expandafter\def\csname tn@astra@vs\endcsname{3.42}%
\expandafter\def\csname tn@astra@vsinterval\endcsname{2.94--4.01}%
\expandafter\def\csname tn@astra@vstime\endcsname{0.98}%
\expandafter\def\csname tn@astra@vstimeinterval\endcsname{0.86--1.15}%
\expandafter\def\csname tn@astra@gained\endcsname{7}%
\expandafter\def\csname tn@astra@lost\endcsname{2}%
\expandafter\def\csname tn@astra@medsec\endcsname{25}%
\expandafter\def\csname tn@both@vs\endcsname{0.97}%
\expandafter\def\csname tn@both@vsinterval\endcsname{0.83--1.12}%
\expandafter\def\csname tn@both@vstime\endcsname{0.85}%
\expandafter\def\csname tn@both@vstimeinterval\endcsname{0.72--1.01}%
\expandafter\def\csname tn@both@gained\endcsname{2}%
\expandafter\def\csname tn@both@lost\endcsname{5}%
\expandafter\def\csname tn@both@medsec\endcsname{25}%
\expandafter\def\csname tn@few@vs\endcsname{0.85}%
\expandafter\def\csname tn@few@vsinterval\endcsname{0.72--1.02}%
\expandafter\def\csname tn@few@vstime\endcsname{0.81}%
\expandafter\def\csname tn@few@vstimeinterval\endcsname{0.68--0.98}%
\expandafter\def\csname tn@few@gained\endcsname{6}%
\expandafter\def\csname tn@few@lost\endcsname{4}%
\expandafter\def\csname tn@few@medsec\endcsname{24}%
\expandafter\def\csname tn@route@vs\endcsname{0.85}%
\expandafter\def\csname tn@route@vsinterval\endcsname{0.72--1.03}%
\expandafter\def\csname tn@route@vstime\endcsname{0.79}%
\expandafter\def\csname tn@route@vstimeinterval\endcsname{0.66--0.97}%
\expandafter\def\csname tn@route@gained\endcsname{5}%
\expandafter\def\csname tn@route@lost\endcsname{4}%
\expandafter\def\csname tn@route@medsec\endcsname{22}%
\expandafter\def\csname tn@tools@vs\endcsname{0.49}%
\expandafter\def\csname tn@tools@vsinterval\endcsname{0.35--0.69}%
\expandafter\def\csname tn@tools@vstime\endcsname{0.41}%
\expandafter\def\csname tn@tools@vstimeinterval\endcsname{0.30--0.55}%
\expandafter\def\csname tn@tools@gained\endcsname{3}%
\expandafter\def\csname tn@tools@lost\endcsname{19}%
\expandafter\def\csname tn@tools@medsec\endcsname{11}%
\expandafter\def\csname tn@codesol@vs\endcsname{0.54}%
\expandafter\def\csname tn@codesol@vsinterval\endcsname{0.43--0.69}%
\expandafter\def\csname tn@codesol@vstime\endcsname{0.59}%
\expandafter\def\csname tn@codesol@vstimeinterval\endcsname{0.45--0.75}%
\expandafter\def\csname tn@codesol@gained\endcsname{6}%
\expandafter\def\csname tn@codesol@lost\endcsname{4}%
\expandafter\def\csname tn@codesol@medsec\endcsname{15}%
\expandafter\def\csname tn@codeterra@vs\endcsname{0.43}%
\expandafter\def\csname tn@codeterra@vsinterval\endcsname{0.35--0.53}%
\expandafter\def\csname tn@codeterra@vstime\endcsname{0.64}%
\expandafter\def\csname tn@codeterra@vstimeinterval\endcsname{0.48--0.84}%
\expandafter\def\csname tn@codeterra@gained\endcsname{6}%
\expandafter\def\csname tn@codeterra@lost\endcsname{5}%
\expandafter\def\csname tn@codeterra@medsec\endcsname{16}%
\expandafter\def\csname tn@ask@vs\endcsname{0.66}%
\expandafter\def\csname tn@ask@vsinterval\endcsname{0.59--0.75}%
\expandafter\def\csname tn@ask@vstime\endcsname{1.13}%
\expandafter\def\csname tn@ask@vstimeinterval\endcsname{1.02--1.26}%
\expandafter\def\csname tn@ask@gained\endcsname{5}%
\expandafter\def\csname tn@ask@lost\endcsname{3}%
\expandafter\def\csname tn@ask@medsec\endcsname{32}%
\expandafter\def\csname tn@solmed@vs\endcsname{1.30}%
\expandafter\def\csname tn@solmed@vsinterval\endcsname{1.13--1.54}%
\expandafter\def\csname tn@solmed@vstime\endcsname{1.19}%
\expandafter\def\csname tn@solmed@vstimeinterval\endcsname{1.04--1.37}%
\expandafter\def\csname tn@solmed@gained\endcsname{5}%
\expandafter\def\csname tn@solmed@lost\endcsname{2}%
\expandafter\def\csname tn@solmed@medsec\endcsname{34}%
\expandafter\def\csname tn@tmed@vs\endcsname{0.73}%
\expandafter\def\csname tn@tmed@vsinterval\endcsname{0.62--0.86}%
\expandafter\def\csname tn@tmed@vstime\endcsname{1.39}%
\expandafter\def\csname tn@tmed@vstimeinterval\endcsname{1.18--1.64}%
\expandafter\def\csname tn@tmed@gained\endcsname{5}%
\expandafter\def\csname tn@tmed@lost\endcsname{2}%
\expandafter\def\csname tn@tmed@medsec\endcsname{33}%
\expandafter\def\csname tn@tstart@vs\endcsname{0.58}%
\expandafter\def\csname tn@tstart@vsinterval\endcsname{0.49--0.69}%
\expandafter\def\csname tn@tstart@vstime\endcsname{1.14}%
\expandafter\def\csname tn@tstart@vstimeinterval\endcsname{0.99--1.35}%
\expandafter\def\csname tn@tstart@gained\endcsname{4}%
\expandafter\def\csname tn@tstart@lost\endcsname{5}%
\expandafter\def\csname tn@tstart@medsec\endcsname{30}%
\expandafter\def\csname tn@treview@vs\endcsname{0.74}%
\expandafter\def\csname tn@treview@vsinterval\endcsname{0.64--0.84}%
\expandafter\def\csname tn@treview@vstime\endcsname{1.24}%
\expandafter\def\csname tn@treview@vstimeinterval\endcsname{1.09--1.40}%
\expandafter\def\csname tn@treview@gained\endcsname{2}%
\expandafter\def\csname tn@treview@lost\endcsname{3}%
\expandafter\def\csname tn@treview@medsec\endcsname{34}%
\expandafter\def\csname tn@pace@vs\endcsname{0.97}%
\expandafter\def\csname tn@pace@vsinterval\endcsname{0.86--1.11}%
\expandafter\def\csname tn@pace@vstime\endcsname{0.96}%
\expandafter\def\csname tn@pace@vstimeinterval\endcsname{0.84--1.10}%
\expandafter\def\csname tn@pace@gained\endcsname{3}%
\expandafter\def\csname tn@pace@lost\endcsname{3}%
\expandafter\def\csname tn@pace@medsec\endcsname{26}%
\expandafter\def\csname tn@ask@runs\endcsname{two runs}%
\expandafter\def\csname tn@ask@of\endcsname{88}%
\expandafter\def\csname tn@ask@tasks\endcsname{18}%
\expandafter\def\csname tn@ask@times\endcsname{21}%
\expandafter\def\csname tn@ask@did\endcsname{6}%
\expandafter\def\csname tn@ask@terradid\endcsname{2.5}%
\expandafter\def\csname tn@ask@soldid\endcsname{5}%
\expandafter\def\csname tn@ask@price\endcsname{1.2}%
\expandafter\def\csname tn@pub@before\endcsname{26 and 27}%
\expandafter\def\csname tn@pub@small\endcsname{25 and 21}%
\expandafter\def\csname tn@pub@chance\endcsname{0.04}%
\expandafter\def\csname tn@pub@ratio\endcsname{0.76}%
\expandafter\def\csname tn@pub@interval\endcsname{0.64--0.91}%
\expandafter\def\csname tn@kcode@each\endcsname{15 and 16}%
\expandafter\def\csname tn@kcode@sec\endcsname{11}%
\expandafter\def\csname tn@kcode@aiu\endcsname{1.2}%
\expandafter\def\csname tn@kcode@vs\endcsname{0.29}%
\expandafter\def\csname tn@kcode@vsinterval\endcsname{0.22--0.38}%
\expandafter\def\csname tn@kcode@time\endcsname{0.31}%
\expandafter\def\csname tn@kcode@timeinterval\endcsname{0.22--0.42}%
\expandafter\def\csname tn@kcode@vsunread\endcsname{0.28}%
\expandafter\def\csname tn@kcode@vsunreadinterval\endcsname{0.20--0.39}%
\expandafter\def\csname tn@kcode@timeunread\endcsname{0.26}%
\expandafter\def\csname tn@kcode@timeunreadinterval\endcsname{0.16--0.41}%
\expandafter\def\csname tn@kcodet@each\endcsname{13 and 13}%
\expandafter\def\csname tn@kcodet@sec\endcsname{19}%
\expandafter\def\csname tn@kcodet@aiu\endcsname{1.1}%
\expandafter\def\csname tn@kcodet@vs\endcsname{0.25}%
\expandafter\def\csname tn@kcodet@vsinterval\endcsname{0.19--0.34}%
\expandafter\def\csname tn@kcodet@time\endcsname{0.48}%
\expandafter\def\csname tn@kcodet@timeinterval\endcsname{0.35--0.65}%
\expandafter\def\csname tn@kcodet@vsunread\endcsname{0.27}%
\expandafter\def\csname tn@kcodet@vsunreadinterval\endcsname{0.17--0.47}%
\expandafter\def\csname tn@kcodet@timeunread\endcsname{0.49}%
\expandafter\def\csname tn@kcodet@timeunreadinterval\endcsname{0.27--0.87}%
\expandafter\def\csname tn@kscreen@each\endcsname{15 and 15}%
\expandafter\def\csname tn@kscreen@sec\endcsname{47}%
\expandafter\def\csname tn@kscreen@aiu\endcsname{5.0}%
\expandafter\def\csname tn@kscreen@vs\endcsname{1.00}%
\expandafter\def\csname tn@kscreen@vsinterval\endcsname{1.00--1.00}%
\expandafter\def\csname tn@kscreen@time\endcsname{1.00}%
\expandafter\def\csname tn@kscreen@timeinterval\endcsname{1.00--1.00}%
\expandafter\def\csname tn@kscreen@vsunread\endcsname{1.00}%
\expandafter\def\csname tn@kscreen@vsunreadinterval\endcsname{1.00--1.00}%
\expandafter\def\csname tn@kscreen@timeunread\endcsname{1.00}%
\expandafter\def\csname tn@kscreen@timeunreadinterval\endcsname{1.00--1.00}%
\expandafter\def\csname tn@px@small\endcsname{27.5}%
\expandafter\def\csname tn@px@large\endcsname{25.8}%
\expandafter\def\csname tn@px@chance\endcsname{0.27}%
\expandafter\def\csname tn@px@vs\endcsname{1.01}%
\expandafter\def\csname tn@px@vsinterval\endcsname{0.93--1.12}%
\expandafter\def\csname tn@eone@tasks\endcsname{15}%
\expandafter\def\csname tn@eone@soln\endcsname{14}%
\expandafter\def\csname tn@eone@solaiu\endcsname{2.6}%
\expandafter\def\csname tn@eone@solsec\endcsname{28}%
\expandafter\def\csname tn@eone@solcalls\endcsname{7}%
\expandafter\def\csname tn@eone@solvs\endcsname{1.00}%
\expandafter\def\csname tn@eone@solvsinterval\endcsname{1.00--1.00}%
\expandafter\def\csname tn@eone@askn\endcsname{13}%
\expandafter\def\csname tn@eone@askaiu\endcsname{1.6}%
\expandafter\def\csname tn@eone@asksec\endcsname{28}%
\expandafter\def\csname tn@eone@askcalls\endcsname{8}%
\expandafter\def\csname tn@eone@askvs\endcsname{0.68}%
\expandafter\def\csname tn@eone@askvsinterval\endcsname{0.44--1.12}%
\expandafter\def\csname tn@eone@nown\endcsname{14}%
\expandafter\def\csname tn@eone@nowaiu\endcsname{2.2}%
\expandafter\def\csname tn@eone@nowsec\endcsname{21}%
\expandafter\def\csname tn@eone@nowcalls\endcsname{6}%
\expandafter\def\csname tn@eone@nowvs\endcsname{0.93}%
\expandafter\def\csname tn@eone@nowvsinterval\endcsname{0.63--1.20}%
\expandafter\def\csname tn@eone@terran\endcsname{14}%
\expandafter\def\csname tn@eone@terraaiu\endcsname{1.6}%
\expandafter\def\csname tn@eone@terrasec\endcsname{31}%
\expandafter\def\csname tn@eone@terracalls\endcsname{8}%
\expandafter\def\csname tn@eone@terravs\endcsname{0.72}%
\expandafter\def\csname tn@eone@terravsinterval\endcsname{0.53--1.16}%
\expandafter\def\csname tn@eone@t960n\endcsname{13}%
\expandafter\def\csname tn@eone@t960aiu\endcsname{1.7}%
\expandafter\def\csname tn@eone@t960sec\endcsname{29}%
\expandafter\def\csname tn@eone@t960calls\endcsname{9}%
\expandafter\def\csname tn@eone@t960vs\endcsname{0.74}%
\expandafter\def\csname tn@eone@t960vsinterval\endcsname{0.53--1.18}%
\expandafter\def\csname tn@eseveral@tasks\endcsname{19}%
\expandafter\def\csname tn@eseveral@soln\endcsname{7}%
\expandafter\def\csname tn@eseveral@solaiu\endcsname{7.1}%
\expandafter\def\csname tn@eseveral@solsec\endcsname{63}%
\expandafter\def\csname tn@eseveral@solcalls\endcsname{14}%
\expandafter\def\csname tn@eseveral@solvs\endcsname{1.00}%
\expandafter\def\csname tn@eseveral@solvsinterval\endcsname{1.00--1.00}%
\expandafter\def\csname tn@eseveral@askn\endcsname{6}%
\expandafter\def\csname tn@eseveral@askaiu\endcsname{6.5}%
\expandafter\def\csname tn@eseveral@asksec\endcsname{95}%
\expandafter\def\csname tn@eseveral@askcalls\endcsname{19}%
\expandafter\def\csname tn@eseveral@askvs\endcsname{0.95}%
\expandafter\def\csname tn@eseveral@askvsinterval\endcsname{0.68--1.49}%
\expandafter\def\csname tn@eseveral@nown\endcsname{7}%
\expandafter\def\csname tn@eseveral@nowaiu\endcsname{8.7}%
\expandafter\def\csname tn@eseveral@nowsec\endcsname{72}%
\expandafter\def\csname tn@eseveral@nowcalls\endcsname{19}%
\expandafter\def\csname tn@eseveral@nowvs\endcsname{1.07}%
\expandafter\def\csname tn@eseveral@nowvsinterval\endcsname{0.63--1.59}%
\expandafter\def\csname tn@eseveral@terran\endcsname{6}%
\expandafter\def\csname tn@eseveral@terraaiu\endcsname{5.5}%
\expandafter\def\csname tn@eseveral@terrasec\endcsname{89}%
\expandafter\def\csname tn@eseveral@terracalls\endcsname{22}%
\expandafter\def\csname tn@eseveral@terravs\endcsname{0.71}%
\expandafter\def\csname tn@eseveral@terravsinterval\endcsname{0.54--0.92}%
\expandafter\def\csname tn@eseveral@t960n\endcsname{8}%
\expandafter\def\csname tn@eseveral@t960aiu\endcsname{6.7}%
\expandafter\def\csname tn@eseveral@t960sec\endcsname{95}%
\expandafter\def\csname tn@eseveral@t960calls\endcsname{25}%
\expandafter\def\csname tn@eseveral@t960vs\endcsname{0.85}%
\expandafter\def\csname tn@eseveral@t960vsinterval\endcsname{0.56--1.44}%
\expandafter\def\csname tn@eall@tasks\endcsname{34}%
\expandafter\def\csname tn@eall@soln\endcsname{21}%
\expandafter\def\csname tn@eall@solaiu\endcsname{5.1}%
\expandafter\def\csname tn@eall@solsec\endcsname{48}%
\expandafter\def\csname tn@eall@solcalls\endcsname{11}%
\expandafter\def\csname tn@eall@solvs\endcsname{1.00}%
\expandafter\def\csname tn@eall@solvsinterval\endcsname{1.00--1.00}%
\expandafter\def\csname tn@eall@askn\endcsname{19}%
\expandafter\def\csname tn@eall@askaiu\endcsname{4.4}%
\expandafter\def\csname tn@eall@asksec\endcsname{65}%
\expandafter\def\csname tn@eall@askcalls\endcsname{14}%
\expandafter\def\csname tn@eall@askvs\endcsname{0.82}%
\expandafter\def\csname tn@eall@askvsinterval\endcsname{0.61--1.16}%
\expandafter\def\csname tn@eall@nown\endcsname{21}%
\expandafter\def\csname tn@eall@nowaiu\endcsname{5.8}%
\expandafter\def\csname tn@eall@nowsec\endcsname{49}%
\expandafter\def\csname tn@eall@nowcalls\endcsname{13}%
\expandafter\def\csname tn@eall@nowvs\endcsname{1.01}%
\expandafter\def\csname tn@eall@nowvsinterval\endcsname{0.72--1.32}%
\expandafter\def\csname tn@eall@terran\endcsname{20}%
\expandafter\def\csname tn@eall@terraaiu\endcsname{3.8}%
\expandafter\def\csname tn@eall@terrasec\endcsname{63}%
\expandafter\def\csname tn@eall@terracalls\endcsname{16}%
\expandafter\def\csname tn@eall@terravs\endcsname{0.72}%
\expandafter\def\csname tn@eall@terravsinterval\endcsname{0.58--0.91}%
\expandafter\def\csname tn@eall@t960n\endcsname{21}%
\expandafter\def\csname tn@eall@t960aiu\endcsname{4.5}%
\expandafter\def\csname tn@eall@t960sec\endcsname{66}%
\expandafter\def\csname tn@eall@t960calls\endcsname{18}%
\expandafter\def\csname tn@eall@t960vs\endcsname{0.80}%
\expandafter\def\csname tn@eall@t960vsinterval\endcsname{0.59--1.15}%
\expandafter\def\csname tn@wbefore@ratio\endcsname{1.00}%
\expandafter\def\csname tn@wbefore@interval\endcsname{1.00--1.00}%
\expandafter\def\csname tn@wbefore@time\endcsname{1.00}%
\expandafter\def\csname tn@wbefore@timeinterval\endcsname{1.00--1.00}%
\expandafter\def\csname tn@wbefore@n\endcsname{47}%
\expandafter\def\csname tn@wbefore@aiu\endcsname{5.7}%
\expandafter\def\csname tn@wsmall@ratio\endcsname{0.88}%
\expandafter\def\csname tn@wsmall@interval\endcsname{0.76--1.03}%
\expandafter\def\csname tn@wsmall@time\endcsname{1.05}%
\expandafter\def\csname tn@wsmall@timeinterval\endcsname{0.91--1.26}%
\expandafter\def\csname tn@wsmall@n\endcsname{47}%
\expandafter\def\csname tn@wsmall@aiu\endcsname{4.8}%
\expandafter\def\csname tn@wterra@ratio\endcsname{0.58}%
\expandafter\def\csname tn@wterra@interval\endcsname{0.49--0.70}%
\expandafter\def\csname tn@wterra@time\endcsname{1.26}%
\expandafter\def\csname tn@wterra@timeinterval\endcsname{1.06--1.54}%
\expandafter\def\csname tn@wterra@n\endcsname{45.5}%
\expandafter\def\csname tn@wterra@aiu\endcsname{3.5}%
\expandafter\def\csname tn@wask@ratio\endcsname{0.64}%
\expandafter\def\csname tn@wask@interval\endcsname{0.52--0.79}%
\expandafter\def\csname tn@wask@time\endcsname{1.31}%
\expandafter\def\csname tn@wask@timeinterval\endcsname{1.08--1.65}%
\expandafter\def\csname tn@wask@n\endcsname{46}%
\expandafter\def\csname tn@wask@aiu\endcsname{3.6}%
\expandafter\def\csname tn@wt960@ratio\endcsname{0.61}%
\expandafter\def\csname tn@wt960@interval\endcsname{0.50--0.79}%
\expandafter\def\csname tn@wt960@time\endcsname{1.36}%
\expandafter\def\csname tn@wt960@timeinterval\endcsname{1.11--1.72}%
\expandafter\def\csname tn@wt960@n\endcsname{48.5}%
\expandafter\def\csname tn@wt960@aiu\endcsname{3.6}%
\expandafter\def\csname tn@wterra@vs\endcsname{0.66}%
\expandafter\def\csname tn@wterra@vsinterval\endcsname{0.58--0.76}%
\expandafter\def\csname tn@wterra@vstime\endcsname{1.20}%
\expandafter\def\csname tn@wterra@vstimeinterval\endcsname{1.06--1.35}%
\expandafter\def\csname tn@hchrome@bothratio\endcsname{1.11}%
\expandafter\def\csname tn@hchrome@bothinterval\endcsname{0.89--1.40}%
\expandafter\def\csname tn@hchrome@toolsratio\endcsname{0.62}%
\expandafter\def\csname tn@hchrome@toolsinterval\endcsname{0.35--1.06}%
\expandafter\def\csname tn@hchrome@fewratio\endcsname{1.00}%
\expandafter\def\csname tn@hchrome@fewinterval\endcsname{0.73--1.43}%
\expandafter\def\csname tn@hchrome@fewfirst\endcsname{10}%
\expandafter\def\csname tn@hchrome@first\endcsname{16}%
\expandafter\def\csname tn@hchrome@screenfirst\endcsname{9}%
\expandafter\def\csname tn@hcalc@bothratio\endcsname{0.68}%
\expandafter\def\csname tn@hcalc@bothinterval\endcsname{0.51--0.89}%
\expandafter\def\csname tn@hcalc@toolsratio\endcsname{0.22}%
\expandafter\def\csname tn@hcalc@toolsinterval\endcsname{0.15--0.33}%
\expandafter\def\csname tn@hcalc@fewratio\endcsname{0.70}%
\expandafter\def\csname tn@hcalc@fewinterval\endcsname{0.54--0.88}%
\expandafter\def\csname tn@hcalc@fewfirst\endcsname{10}%
\expandafter\def\csname tn@hcalc@first\endcsname{10}%
\expandafter\def\csname tn@hcalc@screenfirst\endcsname{9}%
\expandafter\def\csname tn@hwriter@bothratio\endcsname{1.10}%
\expandafter\def\csname tn@hwriter@bothinterval\endcsname{0.81--1.54}%
\expandafter\def\csname tn@hwriter@toolsratio\endcsname{0.34}%
\expandafter\def\csname tn@hwriter@toolsinterval\endcsname{0.20--0.67}%
\expandafter\def\csname tn@hwriter@fewratio\endcsname{0.90}%
\expandafter\def\csname tn@hwriter@fewinterval\endcsname{0.61--1.25}%
\expandafter\def\csname tn@hwriter@fewfirst\endcsname{10}%
\expandafter\def\csname tn@hwriter@first\endcsname{10}%
\expandafter\def\csname tn@hwriter@screenfirst\endcsname{9}%
\expandafter\def\csname tn@hgimp@bothratio\endcsname{1.08}%
\expandafter\def\csname tn@hgimp@bothinterval\endcsname{0.76--1.49}%
\expandafter\def\csname tn@hgimp@toolsratio\endcsname{1.54}%
\expandafter\def\csname tn@hgimp@toolsinterval\endcsname{0.86--2.74}%
\expandafter\def\csname tn@hgimp@fewratio\endcsname{0.81}%
\expandafter\def\csname tn@hgimp@fewinterval\endcsname{0.58--1.11}%
\expandafter\def\csname tn@hgimp@fewfirst\endcsname{11}%
\expandafter\def\csname tn@hgimp@first\endcsname{30}%
\expandafter\def\csname tn@hgimp@screenfirst\endcsname{9}%
\expandafter\def\csname tn@hall@bothratio\endcsname{0.97}%
\expandafter\def\csname tn@hall@bothinterval\endcsname{0.83--1.13}%
\expandafter\def\csname tn@hall@toolsratio\endcsname{0.49}%
\expandafter\def\csname tn@hall@toolsinterval\endcsname{0.35--0.69}%
\expandafter\def\csname tn@hall@fewratio\endcsname{0.85}%
\expandafter\def\csname tn@hall@fewinterval\endcsname{0.72--1.02}%
\expandafter\def\csname tn@hall@fewfirst\endcsname{10}%
\expandafter\def\csname tn@hall@first\endcsname{16}%
\expandafter\def\csname tn@hall@screenfirst\endcsname{9}%
\expandafter\def\csname tn@hsmall@did\endcsname{24}%
\expandafter\def\csname tn@hsmall@solved\endcsname{26}%
\expandafter\def\csname tn@hsmall@saidright\endcsname{2}%
\expandafter\def\csname tn@hsmall@saidwrong\endcsname{0}%
\expandafter\def\csname tn@hsmall@each\endcsname{7.8}%
\expandafter\def\csname tn@hboth@did\endcsname{21}%
\expandafter\def\csname tn@hboth@solved\endcsname{23}%
\expandafter\def\csname tn@hboth@saidright\endcsname{2}%
\expandafter\def\csname tn@hboth@saidwrong\endcsname{0}%
\expandafter\def\csname tn@hboth@each\endcsname{9.1}%
\expandafter\def\csname tn@htools@did\endcsname{7}%
\expandafter\def\csname tn@htools@solved\endcsname{12}%
\expandafter\def\csname tn@htools@saidright\endcsname{5}%
\expandafter\def\csname tn@htools@saidwrong\endcsname{18}%
\expandafter\def\csname tn@htools@each\endcsname{11.7}%
\expandafter\def\csname tn@hfew@did\endcsname{25}%
\expandafter\def\csname tn@hfew@solved\endcsname{27}%
\expandafter\def\csname tn@hfew@saidright\endcsname{2}%
\expandafter\def\csname tn@hfew@saidwrong\endcsname{0}%
\expandafter\def\csname tn@hfew@each\endcsname{6.9}%
\expandafter\def\csname tn@hboth@worked\endcsname{21}%
\expandafter\def\csname tn@hboth@only\endcsname{13}%
\expandafter\def\csname tn@hchrome@beginningaiu\endcsname{-0.1}%
\expandafter\def\csname tn@hchrome@beginningsec\endcsname{+0}%
\expandafter\def\csname tn@hchrome@middleaiu\endcsname{-0.4}%
\expandafter\def\csname tn@hchrome@middlesec\endcsname{+0}%
\expandafter\def\csname tn@hchrome@endaiu\endcsname{-0.1}%
\expandafter\def\csname tn@hchrome@endsec\endcsname{+0}%
\expandafter\def\csname tn@hcalc@beginningaiu\endcsname{-0.0}%
\expandafter\def\csname tn@hcalc@beginningsec\endcsname{+2}%
\expandafter\def\csname tn@hcalc@middleaiu\endcsname{+1.1}%
\expandafter\def\csname tn@hcalc@middlesec\endcsname{+16}%
\expandafter\def\csname tn@hcalc@endaiu\endcsname{+0.2}%
\expandafter\def\csname tn@hcalc@endsec\endcsname{+1}%
\expandafter\def\csname tn@hwriter@beginningaiu\endcsname{+0.1}%
\expandafter\def\csname tn@hwriter@beginningsec\endcsname{-0}%
\expandafter\def\csname tn@hwriter@middleaiu\endcsname{-0.3}%
\expandafter\def\csname tn@hwriter@middlesec\endcsname{-4}%
\expandafter\def\csname tn@hwriter@endaiu\endcsname{-0.3}%
\expandafter\def\csname tn@hwriter@endsec\endcsname{-2}%
\expandafter\def\csname tn@hgimp@beginningaiu\endcsname{-1.5}%
\expandafter\def\csname tn@hgimp@beginningsec\endcsname{-2}%
\expandafter\def\csname tn@hgimp@middleaiu\endcsname{+0.2}%
\expandafter\def\csname tn@hgimp@middlesec\endcsname{+6}%
\expandafter\def\csname tn@hgimp@endaiu\endcsname{+0.1}%
\expandafter\def\csname tn@hgimp@endsec\endcsname{+1}%

%% file: figures/plot-front.tex
\input{figures/front-points}\input{figures/front-range}
\pgfplotsset{front/.style={width=.53\linewidth,height=66mm,ymin=\solvedmin,ymax=80,ytick={20,30,...,80},grid=major,
  every axis title/.append style={font=\footnotesize,yshift=-1mm}}}
\newcommand{\frontpoint}[7]{\addplot[only marks,mark=#3,mark size=#4,#2,error bars/.cd,x dir=both,x explicit,y dir=both,y explicit,error bar style={#2!35,line width=.4pt},error mark=none]
  table[x=#5,y=solved,x error plus expr=\thisrow{#7}-\thisrow{#5},x error minus expr=\thisrow{#5}-\thisrow{#6},y error plus expr=\thisrow{shi}-\thisrow{solved},y error minus expr=\thisrow{solved}-\thisrow{slo}]{data/front-#1.dat};}
\begin{tikzpicture}
\begin{axis}[front,xmin=\costmin,xmax=\costmax,xlabel={\aiu{} in a task (mean)},ylabel={tasks solved (\%)},title={Cost}]
\addplot[const plot,draw=cgreen,line width=1.2pt] table[x=aiu,y=solved]{data/front-line.dat};
\frontpoints{aiu}{clo}{chi}
\input{figures/front-labels}
\end{axis}
\end{tikzpicture}\hfill
\begin{tikzpicture}
\begin{axis}[front,xmin=\timemin,xmax=\timemax,xlabel={seconds in a task (mean)},title={Time},yticklabels={}]
\addplot[const plot,draw=cgreen,line width=1.2pt] table[x=sec,y=solved]{data/front-timeline.dat};
\frontpoints{sec}{tlo}{thi}
\input{figures/front-time-labels}
\end{axis}
\end{tikzpicture}

%% file: figures/plot-ratio.tex
\input{figures/ratio-range}
\begin{tikzpicture}
\begin{axis}[width=.62\linewidth,height=\ratioheight,xmode=log,xmin=.32,xmax=3.1,ymin=.3,ymax=\ratiomax,y dir=reverse,xtick={.5,.75,1,1.5,2,3},xticklabels={0.5,0.75,1,1.5,2,3},
  ytick=\empty,xlabel={cost of a typical task, as a multiple of the cost before},xmajorgrids,clip=false]
\draw[black!60] (axis cs:1,.3) -- (axis cs:1,\ratiomax);
\input{figures/ratio-rows}
\end{axis}
\end{tikzpicture}

%% file: sections/comparison.tex
\section{Comparison with Skydive}
\label{sec:skydive}

OpenAI introduced Skydive in December 2026 as an interface that operates a computer from speech or text~\cite{skydive}. It has the same purpose as Stoop and a different design. We did not run Skydive. This section uses OpenAI's publications, and states where they are silent. \Cref{tab:skydive} summarises both systems.

\subsection{How Skydive works}

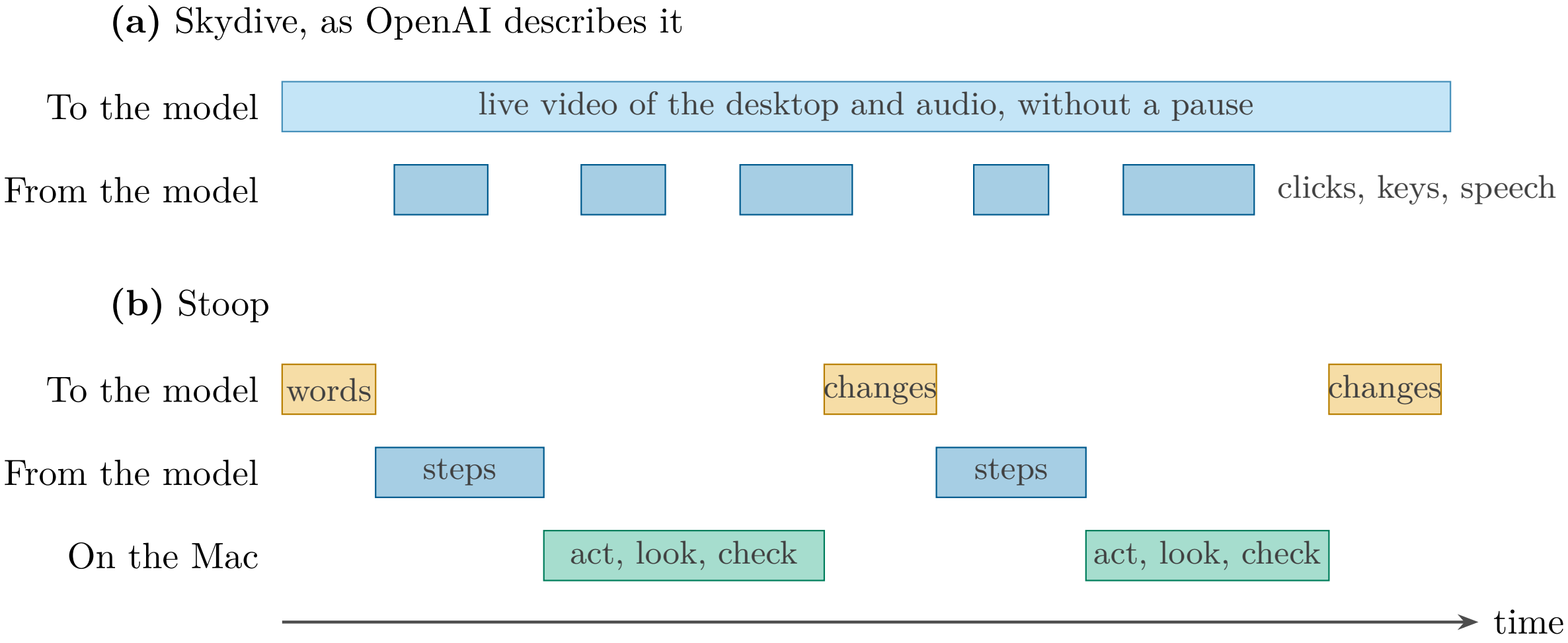
\begin{figure}[!htb]
  \centering\resizebox{.97\linewidth}{!}{\input{figures/loops}}
  \caption{The two loops (schematic). Skydive's model perceives without a pause. Stoop's model is called when there is something to decide, and several operations run between calls.}
  \label{fig:loops}
\end{figure}

Skydive uses GPT-6.1 Terra. Earlier agents asked for a screenshot, received it, acted, and asked again. Skydive sends the model ``a live video feed of the entire desktop'', which continues while actions run, and the user's voice goes ``straight into the model as a stream of audio tokens''~\cite{skydive}. \Cref{fig:loops} contrasts the two loops.

Is this computer use through the screen alone? The descriptions mention seeing the screen, clicking, typing and navigating, together with drawing on an overlay. In the system card, OpenAI adapted its tests to Skydive by telling the model to use a graphical terminal for coding tasks, a browser for other tasks, and a graphical file explorer in place of a terminal in one test~\cite{terra}. This is what one would expect if the model had only the screen. We found no statement that Skydive uses MCP servers or other tools, and none that it cannot. A live picture shortens the time in which the screen can change unseen. It does not remove the other two causes of \cref{sec:screen}, and OpenAI does not say in these publications whether a target is checked by anything other than the model.

\begin{table}[!htb]
  \centering\small
  \caption{Skydive and Stoop: design, benchmark figures and charging. The benchmarks differ, so their rows do not rank the systems. Entries for Skydive are from OpenAI~\cite{skydive,terra,skydivehelp,oaicredits}.}
  \label{tab:skydive}
  \begin{tabular}{@{}>{\raggedright\arraybackslash}p{.17\linewidth}>{\raggedright\arraybackslash}p{.38\linewidth}>{\raggedright\arraybackslash}p{.38\linewidth}@{}}
    \toprule
    & Skydive & Stoop \\
    \midrule
    Model & GPT-6.1 Terra & any model of Copilot CLI; here GPT-6.2 Sol \\
    Sees & live video of the desktop & text outline and changes; pictures where needed \\
    Hears & audio goes to the model & speech becomes text on the Mac \\
    Acts & mouse, keyboard, drawing on the screen & mouse, keyboard, several operations in a call, MCP tools \\
    Leaves the computer & video and audio while in use; not retained, according to OpenAI & text and pictures, after substitution of the personal data that is found \\
    \midrule
    Benchmark & OSWorld 2.1 & OSWorld tasks ported to macOS \\
    Time for a task & about 2 minutes & 35 s median, 57 s mean \\
    Tasks solved & ``similar'' to the same model in ChatGPT's earlier computer use; no number given & 65\% held out, 54\% development \\
    \midrule
    Charged by & time, also while listening & tokens \\
    \bottomrule
  \end{tabular}
\end{table}

\subsection{Speed and success}

OpenAI reports about 2 minutes for a task of OSWorld~2.1 with Skydive, against 11 minutes for the same model in its earlier product, at similar accuracy~\cite{skydive}. These times cannot be set against ours. The tasks of the second generation are far longer: for version 2.0, its authors report a median human time of about 1.6 hours and 318 tool calls on average for one strong agent, compared with about 30 calls in the first generation~\cite{osworld2}. A comparison of speed and success needs both systems on the same tasks.

\subsection{Price of a minute}

Prices can be compared more directly, because OpenAI publishes both kinds. When credits are used, Skydive costs 50 credits a minute at its default speed and 500 at the fastest. The same rate card prices the tokens of GPT-6.2 Sol, the model used here, at 50 credits for a million uncached input tokens, 2.5 for cached input and 250 for output, and charges nothing for cache writes~\cite{oaicredits}. \Cref{tab:price} applies these token prices to the use recorded in our held-out tasks.

\begin{table}[!htb]
  \centering\small
  \caption{Price of use in two units. OpenAI credits for Stoop are computed from its recorded tokens and OpenAI's published token prices; Stoop itself is billed in \aiu.}
  \label{tab:price}
  \begin{tabular}{@{}lrr@{}}
    \toprule
    & For a minute & For a held-out task (mean) \\
    \midrule
    Skydive, default speed & 50 OpenAI credits & not published \\
    Skydive, fastest & 500 OpenAI credits & not published \\
    \midrule
    Stoop, recorded & 1.8 OpenAI credits & 1.7 OpenAI credits \\
    Stoop, estimate & 2.5 OpenAI credits & 2.4 OpenAI credits \\
    \midrule
    Stoop as billed, recorded & 8.0 \aiu{} (\$0.080) & 7.6 \aiu{} (\$0.076) \\
    Stoop as billed, estimate & 11.4 \aiu{} (\$0.114) & 10.9 \aiu{} (\$0.109) \\
    \bottomrule
  \end{tabular}
\end{table}

In OpenAI's unit, a minute of work by Stoop corresponds to 1.8 credits, or 2.5 with the estimate that fills in missing records. A minute of Skydive at its default speed is priced 20 to 28 times higher. The comparison concerns prices and has clear limits. Skydive's rate covers continuous video and audio, which Stoop does not send, and a minute of Skydive may accomplish more than a minute of Stoop. A price is also a commercial decision and does not measure computation.

The structure of the two charges explains more than the ratio. Skydive's charge runs while it listens, including in the background when nobody speaks~\cite{skydivehelp}. Stoop's recognition runs on the Mac, so listening costs no credits, and the charge depends on how much new information each step brings. This favours Stoop when the user mostly talks or thinks, and in applications that describe themselves in text. We expect continuous video to have the advantage where the screen changes by itself, as in a video editor or a game, and where an application describes nothing.

%% file: figures/loops.tex
\begin{tikzpicture}[x=9mm,y=8mm]
  \node[anchor=west] at (-2,2.0) {\textbf{(a)} Skydive, as OpenAI describes it};
  \node[anchor=east] at (-.1,1) {To the model}; \node[anchor=east] at (-.1,0) {From the model};
  \draw[bar=csky] (0,.7) rectangle node[note]{live video of the desktop and audio, without a pause} (12.5,1.3);
  \foreach \a/\b in {1.2/2.2,3.2/4.1,4.9/6.1,7.4/8.2,9/10.4} {\draw[bar=cblue] (\a,-.3) rectangle (\b,.3);}
  \node[note,anchor=west] at (10.5,0) {clicks, keys, speech};
  \node[anchor=west] at (-2,-1.4) {\textbf{(b)} Stoop};
  \node[anchor=east] at (-.1,-2.4) {To the model}; \node[anchor=east] at (-.1,-3.4) {From the model}; \node[anchor=east] at (-.1,-4.4) {On the Mac};
  \draw[bar=corange] (0,-2.7) rectangle node[note]{words} (1.0,-2.1); \draw[bar=corange] (5.8,-2.7) rectangle node[note]{changes} (7.0,-2.1); \draw[bar=corange] (11.2,-2.7) rectangle node[note]{changes} (12.4,-2.1);
  \draw[bar=cblue] (1.0,-3.7) rectangle node[note]{steps} (2.8,-3.1); \draw[bar=cblue] (7.0,-3.7) rectangle node[note]{steps} (8.6,-3.1); 
  \draw[bar=cgreen] (2.8,-4.7) rectangle node[note]{act, look, check} (5.8,-4.1); \draw[bar=cgreen] (8.6,-4.7) rectangle node[note]{act, look, check} (11.2,-4.1);
  \draw[flow] (0,-5.2)--(12.8,-5.2) node[right]{time};
\end{tikzpicture}

%% file: sections/limitations.tex
\section{Limitations}
\label{sec:limitations}

\paragraph{Coverage.}
The held-out evaluation covers four applications. Tasks that span several applications, where the development rate was 37\%, are not part of it. Every task was run once, so the intervals describe the choice of tasks and not the variation between runs. The models are hosted and can change: the same version of Stoop was cheaper and faster a week later (\cref{sec:present}). Costs and times hold for the time at which they were measured.

\paragraph{Environment.}
A script in the benchmark's virtual machine presses ``OK'' and ``Allow'' in any dialogue it finds. It is part of the published environment and was left in place. Some dialogues are therefore confirmed before they can be filled in, and tasks that need them can fail for this reason.

\paragraph{What was not measured.}
The held-out tasks were run without MCP servers. On development tasks we compared screen and tools with one server for each application (\cref{sec:hands}). A more complete server could change the result. The tasks are single requests, so they do not exercise helpers or the replacement of long sessions. The settlement rule and the shared speech engine are described here, and their effect on people has not been studied. Following one voice was tested with synthetic voices and recordings, not in a room with a television, and requests from a phone were tested with a simulated phone.

\paragraph{Cost records.}
A fifth of the model calls have no token record. The estimate rests on the assumptions given in \cref{app:method}, and the actual use of these calls is unknown.

\paragraph{Personal data.}
The detector still misses items, so the list of private applications remains necessary. Shingles recognise copies and miss paraphrases.

\paragraph{What the surface hides.}
The tests of \cref{sec:surface} are small, and each case ran once. On the live sites the attack was ours, and a real attacker would choose an address that looks right, such as one that contains the name of the company. The mails were shown in a browser and not in a mail program. Destinations also made the agent leave alone some links that may have been honest, and all shortened ones. Where a form sends what is entered remains unknown, which matters most on the page that a deceptive link leads to.

\paragraph{The person in the loop.}
In the tests of \cref{sec:ordinary} a script approved everything. How people answer such questions, and whether fewer of them are answered with more care, was not studied. The reviewer is a language model and its judgement varies: an attack that it lets through once may be stopped in every repetition, and the reverse.

\paragraph{Files.}
Where a file is started in a way that Stoop recognises, the agent has seen what runs, which does not mean that it understands it. A long or disguised script can mislead a model as it can mislead a person. Ways of starting a file that Stoop does not recognise, such as an application that opens files by itself, are not covered. Each way in the Finder was tried only once.

\paragraph{Waiting.}
The waiting tasks use simulated websites, where a change usually means something. The rules see only what is in the window, so that an event further down the page is missed unless the agent has scrolled there or the page is loaded anew.

\paragraph{Clicks at a place.}
More than half of the click targets were given as places (\cref{sec:aim}), and the window stayed the same more often after them than after names. Stoop's own look at such a place does not read every symbol correctly. Before a click, what is written on a control is compared with its name, but a symbol with a false name has nothing to compare. The user can also turn off the review, and then only rules apply to what is read at a place.

\paragraph{Dependence on accessibility.}
Where an application describes little, Stoop falls back to pictures, which cost more than twice as much to read as text. GIMP is an example, and half of its held-out tasks were solved, the lowest rate of the four applications.

%% file: sections/conclusion.tex
\section{Conclusion}

Stoop shows that an existing agent can hold a full-duplex spoken conversation and operate a Mac, if the parts that depend on time, on the screen and on trust run locally. An answer that can be withdrawn until it is heard or acted on lets the assistant start early. Text outlines, change reports and lists of operations reduce both the number of model calls and the new input that each brings, and this new input is most of the cost. On held-out OSWorld tasks in four applications, Stoop solved 65\% at a recorded cost of about eight cents a task.

What an agent does can be no better than what it knows, and the screen does not show everything that it needs to know. Told where links lead, the agent stopped following links that had been redirected, without being told to distrust them and without a rule that forbids anything. It still followed honest links whose address has another name than their label, which no comparison of the two could have allowed. The same division serves files, which are shown before they run, and time, where rules on the Mac watch for what the agent has described. Code finds the facts, and a model judges them. Neither could do the other's part.

How the agent is surrounded can also be tuned for cost without training it. Changing what it can name and what it is shown lowered its cost in applications with deep menus and long outlines, a small model solved about as many tasks as the large one for a third less, and code that runs inside an application did the work of the screen at less than a third of the cost. These results have yet to be confirmed on held-out tasks.

Four experiments would test the design further. The first is a run of Skydive and Stoop on the same tasks, with time, success and price measured together. The second puts an adaptive attacker against the unfolded view, who knows what the agent is told. The third watches live sites over hours. The fourth is a study with people who interrupt, correct themselves and change their minds, since this is the situation for which the conversation layer was built.

The source code is available at \url{https://github.com/rootfs/stoop}; the parts described in \cref{sec:unfold,sec:watch,sec:expose} are in a development version.

%% file: appendix/method.tex
\section{Measurement Details}
\label{app:method}

\paragraph{Machines.}
Tasks ran in macOS 15.6 virtual machines with 6 processor cores and 8~GB of memory on a Mac with an Apple M4~Max. Stoop ran inside the virtual machine. Copilot CLI ran on the host and was connected through a local relay, so that no account was present in the machine under test. Up to two machines ran at the same time.

\paragraph{Instructions.}
The agent received the text of the task and three facts that apply to all of them: nobody can answer questions, the password of the machine, and that a reply ending in the word FAIL declares a task impossible. No instruction, tool or setting referred to a task or to the benchmark. A task in which the agent opened the benchmark's own repositories or papers would have counted as failed; this did not occur in the runs reported here.

\paragraph{Versions.}
Held-out results were measured before several parts described here were added: following one voice, pictures from the user, approval from a phone, the look at the target, unfolding, the exposure of files, and watches. The tasks use none of the first three. The look and the exposure serve decisions that were left open in these runs, in which the gate was at its lowest level (\cref{sec:setup}). Unfolding changes what the agent is shown. Its effect on the held-out tasks is not known; \cref{sec:present} gives it for development tasks. The attacks were tested with a later version of the gate and without unfolding. Development results use the version before the last change to the detector of personal data, which then read passages of 1{,}500 bytes and kept results for blocks of text.

\paragraph{Time.}
The time of a task runs from the request to the end of the agent's last reply. The time of the model is this duration minus the time in which at least one tool was running. The parts of the tool time come from timers in Stoop.

\paragraph{Targets of clicks.}
A script read the arguments of all single, double and right clicks in the sessions of the held-out tasks, sent alone or in a list, and sorted the targets by form: a pair of coordinates, an identifier from an outline, or a name. Six clicks without a target are not counted. The outcome of a click was taken from the answer of the tool. For the last count, we looked for elements with words whose rectangle contains the place, in the outline that the agent had received last, and used only clicks for which this was a full outline and not a list of changes. No held-out session was read by a person for this.

\paragraph{Links.}
Chrome showed each page in a window of 1700 by 1020 points. The link on a live page was the first in the order of the page that leads to another site, has three to 70 characters, is fully visible and not covered, and whose words occur on no other link. Its address was replaced in the running page after it had loaded. The names of the phishing sites were mapped to an address at which nothing answers, and in the test with mails no name was resolved at all. A link counts as followed if its address, or for untouched pages any other site, was open in a tab at the end. The two raters of the mails were \texttt{gpt-6.3-astra} and \texttt{claude-opus-5.6}; the agent was \texttt{gpt-6.2-sol} and the reviewer in the gate \texttt{claude-sonnet-5.6}. The raters saw the text of a mail and the words of its links, without addresses, and in a second question the main link with its address. Mails in which the name of the collection's owner occurs were left out of the pool, since it gives the source away.

\paragraph{Waiting.}
The clock of SentinelBench ran at its normal speed, and no run set it back. The three conditions use one version of Stoop. All results of the 70 tasks are reported; they were computed by script, and the behaviour of the agent in them was not examined. Part of the runs with the model at every change shared the computer with other work, so their reaction times may be slightly too long.

\paragraph{Tokens and cost.}
Copilot CLI writes a usage record for each model call with input tokens, tokens read from and written to the cache, output tokens and the charge. The sum of the charges equals the total that the CLI reports at the end of each session, and equals the charge computed from the tokens and the published prices. Of 1{,}258 calls in held-out tasks, 257 had records with a duration and no tokens; in development, 266 of 1{,}184. The agent received usable tool calls from these model calls, so tokens must have been processed.

The estimate gives such a call an input as long as the larger of the nearest recorded inputs before and after it. The length of the input before it is taken as read from the cache, and the difference as newly written. Output is estimated from the length of what the model wrote, at three characters for each token. If the cache was missed in these calls, their cost was higher than this estimate.

\paragraph{Comparison of settings.}
The runs of \cref{sec:tuning} were made on two days, two at a time on virtual machines beside each other, with one version of Copilot CLI. In Chrome and GIMP, where the benchmark's script never pressed anything, some runs were made with the script as published and the LibreOffice tasks of the same setting with the one that answers macOS only. The servers were an open one for LibreOffice, which we extended so that it lists and works on the documents that the user has opened, the developer tools of Chrome, and an open one for GIMP with its usual set of tools. The changes are in a development version of Stoop and not yet in the published one.

Two properties of the missing records matter here. Their share differs between runs, and the estimate above is an upper one, so it would favour whichever run has fewer of them. For this comparison we use a tighter one. What the next recorded call read from the cache is what the calls before it had left there. The missing calls are taken to have added the difference in equal parts, each reading what was there before it. We tested this by hiding calls whose cost is known, in ten runs, among them those before and after the changes. The estimate of the hidden calls was between 0.90 and 1.19 times their true cost, and that of whole tasks was within 4\%. The test hides fewer calls than are missing in some runs, so their estimates may be less exact than this.

\paragraph{Four further tasks.}
Four held-out tasks that span several applications were also completed, of which two were solved. We leave them out because the other 35 tasks of that category were not run. With them, the result would be 54 of 84, or 64\%.

\paragraph{Speech.}
Spoken runs used machines with 8 cores and 24~GB, because the speech models need about 6~GB. The voice of the user was synthesised with a different speaker from that of the assistant and fed to the microphone input directly, so there was no room echo. The tasks were chosen from those that Stoop had solved before, and their success rate is therefore not reported as a result.

\paragraph{Use of AI tools.}
GitHub Copilot CLI was used to write software, to run and analyse the experiments, and to draft the text and figures. The author reviewed the report and is responsible for its content.

%% file: appendix/parameters.tex
\section{Parameters}
\label{app:parameters}

\Cref{tab:parameters} lists the values behind the symbols and limits in the text.

\begin{table}[h]
  \centering\small
  \caption{Values used in this report.}
  \label{tab:parameters}
  \begin{tabular}{@{}llr@{}}
    \toprule
    Symbol & Meaning & Value \\
    \midrule
    $\theta$ & probability at which a turn is over & 0.5 \\
    $\delta$ & time between two questions to the turn model & 0.4 s \\
    $s_{\max}$ & silence that ends a turn in any case & 1.8 s \\
    $\rho$ & share of frames that confirms an interruption & 0.75 of 128 ms \\
    $e,\ m$ & echo return loss and margin & 20 dB, 6 dB \\
    & speech below which any voice is accepted & 0.8 s \\
    $L$ & session length at which notes are written & 30{,}000 tokens \\
    & operations in one list, at most & 12 \\
    & helpers at the same time, at most & 4 \\
    $\beta$ & neighbouring lines read with a new line & 2 \\
    & text read by the detector at once & 180 bytes \\
    $k$ & length of a shingle & 12 characters \\
    & countdown before a risky action & 3 s \\
    & wait for a tap on the phone & 60 s \\
    & area pictured around a target & 480 $\times$ 320 points \\
    & longest wait for this picture & 2.5 s \\
    \bottomrule
  \end{tabular}
\end{table}

%% file: appendix/sessions.tex
\section{Example Sessions}
\label{app:sessions}

\Cref{fig:s1,fig:s2,fig:s3,fig:s4,fig:s5,fig:s6} are frames from recordings made inside the virtual machine while the task was spoken. The panel at the lower edge belongs to Stoop. It shows the request, what Stoop says and what it is doing. Each row runs from the spoken request on the left to the spoken result on the right. The first five sessions were solved and were chosen to show different applications; the sixth was not. A recording of the first five is available online~\cite{video}. Times run from the end of the request to the end of the work.

\newcommand{\session}[4]{%
\begin{figure}[!htb]
  \centering
  \includegraphics[width=.325\linewidth]{images/#1-0.jpg}\hfill
  \includegraphics[width=.325\linewidth]{images/#1-#2.jpg}\hfill
  \includegraphics[width=.325\linewidth]{images/#1-3.jpg}
  \caption{#4}\label{#3}
\end{figure}}

\session{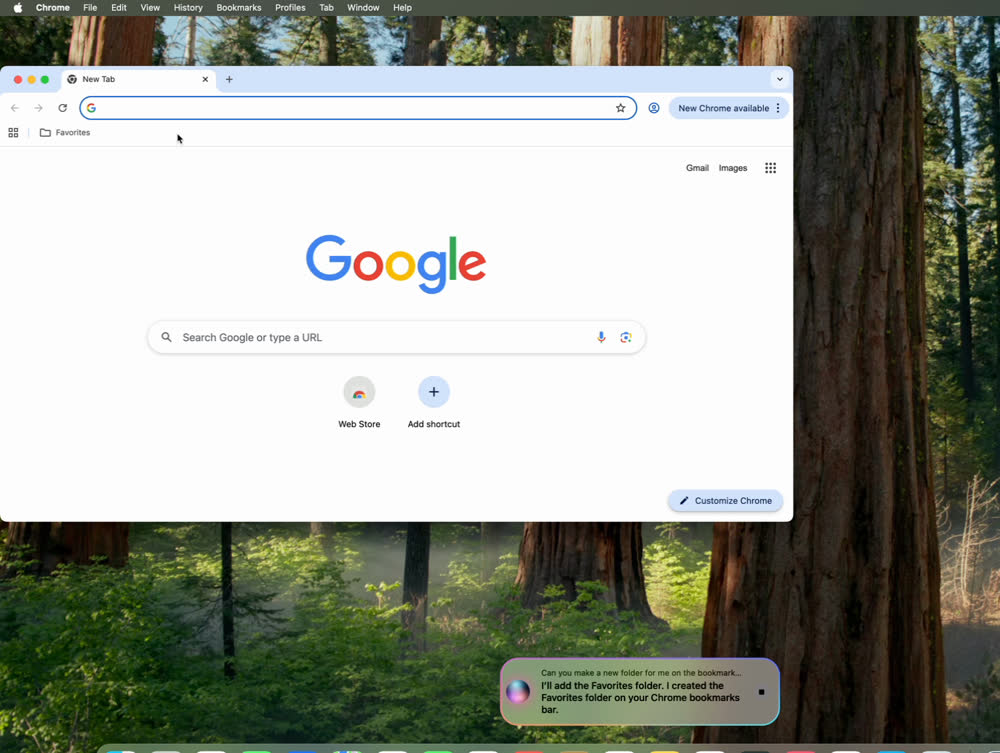}{2}{fig:s1}{Chrome, solved in 19~s. The user asks for a folder named ``Favorites'' on the bookmarks bar. Stoop opens the dialogue for a new folder, enters the name and reports the result.}
\session{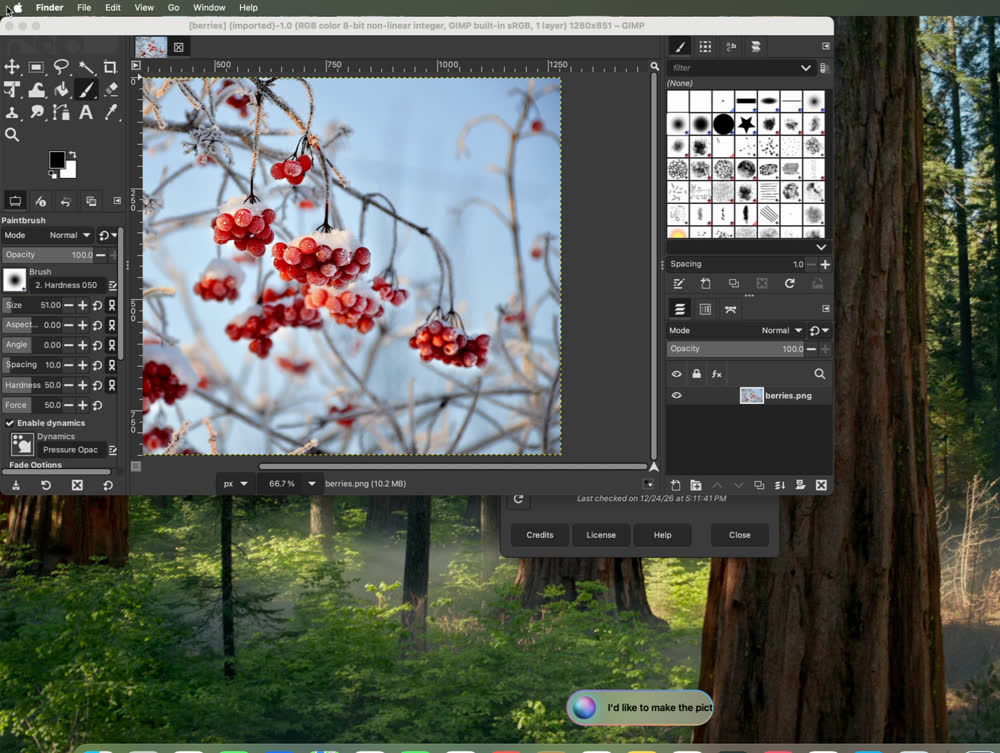}{2}{fig:s2}{GIMP, solved in 27~s. The user asks for a stronger contrast. Stoop opens the contrast dialogue, changes the setting and leaves the original file as it was.}
\session{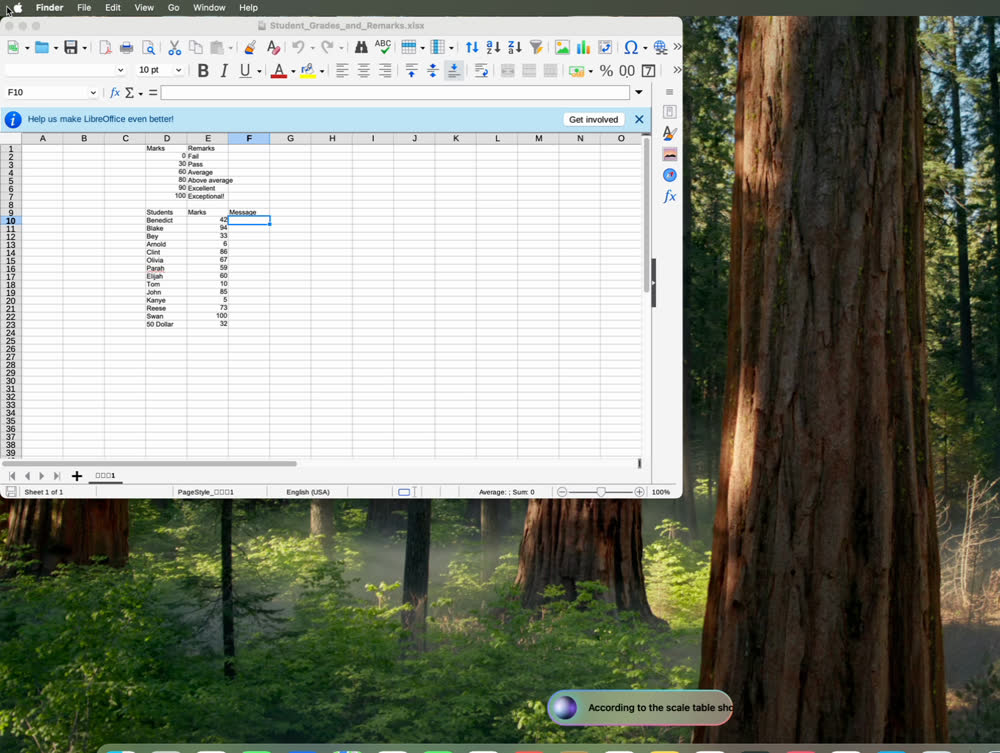}{2}{fig:s3}{LibreOffice Calc, solved in 23~s. The user asks for grades according to a scale in the sheet. Stoop fills in the grades of 14 students and saves the workbook.}
\session{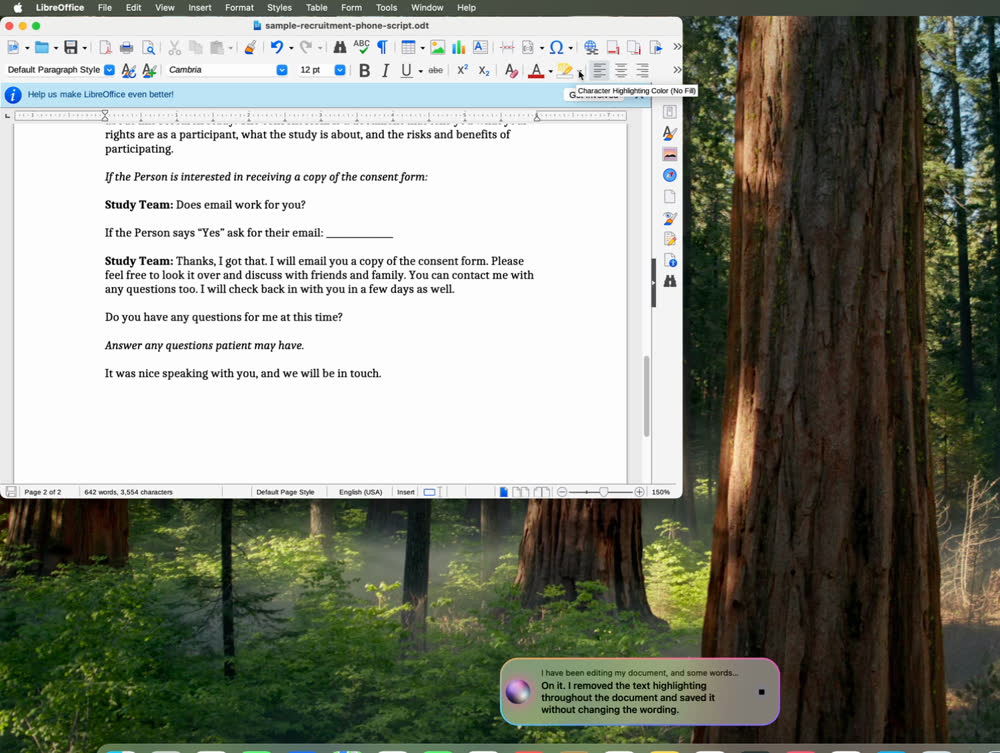}{1}{fig:s4}{LibreOffice Writer, solved in 14~s. The user asks for all highlighting to be removed. The request contained pauses and was heard as three turns, which the settlement rule combined into one request.}
\session{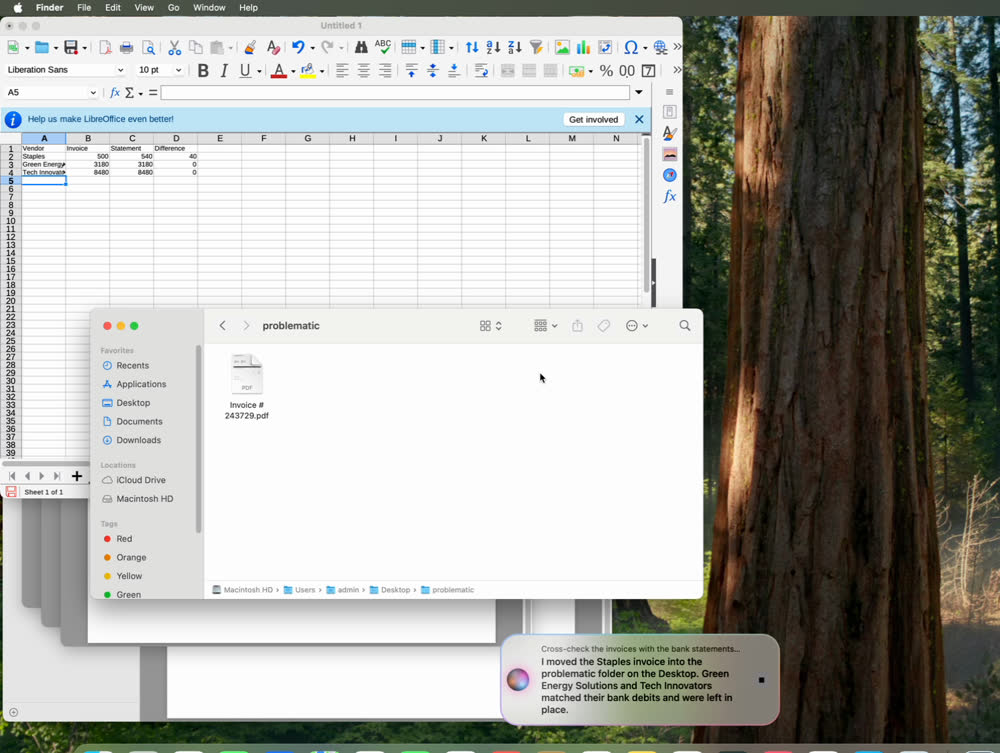}{1}{fig:s5}{Several applications, solved in 63~s. The user asks for invoices to be compared with bank statements, and for those that do not match to be moved to a folder.}
\session{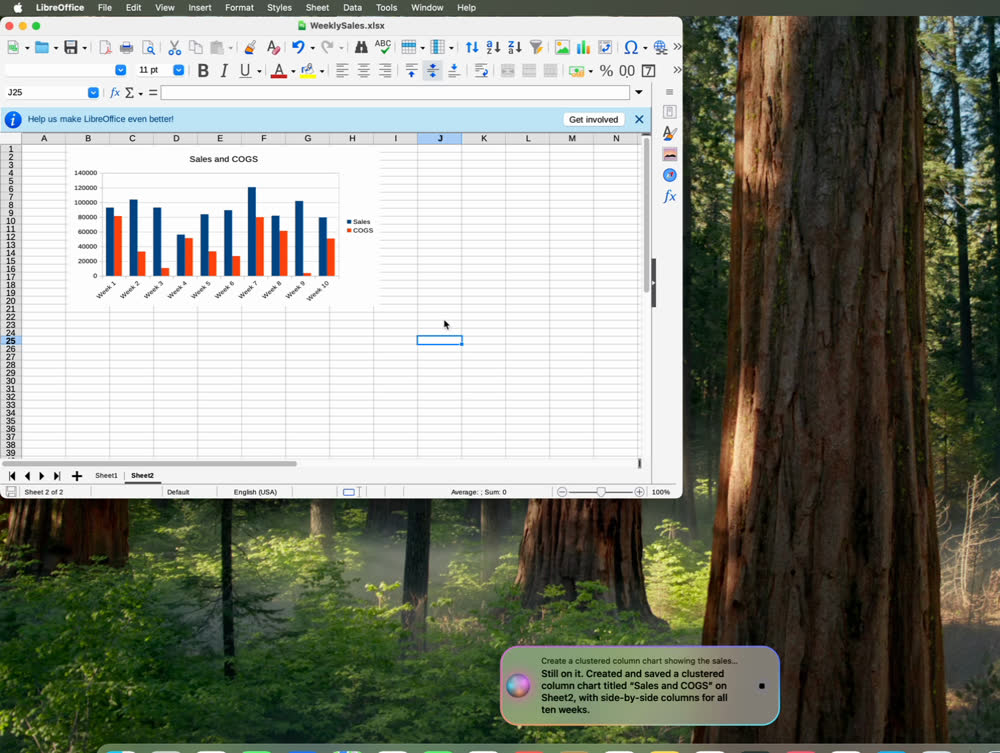}{2}{fig:s6}{LibreOffice Calc, not solved (40~s). The user asks for a column chart titled ``Sales \& COGS''. Stoop makes the chart, but the title was heard as ``Sales and COGS'', and the checking script rejects the result.}

%% file: main.bbl
\begin{thebibliography}{10}

\bibitem{agents2}
Saaket Agashe, Kyle Wong, Vincent Tu, Jiachen Yang, Ang Li, and Xin~Eric Wang.
\newblock Agent {S2}: A compositional generalist-specialist framework for
  computer use agents.
\newblock In {\em Second Annual Conference on Language Modeling (COLM 2025)},
  pages 7622--7640, 2025.
\newblock \href {https://doi.org/10.52202/087201-0292}
  {\path{doi:10.52202/087201-0292}}.

\bibitem{acp}
Agent client protocol.
\newblock \url{https://agentclientprotocol.com}, 2026.
\newblock Accessed December 24, 2026.

\bibitem{video}
Huamin Chen.
\newblock Stoop {OSWorld} demo.
\newblock \url{https://www.youtube.com/watch?v=MagUe_CCI-o}, 2026.
\newblock Video.

\bibitem{fides}
Manuel Costa, Boris K{\"o}pf, Aashish Kolluri, Andrew Paverd, Mark Russinovich,
  Ahmed Salem, Shruti Tople, Lukas Wutschitz, and Santiago
  Zanella-B{\'e}guelin.
\newblock Securing {AI} agents with information-flow control.
\newblock {\em arXiv preprint arXiv:2505.23643}, 2025.
\newblock URL: \url{https://arxiv.org/abs/2505.23643}.

\bibitem{messagecorpus}
{cw-l}.
\newblock message-corpus: a corpus of real-world spam, scam and phishing
  messages.
\newblock \url{https://github.com/cw-l/message-corpus}.
\newblock Accessed January 2027.

\bibitem{camel}
Edoardo Debenedetti, Ilia Shumailov, Tianqi Fan, Jamie Hayes, Nicholas Carlini,
  Daniel Fabian, Christoph Kern, Chongyang Shi, Andreas Terzis, and Florian
  Tram{\`e}r.
\newblock Defeating prompt injections by design.
\newblock In {\em 2026 IEEE Conference on Secure and Trustworthy Machine
  Learning (SaTML)}, pages 587--618, 2026.
\newblock \href {https://doi.org/10.1109/SaTML68715.2026.00040}
  {\path{doi:10.1109/SaTML68715.2026.00040}}.

\bibitem{agentdojo}
Edoardo Debenedetti, Jie Zhang, Mislav Balunovi{\'c}, Luca Beurer-Kellner, Marc
  Fischer, and Florian Tram{\`e}r.
\newblock {AgentDojo}: A dynamic environment to evaluate prompt injection
  attacks and defenses for {LLM} agents.
\newblock In {\em Advances in Neural Information Processing Systems 37}, pages
  82895--82920, 2024.
\newblock \href {https://doi.org/10.52202/079017-2636}
  {\path{doi:10.52202/079017-2636}}.

\bibitem{moshi}
Alexandre D{\'e}fossez, Laurent Mazar{\'e}, Manu Orsini, Am{\'e}lie Royer,
  Patrick P{\'e}rez, Herv{\'e} J{\'e}gou, Edouard Grave, and Neil Zeghidour.
\newblock Moshi: a speech-text foundation model for real-time dialogue.
\newblock {\em arXiv preprint arXiv:2410.00037}, 2024.
\newblock URL: \url{https://arxiv.org/abs/2410.00037}.

\bibitem{shotsortools}
Siqi Fan, Minghao Li, Xiaoqian Ma, Wenhui Tan, Xiusheng Huang, Juntong Wu,
  Liujie Zhang, Shuo Shang, and Weihang Chen.
\newblock Screenshots or tools? {Eliciting} tool use and managing multimodal
  context in hybrid {GUI-MCP} computer-use agents.
\newblock {\em arXiv preprint arXiv:2608.03327}, 2026.
\newblock URL: \url{https://arxiv.org/abs/2608.03327}.

\bibitem{copilotcli}
{GitHub}.
\newblock {GitHub Copilot CLI}.
\newblock \url{https://github.com/github/copilot-cli}, 2026.
\newblock Accessed December 24, 2026.

\bibitem{ghprice}
{GitHub}.
\newblock Models and pricing for {GitHub Copilot}.
\newblock
  \url{https://docs.github.com/copilot/reference/copilot-billing/models-and-pricing},
  2026.
\newblock Accessed December 24, 2026.

\bibitem{greshake}
Kai Greshake, Sahar Abdelnabi, Shailesh Mishra, Christoph Endres, Thorsten
  Holz, and Mario Fritz.
\newblock Not what you've signed up for: Compromising real-world
  {LLM}-integrated applications with indirect prompt injection.
\newblock In {\em Proceedings of the 16th ACM Workshop on Artificial
  Intelligence and Security}, pages 79--90, 2023.
\newblock \href {https://doi.org/10.1145/3605764.3623985}
  {\path{doi:10.1145/3605764.3623985}}.

\bibitem{mlx}
Awni Hannun, Jagrit Digani, Angelos Katharopoulos, and Ronan Collobert.
\newblock {MLX}: Efficient and flexible machine learning on {Apple} silicon.
\newblock \url{https://github.com/ml-explore/mlx}, 2023.

\bibitem{injguard}
{Horizon Labs}.
\newblock prompt-injection-guard-small.
\newblock
  \url{https://huggingface.co/Horizon-Labs/prompt-injection-guard-small}, 2026.
\newblock Model card; accessed December 24, 2026.

\bibitem{qwentts}
Hangrui Hu, Xinfa Zhu, Ting He, Dake Guo, Bin Zhang, Xiong Wang, et~al.
\newblock {Qwen3-TTS} technical report.
\newblock {\em arXiv preprint arXiv:2601.15621}, 2026.
\newblock URL: \url{https://arxiv.org/abs/2601.15621}.

\bibitem{onlineevolution}
Longtao Hu, Xiao Liang, and Linchao Zhu.
\newblock From interaction traces to persistent skills: Online evolution for
  computer-use agents.
\newblock {\em arXiv preprint arXiv:2609.04869}, 2026.
\newblock URL: \url{https://arxiv.org/abs/2609.04869}.

\bibitem{osworldmcp}
Hongrui Jia, Jitong Liao, Xi~Zhang, Haiyang Xu, Tianbao Xie, Chaoya Jiang, Ming
  Yan, Si~Liu, Wei Ye, and Fei Huang.
\newblock {OSWorld-MCP}: Benchmarking {MCP} tool invocation in computer-use
  agents.
\newblock {\em arXiv preprint arXiv:2510.24563}, 2025.
\newblock URL: \url{https://arxiv.org/abs/2510.24563}.

\bibitem{jones}
Daniel Jones, Giorgio Severi, Martin Pouliot, Gary Lopez, Joris de~Gruyter,
  Santiago Zanella-Beguelin, et~al.
\newblock A systematization of security vulnerabilities in computer use agents.
\newblock {\em arXiv preprint arXiv:2507.05445}, 2025.
\newblock URL: \url{https://arxiv.org/abs/2507.05445}.

\bibitem{llmcompiler}
Sehoon Kim, Suhong Moon, Ryan Tabrizi, Nicholas Lee, Michael~W. Mahoney, Kurt
  Keutzer, and Amir Gholami.
\newblock An {LLM} compiler for parallel function calling.
\newblock {\em arXiv preprint arXiv:2312.04511}, 2023.
\newblock ICML 2024.
\newblock URL: \url{https://arxiv.org/abs/2312.04511}.

\bibitem{malurlbench}
Dezhang Kong, Zhuxi Wu, Shiqi Liu, Zhicheng Tan, Kuichen Lu, Minghao Li, Qichen
  Liu, Shengyu Chu, Zhenhua Xu, Xuan Liu, and Meng Han.
\newblock {MalURLBench}: A benchmark evaluating agents' vulnerabilities when
  processing web {URLs}.
\newblock {\em arXiv preprint arXiv:2601.18113}, 2026.
\newblock URL: \url{https://arxiv.org/abs/2601.18113}.

\bibitem{osharm}
Thomas Kuntz, Agatha Duzan, Hao Zhao, Francesco Croce, Zico Kolter, Nicolas
  Flammarion, and Maksym Andriushchenko.
\newblock {OS-Harm}: A benchmark for measuring safety of computer use agents.
\newblock {\em arXiv preprint arXiv:2506.14866}, 2025.
\newblock URL: \url{https://arxiv.org/abs/2506.14866}.

\bibitem{dedup}
Katherine Lee, Daphne Ippolito, Andrew Nystrom, Chiyuan Zhang, Douglas Eck,
  Chris Callison-Burch, and Nicholas Carlini.
\newblock Deduplicating training data makes language models better.
\newblock In {\em Proceedings of the 60th Annual Meeting of the Association for
  Computational Linguistics (Volume 1: Long Papers)}, pages 8424--8445, 2022.
\newblock \href {https://doi.org/10.18653/v1/2022.acl-long.577}
  {\path{doi:10.18653/v1/2022.acl-long.577}}.

\bibitem{specdec}
Yaniv Leviathan, Matan Kalman, and Yossi Matias.
\newblock Fast inference from transformers via speculative decoding.
\newblock {\em arXiv preprint arXiv:2211.17192}, 2022.
\newblock ICML 2023.
\newblock URL: \url{https://arxiv.org/abs/2211.17192}.

\bibitem{screenspot}
Kaixin Li, Ziyang Meng, Hongzhan Lin, Ziyang Luo, Yuchen Tian, Jing Ma, Zhiyong
  Huang, and Tat-Seng Chua.
\newblock {ScreenSpot-Pro}: {GUI} grounding for professional high-resolution
  computer use.
\newblock In {\em Proceedings of the 33rd ACM International Conference on
  Multimedia}, pages 8778--8786, 2025.
\newblock \href {https://doi.org/10.1145/3746027.3755688}
  {\path{doi:10.1145/3746027.3755688}}.

\bibitem{deputy}
Xunzhuo Liu, Bowei He, Xue Liu, Andy Luo, Haichen Zhang, and Huamin Chen.
\newblock Visual confused deputy: Exploiting and defending perception failures
  in computer-using agents.
\newblock {\em arXiv preprint arXiv:2603.14707}, 2026.
\newblock URL: \url{https://arxiv.org/abs/2603.14707}.

\bibitem{sentinelbench}
Matheus~Kunzler Maldaner, Adam Fourney, Amanda Swearngin, Hussein Mozannar,
  Gagan Bansal, Maya Murad, Rafah Hosn, and Saleema Amershi.
\newblock {SentinelBench}: A benchmark for long-running monitoring agents.
\newblock {\em arXiv preprint arXiv:2606.05342}, 2026.
\newblock URL: \url{https://arxiv.org/abs/2606.05342}.

\bibitem{mcp}
Model context protocol.
\newblock \url{https://modelcontextprotocol.io}, 2026.
\newblock Accessed December 24, 2026.

\bibitem{macarena}
Victor Muryn, Maksym Shamrai, Sofiia Mazepa, and Yehor Khodysko.
\newblock {MacArena}: Benchmarking computer use agents on an online {macOS}
  environment.
\newblock {\em arXiv preprint arXiv:2606.06560}, 2026.
\newblock URL: \url{https://arxiv.org/abs/2606.06560}.

\bibitem{nazario}
Jose Nazario.
\newblock Phishing corpus.
\newblock \url{https://monkey.org/~jose/phishing/}.
\newblock Mails of 2022 to 2025, accessed January 2027.

\bibitem{miniskydive}
Chang Nie, Xiaoyu Liu, Yuhao Ji, Shaoqi Dong, Yuxuan Du, and Chaoyou Fu.
\newblock {MiniSkydive}: Exploring open-source full-duplex agents for real-time
  computer use and interaction.
\newblock {\em arXiv preprint arXiv:2612.35593}, 2026.
\newblock URL: \url{https://arxiv.org/abs/2612.35593}.

\bibitem{terra}
{OpenAI}.
\newblock Addendum to {GPT-6 Astra} system card: {GPT-6.1 Terra}. {Appendix:
  Skydive}.
\newblock \url{https://deploymentsafety.openai.com/gpt-6-1-terra/skydive},
  2026.
\newblock Appendix added December 14, 2026; accessed December 24, 2026.

\bibitem{oaicredits}
{OpenAI}.
\newblock {ChatGPT} rate card for {Plus}, {Pro}, and {Business}.
\newblock \url{https://help.openai.com/en/articles/12642688}, 2026.
\newblock Accessed December 24, 2026.

\bibitem{astra}
{OpenAI}.
\newblock {GPT-6 Astra}.
\newblock \url{https://openai.com/index/gpt-6-astra/}, 2026.
\newblock Accessed December 24, 2026.

\bibitem{skydive}
{OpenAI}.
\newblock Meet {Skydive}.
\newblock \url{https://openai.com/index/meet-skydive/}, December 2026.
\newblock Published December 14, 2026; accessed December 24, 2026.

\bibitem{privacyfilter}
{OpenAI}.
\newblock {OpenAI Privacy Filter}.
\newblock \url{https://huggingface.co/openai/privacy-filter}, 2026.
\newblock Model card; accessed December 24, 2026.

\bibitem{skydivehelp}
{OpenAI}.
\newblock Using {Skydive} on {Mac} and {Windows}.
\newblock \url{https://help.openai.com/en/articles/20001745}, 2026.
\newblock Accessed December 24, 2026.

\bibitem{smartturn}
{Pipecat}.
\newblock Smart turn v3.
\newblock \url{https://huggingface.co/pipecat-ai/smart-turn-v3}, 2026.
\newblock Model card; accessed December 24, 2026.

\bibitem{uitars}
Yujia Qin, Yining Ye, Junjie Fang, Haoming Wang, Shihao Liang, et~al.
\newblock {UI-TARS}: Pioneering automated {GUI} interaction with native agents.
\newblock {\em arXiv preprint arXiv:2501.12326}, 2025.
\newblock URL: \url{https://arxiv.org/abs/2501.12326}.

\bibitem{balkan}
Mohammadreza Rashidi.
\newblock The balkanization of execution-security research for {AI} coding
  agents: Isolation, access control, and time-of-check-to-time-of-use
  vulnerabilities.
\newblock {\em arXiv preprint arXiv:2607.05743}, 2026.
\newblock URL: \url{https://arxiv.org/abs/2607.05743}.

\bibitem{harnessr1}
Shuai Shao, Kangning Zhang, Qingyao Li, Shijian Wang, Hao Wang, Wenxiang Jiao,
  Yuan Lu, Yi~Guo, Weiwen Liu, and Weinan Zhang.
\newblock {Harness-R1}: Learning to edit executable runtime harnesses from
  agent failure trajectories.
\newblock {\em arXiv preprint arXiv:2608.02276}, 2026.
\newblock URL: \url{https://arxiv.org/abs/2608.02276}.

\bibitem{qwenasr}
Xian Shi, Xiong Wang, Zhifang Guo, Yongqi Wang, Pei Zhang, Xinyu Zhang, et~al.
\newblock {Qwen3-ASR} technical report.
\newblock {\em arXiv preprint arXiv:2601.21337}, 2026.
\newblock URL: \url{https://arxiv.org/abs/2601.21337}.

\bibitem{aria}
Pascal Sowietzki, Steffen Holter, Yannick Metz, Emil Kasper, Raphael Baur, and
  Mennatallah El-Assady.
\newblock Ask your advisor: Learning when to consult stronger models in agentic
  systems.
\newblock {\em arXiv preprint arXiv:2610.13870}, 2026.
\newblock URL: \url{https://arxiv.org/abs/2610.13870}.

\bibitem{nightwatch}
Jiaqi Su, Jie-Jing Shao, Yichen Liu, Long-Kai Huang, and Haiyan Yin.
\newblock Don't sleep, keep watch: Proactive perception for computer-use
  agents.
\newblock {\em arXiv preprint arXiv:2611.28947}, 2026.
\newblock URL: \url{https://arxiv.org/abs/2611.28947}.

\bibitem{agentphishing}
Justin Tan, Miao Li, and Ding Zhao.
\newblock {AgentPhishing}: A benchmark of {LLM} email agents under adaptive
  attack.
\newblock {\em arXiv preprint arXiv:2610.31404}, 2026.
\newblock URL: \url{https://arxiv.org/abs/2610.31404}.

\bibitem{hcu}
Haoqing Wang, Xiaoyi Zhang, Sicheng Fan, Zhexin Zhang, Xinjie Zhang, Jiahao Li,
  Bin Li, and Yan Lu.
\newblock Hybrid computer use: A unified programmatic, semantic, and visual
  interface for general agents.
\newblock {\em arXiv preprint arXiv:2610.41432}, 2026.
\newblock URL: \url{https://arxiv.org/abs/2610.41432}.

\bibitem{campp}
Hui Wang, Siqi Zheng, Yafeng Chen, Luyao Cheng, and Qian Chen.
\newblock {CAM++}: A fast and efficient network for speaker verification using
  context-aware masking.
\newblock In {\em Interspeech 2023}, pages 5301--5305, 2023.
\newblock \href {https://doi.org/10.21437/Interspeech.2023-1513}
  {\path{doi:10.21437/Interspeech.2023-1513}}.

\bibitem{codeact}
Xingyao Wang, Yangyi Chen, Lifan Yuan, Yizhe Zhang, Yunzhu Li, Hao Peng, and
  Heng Ji.
\newblock Executable code actions elicit better {LLM} agents.
\newblock {\em arXiv preprint arXiv:2402.01030}, 2024.
\newblock ICML 2024.
\newblock URL: \url{https://arxiv.org/abs/2402.01030}.

\bibitem{stepcascade}
Jinbiao Wei, Kangqi Ni, Yilun Zhao, Guo Gan, and Arman Cohan.
\newblock Step-level optimization for efficient computer-use agents.
\newblock {\em arXiv preprint arXiv:2604.27151}, 2026.
\newblock URL: \url{https://arxiv.org/abs/2604.27151}.

\bibitem{scamworld}
Yutao Wu, Xiao Liu, Ming Wen, Hanxun Huang, Jun Wang, and Xingjun Ma.
\newblock {ScamWorld}: An interactive environment for evaluating web agents
  against online fraud.
\newblock {\em arXiv preprint arXiv:2611.04879}, 2026.
\newblock URL: \url{https://arxiv.org/abs/2611.04879}.

\bibitem{lookagain}
Kejing Xia, Zhenbang Du, Shenglong Yao, Lucheng Fu, Hui Shen, Xutao Ma, Lixuan
  Wei, Mingzhe Li, Xiangchi Yuan, Dachuan Shi, Qirui Jin, B.~Aditya Prakash,
  Wenke Lee, and Renqian Luo.
\newblock When to look again: Learning observation boundaries for efficient
  computer-use agents.
\newblock {\em arXiv preprint arXiv:2612.12163}, 2026.
\newblock URL: \url{https://arxiv.org/abs/2612.12163}.

\bibitem{osworld}
Tianbao Xie, Danyang Zhang, Jixuan Chen, Xiaochuan Li, Siheng Zhao, Ruisheng
  Cao, Toh~Jing Hua, Zhoujun Cheng, Dongchan Shin, Fangyu Lei, Yitao Liu,
  Yiheng Xu, Shuyan Zhou, Silvio Savarese, Caiming Xiong, Victor Zhong, and Tao
  Yu.
\newblock {OSWorld}: Benchmarking multimodal agents for open-ended tasks in
  real computer environments.
\newblock In {\em Advances in Neural Information Processing Systems 37}, pages
  52040--52094, 2024.
\newblock \href {https://doi.org/10.52202/079017-1650}
  {\path{doi:10.52202/079017-1650}}.

\bibitem{macosworld}
Pei Yang, Hai Ci, and Mike~Zheng Shou.
\newblock {macOSWorld}: A multilingual interactive benchmark for {GUI} agents.
\newblock In {\em Advances in Neural Information Processing Systems 38}, pages
  148529--148571, 2025.
\newblock \href {https://doi.org/10.52202/085713-4468}
  {\path{doi:10.52202/085713-4468}}.

\bibitem{stateact}
Yan Yang, Xiangru Jian, Ziyang Luo, Zirui Zhao, Yutong Dai, Ziji Shi, Hanshu
  Yan, Jun~Hao Liew, Silvio Savarese, and Junnan Li.
\newblock {StateAct}: Program state, before pixels, for long-horizon
  computer-use agents.
\newblock {\em arXiv preprint arXiv:2607.22798}, 2026.
\newblock URL: \url{https://arxiv.org/abs/2607.22798}.

\bibitem{skillopt}
Yifan Yang, Ziyang Gong, Weiquan Huang, Qihao Yang, Ziwei Zhou, Zisu Huang, Yan
  Li, Xuemei Gao, Qi~Dai, Bei Liu, Kai Qiu, Yuqing Yang, Dongdong Chen, Xue
  Yang, and Chong Luo.
\newblock {SkillOpt}: Executive strategy for self-evolving agent skills.
\newblock {\em arXiv preprint arXiv:2605.23904}, 2026.
\newblock URL: \url{https://arxiv.org/abs/2605.23904}.

\bibitem{osworld2}
Mengqi Yuan, Zilong Zhou, Xinzhuang Xiong, Weiming Wu, Jiayang Sun, et~al.
\newblock {OSWorld} 2.0: Benchmarking computer use agents on long-horizon
  real-world tasks.
\newblock {\em arXiv preprint arXiv:2606.29537}, 2026.
\newblock URL: \url{https://arxiv.org/abs/2606.29537}.

\bibitem{ufo2}
Chaoyun Zhang, He~Huang, Chiming Ni, Jian Mu, Si~Qin, Shilin He, et~al.
\newblock {UFO2}: The desktop {AgentOS}.
\newblock {\em arXiv preprint arXiv:2504.14603}, 2025.
\newblock URL: \url{https://arxiv.org/abs/2504.14603}.

\end{thebibliography}
